\documentclass[11pt,reqno,a4paper]{amsart}
\usepackage[T1]{fontenc}
\usepackage{lmodern}
\usepackage[expansion=false]{microtype}
\usepackage{fullpage}
\usepackage{amssymb,amsthm,mathrsfs} %amsmath
\usepackage{mathtools}
\usepackage{euscript}
\usepackage[foot]{amsaddr}
\usepackage[only llbracket,rrbracket]{stmaryrd} %longmapsfrom
\usepackage{enumitem}
\usepackage{booktabs}
\usepackage{tikz-cd}
\usepackage[dvipsnames]{xcolor}
\usepackage[
  colorlinks=true,
  linkcolor=MidnightBlue,
  citecolor=MidnightBlue,
  urlcolor=RoyalBlue
]{hyperref}
\hypersetup{
  pdftitle={Cohomology and quantization of Lagrangian multiforms for the KdV
  hierarchy},
  pdfauthor={Shintarou Yanagida},
  pdfsubject={Mathematics Subject Classification 2020: Primary 37K10;
    Secondary 17B69, 17B80, 81R12},
  pdfkeywords={Lagrangian multiform, Poisson vertex algebra,
   quantum KdV hierarchy, free-field realization, vertex algebra},
  pdfcreator={pdfLaTeX}}

\usepackage{comment}
\numberwithin{equation}{subsection}
\counterwithin{table}{subsection}
\allowdisplaybreaks

{\par \vspace{\baselineskip}%
 \noindent \textbf{Acknowledgements.}}%
{\par \vspace{\baselineskip}}

\setenumerate{label=(\arabic*),nosep}
\setitemize{nosep}
\newlist{clist}{enumerate}{1}
\setlist*[clist]{label=(\roman*), nosep}

\SetSymbolFont{stmry}{bold}{U}{stmry}{m}{n}

\usepackage[nameinlink,capitalise]{cleveref}

\theoremstyle{definition}
\newtheorem{thm}{Theorem}[subsection]
\newtheorem{dfn}[thm]{Definition}
\newtheorem{prp}[thm]{Proposition}
\newtheorem{lem}[thm]{Lemma}
\newtheorem{cor}[thm]{Corollary}
\newtheorem{rmk}[thm]{Remark}

\crefname{thm}{Theorem}{Theorems}
\crefname{dfn}{Definition}{Definitions}
\crefname{prp}{Proposition}{Propositions}
\crefname{lem}{Lemma}{Lemmas}
\crefname{cor}{Corollary}{Corollaries}
\crefname{rmk}{Remark}{Remarks}
\crefname{eg}{Example}{Examples}
\crefname{figure}{Figure}{Figures}
\crefname{table}{Table}{Tables}
\crefname{section}{\S\!}{\S\S\!}
\crefname{subsection}{\S\!}{\S\S\!}
\crefname{subsubsection}{\S\!}{\S\S\!}
\crefname{equation}{}{}
\crefname{clisti}{}{}

\newtheorem{thmx}{Theorem}

\crefname{thmx}{Theorem}{Theorems}

\newcommand{\ep}{\epsilon}
\newcommand{\ve}{\varepsilon}
\newcommand{\pd}{\partial}
\newcommand{\ol}{\overline}
\newcommand{\wh}{\widehat}
\newcommand{\wt}{\widetilde}
\newcommand{\ceq}{\coloneqq} %using mathtool package

\newcommand{\xrr}[1]{\xrightarrow{\ #1\ }}
\newcommand{\inj}{\hookrightarrow}

\newcommand{\lto}{\longrightarrow}

\newcommand{\lsto}{\xrr{\sim}}

\newcommand{\mto}{\mapsto}
\newcommand{\lmto}{\longmapsto}

\newcommand{\cl}{\mathrm{cl}}
\newcommand{\dd}{\mathrm{d}}
\newcommand{\lin}{\mathrm{lin}}
\newcommand{\rat}{\mathrm{rat}}
\newcommand{\rmQ}{\mathrm{Q}}
\newcommand{\sol}{\mathrm{sol}}

\newcommand{\desc}{\mathrm{Ham}}

\newcommand{\mKdV}{\mathrm{mKdV}}
\newcommand{\dhor}{\mathrm{d}_{\mathrm{h}}}

\newcommand{\bbC}{\mathbb{C}}
\newcommand{\bbQ}{\mathbb{Q}}

\newcommand{\bbZ}{\mathbb{Z}}

\newcommand{\clA}{\mathcal{A}}

\newcommand{\clF}{\mathcal{F}}
\newcommand{\clH}{\mathcal{H}}
\newcommand{\clK}{\mathcal{K}}
\newcommand{\clL}{\mathcal{L}}
\newcommand{\clO}{\mathcal{O}}
\newcommand{\clR}{\mathcal{R}}
\newcommand{\clV}{\mathcal{V}}

\newcommand{\scL}{\mathscr{L}}

\newcommand{\frs}{\mathfrak{s}}

\newcommand{\fsl}{\mathfrak{sl}}
\newcommand{\Vir}{\mathcal{V}ir}

\newcommand{\one}{\boldsymbol{1}}
\newcommand{\vac}{\ket{0}}

\newcommand{\id}{\operatorname{id}}

\newcommand{\dbr}[1]{\llbracket #1 \rrbracket} %using stmaryrd package
\newcommand{\dpr}[1]{(\!( #1 )\!)}
\newcommand{\intf}[1]{\int #1\,\dd x}

\newcommand{\br}[2]{\left\{{#1}_{\lambda}\,#2\right\}}

\newcommand{\ket}[2][]{#1\lvert {#2} #1\rangle}

\begin{document}

\title[Cohomology and quantization of Lagrangian multiforms]
 {Cohomology and quantization of Lagrangian multiforms for the KdV hierarchy}
\author{Shintarou Yanagida$^1$}
\address{$^1$
 Graduate School of Mathematics, Nagoya University.
 Furocho, Chikusaku, Nagoya, Japan, 464-8602.}
\email{yanagida@math.nagoya-u.ac.jp}
\date{2026.12.03} %2026.09.22 --

\subjclass[2020]{Primary 37K10; Secondary 17B56, 17B69, 17B80, 37K05, 81R12}
\keywords{Lagrangian multiform, Poisson vertex algebra,
 quantum KdV hierarchy, free-field realization, vertex algebra}

\begin{abstract}
Motivated by Feigin and Frenkel's cohomological construction of quantum
integrals of motion, we study the horizontal cohomology of the KdV hierarchy.
Using the quantum Hamiltonian densities and their derivatives with respect
to the background charge, we construct a closed $2$-form with coefficients
in a Heisenberg vertex algebra.
After rescaling, its classical limit agrees, up to an exact form,
with the Lagrangian multiform for the potential mKdV hierarchy
restricted to solutions.
We determine the ambiguity of the quantum corrections under normalization.
For subfamilies containing the flow associated with $I_3$, the quotient
of the second horizontal cohomology in weight zero by the Hamiltonian
classes is free of rank one, generated by the Lagrangian multiform.
In this weight, specialization of quantum cohomology over the formal
power series ring recovers classical cohomology.
For subfamilies containing the flows associated with $I_3$ and $I_5$,
we establish an analogous comparison in odd horizontal weights
at least three, where the cohomology is of rank one.
\end{abstract}

\maketitle
{\small \tableofcontents}

%%%%%%%%%%%%%%%%%%%%%%%%%%%%%%%%%%%%%%%%%%%%%%%%%%%%%%%%%%%%%%%%%%%%%%%%%%%%%%%%
%%%%%%%%%%%%%%%%%%%%%%%%%%%%%%%%%%%%%%%%%%%%%%%%%%%%%%%%%%%%%%%%%%%%%%%%%%%%%%%%
\section{Introduction}
\label{s:intro}

%%%%%%%%%%%%%%%%%%%%%%%%%%%%%%%%%%%%%%%%%%%%%%%%%%%%%%%%%%%%%%%%%%%%%%%%%%%%%%%%
\subsection*{Motivation}

\emph{Lagrangian multiforms} provide a variational formulation of
integrable hierarchies \cite{LN,SV,V}.
For a spatial variable $x$ and time variables $t_i$ indexed by
a finite totally ordered set $I$, one considers
\[
  \clL\ceq\sum_{i\in I}L_{xi}\,\dd x\wedge\dd t_i+
  \sum_{\substack{i,j\in I\\i<j}}L_{ij}\,\dd t_i\wedge\dd t_j.
\]
The coefficients depend on a field and finitely many of its partial
derivatives.
The field is required to be a critical point of $\int_\Sigma\clL$ for every
compact oriented surface $\Sigma$ in the space of independent variables,
with respect to variations vanishing near its boundary.
The resulting \emph{multi-time Euler--Lagrange equations} are to
be equivalent to the hierarchy equations.
Closure of $\clL$ on solutions implies invariance of the action
under deformations of $\Sigma$ fixing its boundary, by Stokes' theorem.

Our motivation is the cohomological construction of quantum integrals
of motion by Feigin and Frenkel \cite[\S\S3.2,4.7]{FF}.
Their construction uses the Bernstein--Gelfand--Gelfand (BGG) resolution
and its quantum deformation for affine Toda field theories, yielding
the quantum KdV charges in the case of $\widehat{\fsl}_2$.
The purpose of this note is to construct a \emph{quantum analogue}
of the Lagrangian multiform for the
\emph{Feigin--Frenkel quantum KdV hierarchy} and to establish a
corresponding \emph{cohomological quantization theorem}.
Instead of the screening operators in \cite{FF}, we use the
\emph{Hamiltonian derivations} associated with the charges to define a
cochain complex.
For this complex we ask the analogous question of lifting classical
cohomology classes to quantum classes.

We first explain how the Hamiltonian description of integrable hierarchies
in terms of \emph{Poisson vertex algebras (PVAs)} leads to our construction
\cite{BDSK,V,VV}.
Consider the algebra $\clV$ of differential polynomials in a dependent
variable $u$, with total derivative $\pd_x$ sending $\pd_x^ku$ to
$\pd_x^{k+1}u$ for $k\ge0$.
A PVA structure on $\clV$ induces a Lie bracket on the space
$\clV/\pd_x\clV$ of \emph{local functionals} and an action of this Lie
algebra on $\clV$ by derivations commuting with $\pd_x$ (\cref{s:cl}).
For the finite ordered set $I$ introduced above, choose densities
$h_i\in\clV$ ($i\in I$) whose classes in this Lie algebra commute.
Let $X_i$ be the Hamiltonian derivation associated with the class of $h_i$.
The $X_i$ commute because the classes of the densities commute.
The classical Hamiltonian hierarchy consists of the evolution equations
$u_{t_i}=X_i(u)$ for $i\in I$.
On solutions, the total time derivative of each spatial differential
polynomial is given by $X_i$.
Consequently, on forms whose coefficients are such polynomials, the
horizontal differential restricted to solutions is
\begin{align}\label{eq:intro:clhd}
 \dd x\wedge\pd_x+\sum_{i\in I}\dd t_i\wedge X_i.
\end{align}

Let us consider a quantum counterpart of 
the horizontal differential \eqref{eq:intro:clhd}. 
Then, it is natural to consider a quantum counterpart of the PVA $\clV$,
i.e., a \emph{vertex algebra} \cite{B,FBZ,Kac}.
For a vertex algebra $\clA$, denote its translation operator by $T$ and
write $a_{(n)}$ for the modes of the field
$Y(a,z)=\sum_{n\in\bbZ}a_{(n)}z^{-n-1}$ associated with $a\in\clA$.
The translation operator plays the role of the spatial derivative.
The quotient $\clA/T\clA$ is a Lie algebra with bracket induced by
$a_{(0)}b$, and it acts on $\clA$ by the zero modes $a_{(0)}$
(\cref{lem:3:zero-modes}).
This quotient is the quantum analogue of the space of local functionals.
Let $(\wh{h}_i)_{i\in I}$ be a family of elements of $\clA$ whose classes
in $\clA/T\clA$ commute.
The associated \emph{zero-mode derivations}
$\delta_i\ceq(\wh{h}_i)_{(0)}$ commute with one another and with $T$.
We retain the spatial variable $x$ and the time variables $t_i$ ($i\in I$)
as formal variables indexing differential forms with coefficients in
$\clA$ that do not explicitly depend on these variables.
Replacing the classical derivations $\pd_x$ and $X_i$ by $T$ and
$\delta_i$ in \eqref{eq:intro:clhd}, respectively, 
gives the \emph{quantum horizontal differential}
\begin{align}\label{eq:intro:dQ}
  \dd_{\rmQ}\ceq\dd x\wedge T+\sum_{i\in I}\dd t_i\wedge\delta_i.
\end{align}
The operators act on the coefficients of the forms, and the exterior
products act on the left.
The commutativity of $T$ and the $\delta_i$ gives $\dd_{\rmQ}^2=0$.
In \cref{s:q}, for a conformally graded vertex algebra and homogeneous
$\wh{h}_i$ of weights at least two, 
we construct a $\dd_{\rmQ}$-closed $2$-form $\wh{\scL}^{\desc}$ 
\eqref{eq:LQdesc} whose coefficients of $\dd x\wedge\dd t_i$ are $\wh{h}_i/2$.
We call this form a \emph{quantum Hamiltonian multiform}.

The form $\wh{\scL}^{\desc}$ does not yet account for 
the \emph{kinetic term} of a classical Lagrangian density.
To explain the difficulty, recall that the KdV hierarchy has two
compatible Hamiltonian operators \cite{M,BDSK}, given by
\[
  H_0\ceq\pd_x,\quad H_1\ceq-\pd_x^3+4u\pd_x+2u_x,
\]
where $u_x\ceq\pd_xu$.
For a differential polynomial $h\in\clV$, write $\delta h/\delta u$
for its variational derivative as in \eqref{eq:2:delta}.
The Hamiltonian equation for $H_0$ with density $h$ and time variable $t$
is $u_t=\pd_x(\delta h/\delta u)$.
Introducing a potential $\phi$ with $u=\phi_x$, one obtains this equation
from the Euler--Lagrange equation with respect to $\phi$ of the density
\cite[\S5]{SV}
\[
  \frac{1}{2}\phi_x\phi_t-h.
\]
Here $h$ is evaluated at $u=\phi_x$ and its spatial derivatives.
The first summand is the kinetic term, which involves the time derivative
of the potential in addition to the spatial differential polynomials.

The Virasoro vertex algebra quantizes $H_1$ rather than $H_0$, up to a
scalar and with the rescaling described in \cref{s:vir}.
To use a constant first-order Hamiltonian operator while retaining the
quantum KdV charges, we pass to the modified hierarchy.
The \emph{Miura transformation} $u\ceq v^2+v_x$, where $v$ is a new dependent
variable and $v_x\ceq\pd_xv$, relates the first-order Hamiltonian operator
$\pd_x$ in the variable $v$ to the second KdV operator in the variable $u$
\cite{KW}.
Its quantum counterpart is the \emph{free-field realization} of the
Virasoro vertex algebra in a Heisenberg vertex algebra \cite{FeFu,FF90}.
This realization supplies a generator quantizing the variable $v$ up to
rescaling, and we regard the quantum KdV Hamiltonian densities as elements
of the Heisenberg vertex algebra.
Although the potential of this generator is not an element of the vertex
algebra, we can represent its time derivatives on solutions by variational
derivatives of the quantum densities (\cref{s:ff}).
We then correct the quantum counterpart of the kinetic term to obtain
closure.
Our construction concerns closure on solutions, not a quantum variational
principle for arbitrary fields or a path integral \cite{KN}.
Our main object of study is the cohomology of the complex with
differential \eqref{eq:intro:dQ} and its classical counterpart.

%%%%%%%%%%%%%%%%%%%%%%%%%%%%%%%%%%%%%%%%%%%%%%%%%%%%%%%%%%%%%%%%%%%%%%%%%%%%%%%%
\subsection*{Setup}

For elements $a,b$ of a vertex algebra, we use the \emph{$\lambda$-bracket}
$[a_\lambda b]\ceq\sum_{n\ge0}\lambda^n a_{(n)}b/n!$ and the
normally ordered product ${:}ab{:}\ceq a_{(-1)}b$ (\cref{ss:q:va}).
Let $\rho$ be an indeterminate, and let $\clH$ be the Heisenberg vertex
algebra over $\bbQ(\rho)$ generated by $J$ with $[J_\lambda J]=\lambda$.
The conformal vector $L\ceq\frac{1}{2}{:}J^2{:}+\rho TJ$ of central charge
$c\ceq1-12\rho^2$ defines the free-field realization of the universal
Virasoro vertex algebra $\Vir^c$ (\cref{ss:ff:real}).
The parameter $\rho$ is called the \emph{background charge}.

Feigin and Frenkel \cite[Theorem~4.7.3]{FF} constructed
commuting quantum KdV charges $I_i\ceq\int\wh{h}_i$ for positive odd
integers $i$,
where $\int$ denotes the class modulo $T$, $\wh{h}_1=L$,
and each $\wh{h}_i$ has conformal weight $\Delta_i\ceq i+1$.
We choose representatives in $\Vir^c$ over $\bbQ(c)$ as in
\cref{s:vir,ss:ff:frame} and regard them as elements of $\clH$.
Put $\delta_i\ceq(\wh{h}_i)_{(0)}$ for each positive odd integer $i$.
Since $\delta_1=T$, we associate the spatial variable $x$ with $\delta_1$.
Let $I\subset\{3,5,7,\dotsc\}$ be a finite or infinite set with its natural
order, and associate the time variable $t_i$ with $\delta_i$ for $i\in I$.
In the rest of this introduction we use the differential
\eqref{eq:intro:dQ} for this family of derivations on $\clH$ and its scalar
extensions.
If $I$ is infinite, the forms and their differentials are interpreted
coefficientwise.

The monomials in the commuting creation operators $(T^kJ)_{(-1)}$
($k\ge0$), applied to the vacuum, form the
\emph{Poincar\'e--Birkhoff--Witt (PBW) basis} of $\clH$.
This basis identifies $\clH$ as a vector space with the polynomial
algebra in $J,TJ,T^2J,\ldots$.
In this polynomial description we define the variational derivative by
\begin{align}\label{eq:intro:gradient}
  \wh{G}_i\ceq\frac{\delta\wh{h}_i}{\delta J} =
  \sum_{k\ge0}(-T)^k\frac{\pd\wh{h}_i}{\pd(T^kJ)}.
\end{align}
By \cref{prop:local-gradients}, we have $\delta_iJ=T\wh{G}_i$ and
$\delta_i\wh{G}_j=\delta_j\wh{G}_i$ for all positive odd $i,j$.
Thus $\wh{G}_i$ can represent the time derivative of a formal potential
$\Psi$ satisfying $T\Psi=J$, without adjoining $\Psi$ to $\clH$.

Put $\hbar\ceq6/c$, $\clK\ceq\bbQ\dpr{\rho^{-1}}$,
and $\clO\ceq\bbQ\dbr{\rho^{-1}}$.
We write $\clH\otimes\clK$ for scalar extension over $\bbQ(\rho)$.
Let $p\ceq\rho^{-1}J$ and define the \emph{lattice} 
$\Lambda\subset\clH\otimes\clK$ to be the $\clO$-span of 
the PBW monomials in $p,Tp,T^2p,\dotsc$.
The $\lambda$-bracket of $p$ with itself is $\rho^{-2}\lambda$.
The lattice $\Lambda$ specifies which rescaled elements admit a classical limit
(\cref{ss:ff:frame}).
The Hamiltonian densities $\wh{h}_i$ are normalized as in
\cref{ss:ff:frame},
with $\wh{h}_3={:}L^2{:}$ and $\rho^{-\Delta_i}\wh{h}_i\in\Lambda$
for all positive odd $i$.
An element $a\in\clH\otimes\clK$ of weight $\Delta$ is of
\emph{relative order $\hbar$ modulo $T$} if
$\rho^{-\Delta}a\in\hbar\Lambda+T(\clH\otimes\clK)$.
Equivalently, one may replace $\hbar\Lambda$ by $\rho^{-2}\Lambda$.

The quotient $V\ceq\Lambda/\rho^{-1}\Lambda$ is the differential polynomial
algebra in a generator $p$ of weight $1$, with total derivative $\pd_x$.
Let $\gamma_{\Delta_i}$ be the image of $\rho^{-\Delta_i}\wh{h}_i$ in $V$,
and put $G_i\ceq\delta\gamma_{\Delta_i}/\delta p$.
Let $X_i$ be the \emph{evolutionary derivation} of $V$ determined by
$X_i(p)=\pd_xG_i$ and $[X_i,\pd_x]=0$.
By \cref{lem:densities}, these are the mKdV densities and flows, with the
normalizations determined by the quantum charges.
To obtain the classical limit of the time derivations, rescale the times
by $\wt{t}_i\ceq\rho^{\Delta_i-2}t_i$ for $i\in I$.
The operators $\wt\delta_i\ceq\rho^{2-\Delta_i}\delta_i$ preserve $\Lambda$
and induce $X_i$ on $V$ (\cref{lem:densities}).
The resulting mKdV equations are $p_{\wt{t}_i}=\pd_xG_i$ for $i\in I$.
Introducing a potential $\psi$ with $p=\psi_x$, we consider the
\emph{potential equations} $\psi_{\wt{t}_i}=G_i$ for $i\in I$.
Let $\clL^{\mKdV}$ be the classical multiform restricted to these
solutions, with coefficients $pG_i/2-\gamma_{\Delta_i}$ of
$\dd x\wedge\dd\wt{t}_i$ (\cref{thm:euler}~\ref{i:thm:euler:3}).
On solutions the horizontal differential is $\dd_{\cl}\ceq\dd x\wedge\pd_x+
\sum_i\dd\wt{t}_i\wedge X_i$.

%%%%%%%%%%%%%%%%%%%%%%%%%%%%%%%%%%%%%%%%%%%%%%%%%%%%%%%%%%%%%%%%%%%%%%%%%%%%%%%%
\subsection*{Main results}

Our first main result is the construction of a
\emph{quantum Lagrangian multiform} whose classical limit agrees with
$\clL^{\mKdV}$ up to an exact form.

\begin{thmx}[\cref{thm:euler}]
\label[thmx]{thm:A}
For the normalized densities of \cref{lem:normalized,lem:densities},
the coefficients of $\dd x\wedge\dd t_i$ given by
\[
  \wh{L}_{xi}\ceq\Bigl(\frac{\Delta_i}{2}-1\Bigr)\wh{h}_i
                     -\frac{\rho}{2}\pd_\rho\wh{h}_i
\]
extend uniquely to a $\dd_{\rmQ}$-closed $2$-form $\wh\clL$ of the form
\[
  \wh\clL\ceq\sum_{i\in I}\wh{L}_{xi}\,\dd x\wedge\dd t_i
  +\sum_{i<j}\wh{L}_{ij}\,\dd t_i\wedge\dd t_j,
\]
where $\wh{L}_{ij}$ is homogeneous of weight $\Delta_i+\Delta_j-2$.
Here $\pd_\rho$ differentiates the coefficients with $J,TJ,\ldots$ fixed.
Moreover,
\[
  \wh{L}_{xi}=\frac{1}{2}\bigl({:}J\wh{G}_i{:}+c_i\bigr)-\wh{h}_i,
\]
where the \emph{counterterm} $c_i$ is homogeneous of weight $\Delta_i$ and of
relative order $\hbar$ modulo $T$.
In the rescaled times $\wt{t}_i$, the coefficients of $-2\hbar\wh\clL$
belong to $\Lambda$. Their images in $V$ give $\clL^{\mKdV}$ up to an
exact form $\dd_{\cl}(\sum_i f_i\,\dd\wt{t}_i)$ with $f_i$ of weight
$\Delta_i-1$.
\end{thmx}

Differentiating the commutation identities gives closure, while
integration by parts recovers the classical kinetic term.
We now classify the possible counterterms with the flows held fixed.

\begin{thmx}[\cref{prp:euler-normalized,%
thm:normalized-uniqueness,%
cor:reduction}]
\label[thmx]{thm:B}
Suppose $3\in I$.
Consider homogeneous counterterms $c_i$ of weight $\Delta_i$ and relative
order $\hbar$ modulo $T$, normalized by $c_3=0$.
Call such a family a \emph{solution} when the coefficients
$\wh{L}_{xi}\ceq({:}J\wh{G}_i{:}+c_i)/2-\wh{h}_i$ extend to a homogeneous
$\dd_{\rmQ}$-closed $2$-form with coefficients of the weights in
\cref{thm:A}.
A solution exists, and the closure criterion is
\[
  \delta_3\wh{L}_{xi}-\delta_i\wh{L}_{x3}\in T(\clH\otimes\clK)
  \quad(i\in I).
\]
Any two solutions differ modulo $T$ by $a_i\wh{h}_i$ with
$a_i\in\rho^{-2}\clO$ and $a_3=0$, and conversely these changes preserve
solutions.
If $5\in I$, every normalized solution for $\{3,5\}$ extends to $I$.

\end{thmx}

\Cref{thm:B} classifies the normalized solutions rather than merely
constructing one of them.
The key input is the classification of \emph{polynomial conservation laws}
of mKdV \cite{KMGZ}.
Its quantum counterpart gives the closure criterion through the absence
of odd-weight conserved classes, and the even-weight classes account
for the remaining freedom (\cref{s:coh}).

Write $F\ceq V/\pd_x V$ and $M\ceq\bigoplus_{w\ge2}M_w$, where
$M_w\ceq\Lambda_w/T\Lambda_{w-1}$ and $\Lambda_w$ is the weight-$w$ submodule
of $\Lambda$.
For $3,5\in I$, let the abelian Lie algebras over $\bbQ$ and $\clO$
with basis $(e_i)_{i\in I}$ act on $F$ and $M$ by $X_i$ and
$\wt\delta_i$, respectively.
Give $e_i$ degree $i$, and give $F$ and $M$ their weight gradings.
A cochain of \emph{internal degree} $w$ takes arguments of degrees
$i_1,\ldots,i_r$ to a class of weight $w+i_1+\cdots+i_r$.
In particular, first cohomology measures the compatible families modulo
those obtained by applying all flows to a single local functional.

\begin{thmx}[\cref{thm:full-cohomology}]
\label[thmx]{thm:C}
Suppose $3,5\in I$.
In each even internal degree $w\ge4$, restriction to the subalgebra
spanned by $e_3,e_5$ induces an isomorphism on first cohomology,
both for the classical action on $F$ and for the quantum action on $M$.
These cohomology groups are free of rank one over $\bbQ$ and $\clO$,
respectively, with explicit generators given in
\eqref{eq:Xi-classical} and \eqref{eq:Xi-quantum} (with the rescaling
in \cref{lem:lifting}).
The analogous quantum assertion holds over $\clK$.
\end{thmx}

Unlike the conservation-law classification, which determines zeroth
cohomology, \cref{thm:C} determines compatible families of local
functionals modulo coboundaries.
No new classes arise in the specified degrees when higher flows are added.
The proof uses a filtration whose associated graded complex consists
of Koszul complexes, and lifts an explicit generator to $\clO$
(\cref{s:coh}).
We next interpret this result in terms of \emph{horizontal cohomology}
and consider the weight of the Lagrangian multiform itself.

For $A=V$, $\Lambda$, and $\clH\otimes\clK$, let $\Omega_I^\bullet(A)$ denote
the \emph{horizontal complex} of formal differential forms in $x$ and
$\wt{t}_i$ with coefficients in $A$.
Its differential is $\dd_{\cl}$ for $A=V$, and for the two quantum
coefficient modules it is \eqref{eq:intro:dQ} expressed in the rescaled
variables, namely $\dd x\wedge T+\sum_{i\in I}\dd\wt{t}_i\wedge\wt\delta_i$.
Assign weights $-1$ to $\dd x$ and $-i$ to $\dd\wt{t}_i$.
The differential preserves the total weight, and the Lagrangian
multiforms of \cref{thm:A} have weight zero after rescaling.
For a coefficient module $B$ of the time derivations, let $H_I^r(B)_w$
denote their \emph{Chevalley--Eilenberg cohomology} in cochain degree $r$ and
internal degree $w$, with the convention on cochain weights given above.
The \emph{Hamiltonian classes} are represented by closed $2$-forms
whose $\dd x\wedge\dd\wt{t}_i$ coefficients are scalar multiples of
$\gamma_{\Delta_i}$ in the classical case and of
$\rho^{-\Delta_i}\wh{h}_i$ in the quantum cases.
Arbitrary scalar families are allowed when $I$ is infinite
(\cref{s:coh}).

\begin{thmx}[\cref{prp:horizontal-CE,%
thm:weightzero,%
cor:horizontal-quantization}]
\label[thmx]{thm:D}
Let $I\subset\{3,5,7,\ldots\}$ be finite or infinite.
For $A=V,\Lambda,\clH\otimes\clK$, write $P\ceq\pd_x,T,T$, respectively,
and let $R\ceq\bbQ,\clO,\clK$ be the corresponding coefficient ring.
\begin{enumerate}
\item
For $s\ge0$ and $r\ge1$, taking the coefficient classes of the
terms containing $\dd x$ gives an isomorphism
\[
  H^r(\Omega_I^\bullet(A))_s\simeq H_I^{r-1}(A/PA)_{s+1}.
\]
\item
Suppose $3\in I$.
There is a direct-sum decomposition
\[
 H^2(\Omega_I^\bullet(A))_0\simeq
 \left(\prod_{i\in I}R\right)\oplus R.
\]
The first summand consists of the Hamiltonian classes and the last
summand is generated by the classical Lagrangian multiform or by its
normalized quantum counterpart from \cref{prp:euler-normalized},
rescaled by $\rho^{-2}$ in the variables $\wt{t}_i$.
\item
Under the same assumption, specialization at $\rho^{-1}=0$ induces an
isomorphism
\[
  H^2(\Omega_I^\bullet(\Lambda))_0\otimes_{\clO}\bbQ
  \lsto H^2(\Omega_I^\bullet(V))_0,
  \quad \bbQ=\clO/\rho^{-1}\clO.
\]
It identifies the Hamiltonian classes and their quotients and sends the
normalized quantum Lagrangian class to the classical Lagrangian class.
\end{enumerate}
\end{thmx}

\Cref{thm:D} identifies the normalized multiform as a generator
of weight-zero second horizontal cohomology modulo Hamiltonian classes.
In particular, every classical class in this weight lifts to a quantum
class over $\clO$.
This is the analogue for the specified horizontal complex of the
quantization theorem in \cite[Theorem~4.7.3]{FF}.
By combining part (1) with \cref{thm:C}, we obtain the same specialization
isomorphism in every odd horizontal weight at least three if $3,5\in I$.

%%%%%%%%%%%%%%%%%%%%%%%%%%%%%%%%%%%%%%%%%%%%%%%%%%%%%%%%%%%%%%%%%%%%%%%%%%%%%%%%
\subsection*{Organization}

\Cref{s:cl,s:q} give the classical and vertex-algebraic preparations.
\Cref{s:vir,s:ff} fix the quantum densities and their classical limits.
\Cref{s:euler} proves \cref{thm:A}, and \cref{s:coh} proves
\cref{thm:B,thm:C,thm:D}.
\Cref{s:conc} discusses the relation to Feigin--Frenkel cohomology and
open problems.

%%%%%%%%%%%%%%%%%%%%%%%%%%%%%%%%%%%%%%%%%%%%%%%%%%%%%%%%%%%%%%%%%%%%%%%%%%%%%%%%
\subsection*{Notation}

We denote by $\bbZ$, $\bbQ$ and $\bbC$ the ring of integers,
the field of rational numbers and the field of complex numbers, respectively.
We write $\Bbbk$ for a field of characteristic zero,
$\Bbbk\dbr{z}$ for the ring of formal power series,
and $\Bbbk\dpr{z}$ for the field of formal Laurent series.

%%%%%%%%%%%%%%%%%%%%%%%%%%%%%%%%%%%%%%%%%%%%%%%%%%%%%%%%%%%%%%%%%%%%%%%%%%%%%%%%
%%%%%%%%%%%%%%%%%%%%%%%%%%%%%%%%%%%%%%%%%%%%%%%%%%%%%%%%%%%%%%%%%%%%%%%%%%%%%%%%
\section{Classical Hamiltonians and Lagrangian multiforms}
\label{s:cl}

We recall the Hamiltonian description of KdV and the classical multiform
identity used in the comparison with the quantum construction.
We follow \cite{M,BDSK,SV,V}, retaining the total derivatives in integration
by parts because closure is an identity between densities.

%%%%%%%%%%%%%%%%%%%%%%%%%%%%%%%%%%%%%%%%%%%%%%%%%%%%%%%%%%%%%%%%%%%%%%%%%%%%%%%%
\subsection{The bi-Hamiltonian hierarchy}\label{ss:cl:pva}

\begin{dfn}[Differential polynomials and local functionals]
\label[dfn]{dfn:cl:local}
Let $\clV\ceq\bbC[u_m\mid m\ge0]$ be the polynomial algebra on the
independent generators $u_m$.
The total derivative $\pd$ is the derivation defined by $\pd u_m=u_{m+1}$.
Write $u\ceq u_0$. Then $u_m=\pd^m u$, also denoted by $u_x,u_{xx},\ldots$ for
$m=1,2,\ldots$.
The \emph{space of local functionals} is $\clF\ceq\clV/\pd\clV$, and $\intf h$
denotes the class of $h$ in this quotient.
\end{dfn}

The following standard facts are recalled from \cite[\S1.1]{BDSK}.
The same definitions and identities apply over any field of characteristic
zero.
\begin{lem}\label[lem]{lem:cl:kernel}
The kernel of $\pd$ is $\bbC$.
\end{lem}
\begin{proof}
If a polynomial depends on $u_N$ and no generator of higher index, the
coefficient of $u_{N+1}$ in its derivative is its partial derivative with
respect to $u_N$.
Hence a polynomial in the kernel is independent of every generator.
\end{proof}

For $h,F\in\clV$, the \emph{variational derivative} of $h$ and the
evolutionary derivation of \emph{characteristic} $F$ are given by
\begin{align}
\label{eq:2:delta}
 \frac{\delta h}{\delta u}&\ceq
 \sum_{m\ge0}(-\pd)^m\frac{\pd h}{\pd u_m},\\
\label{eq:2:evolutionary}
 X_F&\ceq\sum_{m\ge0}\pd^m(F)\frac{\pd}{\pd u_m}.
\end{align}
The latter is the unique derivation commuting with $\pd$ and sending $u$
to $F$.
The variational derivative vanishes on $\pd\clV$ and has kernel
$\bbC+\pd\clV$ by \cite[Proposition~1.5]{BDSK}.

\begin{lem}[First-variation identity]
\label[lem]{lem:cl:first-variation}
For $h,F\in\clV$, put
\begin{align}\label{eq:2:Theta}
 \Theta_h(F)\ceq\sum_{m\ge1}\sum_{r=0}^{m-1}
 (-\pd)^r\left(\frac{\pd h}{\pd u_m}\right)\pd^{m-1-r}F.
\end{align}
Then
\begin{align}\label{eq:2:fvi}
 X_F(h)=\frac{\delta h}{\delta u}F+\pd\Theta_h(F).
\end{align}
\end{lem}

\begin{proof}
Differentiating the inner sum gives
$(\pd h/\pd u_m)\pd^mF-F(-\pd)^m(\pd h/\pd u_m)$ because all
intermediate terms cancel.
Summing over $m$ and including the term $m=0$ in $X_F(h)$ proves the
identity.
\end{proof}

\begin{dfn}[Poisson vertex algebra]
\label[dfn]{dfn:cl:pva}
A PVA structure on $\clV$ is a bilinear $\lambda$-bracket
$\clV\times\clV\to\clV[\lambda]$ satisfying sesquilinearity, skewsymmetry,
the Jacobi identity and the Leibniz rule as in
\cite[Definitions~1.13 and~1.14]{BDSK}.
It is determined by $\{u_\lambda u\}=\sum_k c_k\lambda^k$.
The corresponding \emph{Hamiltonian operator} is $H\ceq\sum_k c_k\pd^k$.
\end{dfn}
The master formula \cite[Theorem~1.15]{BDSK} reads
\begin{align}\label{eq:2:master}
 \br{a}{b}_H=\sum_{m,n\ge0}\frac{\pd b}{\pd u_n}
 (\lambda+\pd)^n H(\lambda+\pd)(-\lambda-\pd)^m
 \frac{\pd a}{\pd u_m},
\end{align}
where $H(\lambda+\pd)\ceq\sum_kc_k(\lambda+\pd)^k$ and each differential
operator acts only on the factors to its right.
The \emph{local Poisson bracket} and the Hamiltonian derivation associated with
$\intf a$ are given by \cite[Proposition~1.24]{BDSK}
\begin{align}
\label{eq:2:locPB}
  \{\intf a,\intf b\}_H&\ceq\intf{\frac{\delta b}{\delta u}
  H\frac{\delta a}{\delta u}}, \\
\label{eq:2:lmd0cnv}
  \left.\br{a}{b}_H\right|_{\lambda=0}&=X_{H\delta a/\delta u}(b).
\end{align}
In particular, by the first-variation identity,
\begin{align}\label{eq:2:ham-action}
  \intf{X_{H\delta a/\delta u}(b)}=\{\intf a,\intf b\}_H.
\end{align}
The assignment of the Hamiltonian derivation to a local functional is a
Lie algebra homomorphism.

For KdV the two compatible PVA structures are determined by
$\{u_\lambda u\}_0=\lambda$ and
$\{u_\lambda u\}_1=-\lambda^3+4u\lambda+2u_x$.
Their Hamiltonian operators are
\begin{align}\label{eq:2:H1}
  H_0\ceq\pd,\quad H_1\ceq-\pd^3+4u\pd+2u_x.
\end{align}
Here compatibility means that every linear combination is again a PVA
bracket \cite[\S2.2]{BDSK}.
The corresponding brackets on $\clF$ are denoted by $\{\cdot,\cdot\}_r$
for $r=0,1$.

\begin{prp}[KdV Hamiltonians]
\label[prp]{prp:cl:kdv-densities}
There is a sequence $(h_n)_{n\ge1}$ of differential polynomials over $\bbQ$
with $h_1=u^2/2$ satisfying the \emph{Lenard--Magri recursion}
\begin{align}\label{eq:2:lgkdv}
  H_1g_n=H_0g_{n+1},\quad g_n\ceq\delta h_n/\delta u.
\end{align}
For the grading $\operatorname{wt}(u_m)=m+2$, one may choose $h_n$ of
weight $2n+2$.
The first three representatives are
\begin{align}\label{eq:2:clH}
  h_1=\tfrac{1}{2}u^2,\quad h_2=u^3+\tfrac{1}{2}u_x^2,\quad
  h_3=\tfrac{1}{2}u_{xx}^2+5uu_x^2+\tfrac52u^4.
\end{align}
The local functionals $\intf{h_n}$ are in involution for both brackets.
\end{prp}

\begin{proof}
Existence and involutivity follow from
\cite[Proposition~2.13, Lemma~2.6 and Corollary~2.12]{BDSK}.
Our $H_1$ is twice the operator in \cite[(2.17)]{BDSK} at $c=-1/2$,
so the densities in (2.19) of that reference are multiplied by $2^{n-1}$.
The recursion preserves the required weights, since $H_0,H_1$ raise weight
by $1,3$ and the variational derivative lowers it by $2$.
Taking the homogeneous parts of a complex solution 
yields a homogeneous sequence.
At each step, once $h_n$ is rational, the equation for $h_{n+1}$ is a
finite linear system over $\bbQ$ with a complex solution.
It thus has a rational solution.
\end{proof}

\begin{dfn}[KdV hierarchy]
\label[dfn]{dfn:cl:kdv}
Fix a sequence as in \cref{prp:cl:kdv-densities} and put $X_n\ceq X_{\pd g_n}$.
The KdV hierarchy consists of the equations $u_{t_n}=\pd g_n$.
\end{dfn}

By involutivity and \eqref{eq:2:ham-action}, $X_m(h_n)\in\pd\clV$ and
$[X_m,X_n]=0$ for all $m,n$.
In particular $g_2=3u^2-u_{xx}$ and
$u_{t_2}=6uu_x-u_{xxx}$.

%%%%%%%%%%%%%%%%%%%%%%%%%%%%%%%%%%%%%%%%%%%%%%%%%%%%%%%%%%%%%%%%%%%%%%%%%%%%%%%%
\subsection{Lagrangian multiforms for the first Hamiltonian operator}
\label{ss:cl:dz}

Let $(h_i)_{i\in I}$ be any family of densities in involution for $H_0$,
where $I$ is a totally ordered set.
Put $g_i\ceq\delta h_i/\delta u$.
The involutivity implies the existence of polynomials $W_{ij}$ with
\begin{align}\label{eq:Wij}
  \pd W_{ij}=\tfrac{1}{2}(g_j\pd g_i-g_i\pd g_j),\quad i<j,
\end{align}
since the right-hand side differs from $g_j\pd g_i$ by a total derivative.

To describe arbitrary fields, let $S\ceq\{x\}\sqcup\{t_i\mid i\in I\}$ and
let $\clR$ be the polynomial algebra on independent symbols $\phi_\alpha$,
where $\alpha$ ranges over nonnegative multi-indices of finite support on $S$.
The symbol $\phi_\alpha$ represents the partial derivative of
the potential $\phi\ceq\phi_0$ of multi-order $\alpha$.
The commuting total derivatives are $\pd_y\phi_\alpha=\phi_{\alpha+e_y}$,
where $e_y$ has value $1$ at $y$ and $0$ elsewhere.
We write $\pd\ceq\pd_x$ and embed $\clV$ in $\clR$ by
$u_m\mto\phi_{(m+1)e_x}$.
Thus $u=\phi_x$ and $\phi$ is a potential of $u$.
\emph{Horizontal forms} are formal sums of wedges of the $\dd y$ with
coefficients in $\clR$, and their differential is
\begin{align}\label{eq:2:dhor}
  \dhor\ceq\dd x\wedge\pd+\sum_i\dd t_i\wedge\pd_{t_i}.
\end{align}
For infinite $I$ all identities are coefficientwise.

The densities $h_i$ and their variational derivatives are viewed in
$\clR$ via this embedding, and $\Theta_{h_i}$ acts on $\clR$ by the same
formula \eqref{eq:2:Theta}.
Define the Lagrangian densities $L_{xi}$ and the residuals $E_i$ of the
potential equations by
\begin{align}
  L_{xi}&\ceq\tfrac{1}{2}\phi_x\phi_{t_i}-h_i,\label{eq:2:Lxi}\\
  E_i&\ceq\phi_{t_i}-g_i.\label{eq:2:Ei}
\end{align}
Integration by parts in the first variation of $L_{xi}$ gives the
Euler--Lagrange equation $\pd E_i=0$ on the $(x,t_i)$-plane.
Indeed the variation of the kinetic term integrates to
$-\int f\phi_{xt_i}\,\dd x\,\dd t_i$, and the variation of $-h_i$
integrates to $\int f\pd g_i\,\dd x\,\dd t_i$ for a compactly
supported variation $f$ of $\phi$.
To obtain the potential equations themselves, the multiform includes
the following additional coefficients.

\begin{lem}[Multiform identity]
\label[lem]{lem:double-zero}
Let $L_{xi}$ and $E_i$ be as in \eqref{eq:2:Lxi} and \eqref{eq:2:Ei}.
For each $i\in I$ write $u_{t_i}\ceq\pd\phi_{t_i}$.
For $i<j$ set
\begin{align}\label{eq:2:Lijg}
  L_{ij}\ceq-\Bigl(\Theta_{h_j}(u_{t_i})-\Theta_{h_i}(u_{t_j})+W_{ij}
            +\tfrac{1}{2}(E_i g_j-g_i E_j)\Bigr).
\end{align}
For the horizontal $2$-form $\clL$ with these coefficients,
\begin{align}\label{eq:2:dzg}
 (\dhor\clL)_{xij}=\tfrac{1}{2}(E_i\pd E_j-E_j\pd E_i).
\end{align}
\end{lem}

\begin{proof}
The coefficient in question is $\pd L_{ij}+\pd_{t_j}L_{xi}-\pd_{t_i}L_{xj}$.
The difference of the time derivatives of the kinetic terms equals
$\frac{1}{2}(u_{t_j}\phi_{t_i}-u_{t_i}\phi_{t_j})$.
By \eqref{eq:2:fvi}, 
the difference of the derivatives of the Hamiltonian terms is
\[
  g_j u_{t_i}-g_i u_{t_j}
  +\pd(\Theta_{h_j}(u_{t_i})-\Theta_{h_i}(u_{t_j})).
\]
Substitute $\phi_{t_i}=g_i+E_i$ and $u_{t_i}=\pd(g_i+E_i)$.
Apart from the displayed total derivative, the terms of degrees zero,
one and two in the $E_i$ and their derivatives are respectively
\begin{align*}
 &\tfrac{1}{2}(g_j\pd g_i-g_i\pd g_j)=\pd W_{ij},\\
 &\tfrac{1}{2}(E_i\pd g_j+g_j\pd E_i-E_j\pd g_i-g_i\pd E_j)
   =\tfrac{1}{2}\pd(E_i g_j-g_i E_j),\\
 &\tfrac{1}{2}(E_i\pd E_j-E_j\pd E_i).
\end{align*}
The total derivatives cancel $\pd L_{ij}$ by \eqref{eq:2:Lijg}.
\end{proof}

For two times, the proof of \cite[Proposition~2.2]{SV} shows that the
pluri-Lagrangian principle implies the vanishing of the vertical
differential of $\dhor\clL$ on the field.
Here the \emph{vertical differential} differentiates the coefficients
with respect to the independent jet variables $\phi_\alpha$.
By \eqref{eq:2:dzg}, the partial derivatives of $(\dhor\clL)_{xij}$ with
respect to $\phi_{xt_j}$ and $\phi_{xt_i}$ are $E_i/2$ and $-E_j/2$.
Thus $E_i=E_j=0$ on every critical field.
Conversely, \eqref{eq:2:dzg} vanishes together with its vertical
differential on solutions of these equations, since it is quadratic
in the $E_i$ and their derivatives.
By \cite[Theorem~3.2]{PV}, such solutions satisfy the variational
principle for the two times.

We use only the restriction of these forms to solutions in our quantum
construction.
On solutions, the coefficients are spatial differential polynomials,
$L_{xi}^{\sol}=ug_i/2-h_i$ and
$L_{ij}^{\sol}=-\Theta_{h_j}(\pd g_i)+\Theta_{h_i}(\pd g_j)-W_{ij}$.
In particular \eqref{eq:2:dzg} implies
\[
  \pd L_{ij}^{\sol}=X_{\pd g_i}(L_{xj}^{\sol})
                   -X_{\pd g_j}(L_{xi}^{\sol}).
\]
For homogeneous densities, we choose homogeneous primitives $W_{ij}$
in \eqref{eq:Wij} whenever the right-hand side is homogeneous.
Such a primitive is unique in positive weight.
Write $X_i\ceq X_{\pd g_i}$ in this paragraph.
For $i<j<k$, the remaining coefficient of the exterior derivative is
$Q_{ijk}\ceq X_i L_{jk}^{\sol}-X_j L_{ik}^{\sol}+X_k L_{ij}^{\sol}$.
Since $X_i$ commutes with $\pd$, the preceding identity gives
\[
  \pd Q_{ijk}
  =[X_i,X_j]L_{xk}^{\sol}+[X_j,X_k]L_{xi}^{\sol}+[X_k,X_i]L_{xj}^{\sol}
  =0.
\]
The last equality follows from involutivity of the Hamiltonians.
Thus $Q_{ijk}$ is constant and vanishes whenever it has positive weight.
For the mKdV densities of \cref{lem:densities}, with $i,j,k\ge3$,
this weight is $i+j+k$, proving closure also for infinite $I$.

%%%%%%%%%%%%%%%%%%%%%%%%%%%%%%%%%%%%%%%%%%%%%%%%%%%%%%%%%%%%%%%%%%%%%%%%%%%%%%%%
%%%%%%%%%%%%%%%%%%%%%%%%%%%%%%%%%%%%%%%%%%%%%%%%%%%%%%%%%%%%%%%%%%%%%%%%%%%%%%%%
\section{Quantum Hamiltonian multiforms in vertex algebras}
\label{s:q}

In this section we associate a closed $2$-form to a family of commuting
charges in a conformally graded vertex algebra.
Commutativity of the charges means that their zero-mode products belong
to the image of the translation operator.
The conformal grading selects unique homogeneous preimages, which give
the coefficients of the form.
We establish closure and describe the classical limit before applying
the construction to the quantum KdV Hamiltonians in \cref{s:vir}.

%%%%%%%%%%%%%%%%%%%%%%%%%%%%%%%%%%%%%%%%%%%%%%%%%%%%%%%%%%%%%%%%%%%%%%%%%%%%%%%%
\subsection{Vertex algebras and \texorpdfstring{$\lambda$}{lambda}-brackets}
\label{ss:q:va}

Let $\clA$ be a vertex algebra over a field $\Bbbk$ of characteristic
zero as in \cite[\S4]{Kac}, with vacuum $\one$, translation $T$ and fields
$Y(a,z)=\sum_{n\in\bbZ}a_{(n)}z^{-n-1}$.
To pass from commuting classes to identities between representatives,
and to take the classical limit, we use the following consequences of
the axioms \cite[\S\S4.1--4.8]{Kac} for $a,b,c\in\clA$ and $m,n\in\bbZ$.
\begin{enumerate}[label=(VA\arabic*)]
\item\label{i:va:vac}
$\one_{(n)}=\delta_{n,-1}\id$, $a_{(-1)}\one=a$,
$a_{(n)}\one=0$ for $n\ge0$, and $Ta=a_{(-2)}\one$.
\item\label{i:va:T}
$T$ is a derivation of all $n$-th products, and $(Ta)_{(n)}=-n\,a_{(n-1)}$.
\item\label{i:va:comm}
The commutator formula
$[a_{(m)},b_{(n)}]=\sum_{j\ge0}\binom{m}{j}(a_{(j)}b)_{(m+n-j)}$
\cite[(4.6.3)]{Kac}.
\item\label{i:va:skew}
Skewsymmetry
$b_{(n)}a=\sum_{j\ge0}(-1)^{n+j+1}\frac{1}{j!}T^j\bigl(a_{(n+j)}b\bigr)$
\cite[(4.2.3)]{Kac}.
\item\label{i:va:assoc}
The modes of the $(-1)$-product are
$(a_{(-1)}b)_{(n)}=\sum_{j\ge0}\bigl(
 a_{(-1-j)}b_{(n+j)}+b_{(n-1-j)}a_{(j)}\bigr)$,
the case $m=0$ and $n=-1$ of the Borcherds identity \cite[(4.8.3)]{Kac}.
\end{enumerate}
The sums in these identities are finite when evaluated on a fixed vector,
by the truncation axiom.

The \emph{$\lambda$-bracket} and the \emph{normally ordered product} are
\[
  [a_\lambda b]\ceq\sum_{n\ge0}\frac{\lambda^n}{n!}\,a_{(n)}b\in\clA[\lambda],
  \quad
  {:}ab{:}\ceq a_{(-1)}b .
\]
The singular part of the expansion of $Y(a,z)Y(b,w)$ at $z=w$ is
$\sum_{n\ge0}Y(a_{(n)}b,w)(z-w)^{-n-1}$.
Thus the $\lambda$-bracket records precisely
the coefficients of this singular part,
and normally ordered products are nested to the right,
${:}abc{:}\ceq{:}a{:}bc{:}{:}$.
By \ref{i:va:T}, the negative products are
$a_{(-n-1)}b=\frac{1}{n!}{:}(T^na)\,b{:}$ for $n\ge0$.
In this language, \ref{i:va:T}--\ref{i:va:skew} for nonnegative indices
become sesquilinearity $[Ta_\lambda b]=-\lambda[a_\lambda b]$,
$[a_\lambda Tb]=(\lambda+T)[a_\lambda b]$,
skewsymmetry $[b_\lambda a]=-[a_{-\lambda-T}b]$
and the Jacobi identity
$[a_\lambda[b_\mu c]]-[b_\mu[a_\lambda c]]=[[a_\lambda b]_{\lambda+\mu}c]$.
We will use three identities for the normally ordered product.
First, \ref{i:va:skew} with $n=-1$ gives the \emph{quasi-commutativity identity}
\begin{align}\label{eq:quasi-comm}
  {:}ab{:}-{:}ba{:}
  =\sum_{j\ge0}\frac{(-1)^j}{(j+1)!}\,T^{j+1}\bigl(a_{(j)}b\bigr).
\end{align}
Second, \ref{i:va:assoc} with $n=-1$ gives the \emph{quasi-associativity
identity}
\begin{align}\label{eq:quasi-assoc}
  {:}{:}ab{:}c{:}-{:}a{:}bc{:}{:}
 =\sum_{j\ge0}\bigl(a_{(-j-2)}\,b_{(j)}c+b_{(-j-2)}\,a_{(j)}c\bigr).
\end{align}
Finally, summing the commutator formula \ref{i:va:comm} with $n=-1$
over the nonnegative modes of $a$ gives
the \emph{non-commutative Wick formula} \cite[(3.3.12)]{Kac}
\begin{align}\label{eq:wick}
  [a_\lambda{:}bc{:}]
 ={:}[a_\lambda b]\,c{:}+{:}b\,[a_\lambda c]{:}
 +\int_0^\lambda[[a_\lambda b]_\mu c]\,\dd\mu .
\end{align}

The zero modes give the quantum counterpart of \eqref{eq:2:lmd0cnv}.
\begin{lem}\label[lem]{lem:3:zero-modes}
For $a,b\in\clA$, the zero modes are derivations of all products,
commute with $T$, and $(Ta)_{(0)}=0$.
They satisfy $[a_{(0)},b_{(0)}]=(a_{(0)}b)_{(0)}$ and
\begin{align}\label{eq:Gamma-def}
 a_{(0)}b+b_{(0)}a&=T\Gamma(a,b),\\
 \Gamma(a,b)&\ceq\sum_{n\ge1}\frac{(-1)^{n+1}}{n!}T^{n-1}(b_{(n)}a).
 \label{eq:Gamma-series}
\end{align}
Writing $\int a$ for the class in $\clA/T\clA$, the bracket
$[\int a,\int b]\ceq\int a_{(0)}b$ gives a Lie algebra structure,
acting on $\clA$ by zero modes.
\end{lem}

\begin{proof}
The derivation and commutator identities are \ref{i:va:comm} with $m=0$.
Translation covariance gives $(Ta)_{(0)}=0$ and $[T,a_{(0)}]=0$.
Skewsymmetry gives \eqref{eq:Gamma-def}, and these identities induce the
Lie bracket and its action (\cite[Proposition~1.24~(b)]{BDSK}).
\end{proof}

A \emph{graded vertex algebra} is a vertex algebra
with a grading $\clA=\bigoplus_{w\in\bbZ_{\ge0}}\clA_w$
by finite-dimensional subspaces,
such that $\one\in\clA_0$, $T\clA_w\subset\clA_{w+1}$, and
$a_{(n)}\clA_{w'}\subset\clA_{w+w'-n-1}$ for $a\in\clA_w$.
We call $w$ the \emph{conformal weight} of $a\in\clA_w$ and
write $\Delta_a\ceq w$.
In particular, $a_{(0)}$ shifts the conformal weight by $\Delta_a-1$,
and $a_{(0)}b$ has conformal weight $\Delta_a+\Delta_b-1$.
We call $\clA$ \emph{conformally graded} if moreover $\clA_0=\Bbbk\one$
and there is $\omega\in\clA_2$ with $\omega_{(0)}=T$ and
$\omega_{(1)}|_{\clA_w}=w\,\id$.

\begin{lem}[Kernel of $T$]
\label[lem]{lem:kerT}
Let $\clA$ be a conformally graded vertex algebra over $\Bbbk$
with translation operator $T$.
Then $\ker T=\Bbbk\one$.
In particular, $T$ is injective on $\bigoplus_{w>0}\clA_w$.
\end{lem}

\begin{proof}
By translation covariance and skewsymmetry
\cite[Corollary~3.1.6, Proposition~3.2.5]{FBZ},
$Tv=0$ implies $v_{(n)}=0$ for $n\ne-1$ and hence $\omega_{(1)}v=0$.
Thus $v\in\clA_0=\Bbbk\one$.
Conversely, $T\one=0$.
\end{proof}

%%%%%%%%%%%%%%%%%%%%%%%%%%%%%%%%%%%%%%%%%%%%%%%%%%%%%%%%%%%%%%%%%%%%%%%%%%%%%%%%
\subsection{Commuting charges and the translation operator}
\label{ss:q:descent}

Throughout \cref{ss:q:descent,ss:q:mf,ss:q:gauge}, $\clA$ is a conformally
graded vertex algebra over a field $\Bbbk$ of characteristic zero,
$\kappa\in\Bbbk^\times$ is a fixed normalization constant,
and $I$ is a totally ordered index set, possibly infinite.
Let $(\wh{h}_i)_{i\in I}$ be a family with $\wh{h}_i\in\clA_{\Delta_i}$
and $\Delta_i\ge2$ for every $i\in I$.
We call the classes $\int\wh{h}_i\in\clA/T\clA$
the \emph{charges} of these elements and assume that
\[
  [\textstyle\int\wh{h}_i,\int\wh{h}_j]=0
  \quad\text{in $\clA/T\clA$  for all $i,j\in I$.}
\]
The commutation of the charges means that each zero-mode product
$(\wh{h}_i)_{(0)}\wh{h}_j$ is in the image of $T$.
We first determine its homogeneous preimage and then use the antisymmetric
part of these preimages to construct the closed form in \cref{ss:q:mf}.
For this purpose, define the \emph{Hamiltonian derivations}
\begin{align}\label{eq:delta-i}
 \delta_i\ceq\kappa^{-1}(\wh{h}_i)_{(0)}, \quad i\in I.
\end{align}

\begin{prp}[Primitives of zero-mode products]
\label[prp]{prp:descent}
Let $\clA$ be a conformally graded vertex algebra over $\Bbbk$,
$I$ a totally ordered set, and $\kappa\in\Bbbk^\times$.
Let $\wh{h}_i\in\clA_{\Delta_i}$ ($i\in I$) with $\Delta_i\ge2$ and
assume $[\int\wh{h}_i,\int\wh{h}_j]=0$ for all $i,j\in I$ in $\clA/T\clA$.
Set $\delta_i\ceq\kappa^{-1}(\wh{h}_i)_{(0)}$ as in \eqref{eq:delta-i}.
\begin{enumerate}
\item \label{i:prp:descent:1}
Each $\delta_i$ is a derivation of all $n$-th products, and
\begin{align}\label{eq:delta-commute}
 [\delta_i,\delta_j]=0, \quad [T,\delta_i]=0.
\end{align}

\item \label{i:prp:descent:2}
For $i,j\in I$ there is a unique $\wh{J}_{ij}\in\clA_{\Delta_i+\Delta_j-2}$,
such that
\begin{align}\label{eq:quantum-J}
 (\wh{h}_i)_{(0)}\wh{h}_j=\kappa\,T\wh{J}_{ij},
 \quad\text{i.e.}\quad
 \delta_i\wh{h}_j=T\wh{J}_{ij}.
\end{align}
Without this weight condition,
the element is unique only modulo a scalar multiple of the vacuum.

\item \label{i:prp:descent:3}
Put
\begin{align}\label{eq:Bquantum}
 \wh{B}_{ij}^{\rmQ}\ceq\kappa^{-1}\Gamma(\wh{h}_i,\wh{h}_j),
\end{align}
with $\Gamma$ as in \eqref{eq:Gamma-series}.
Then
\begin{align}\label{eq:Jsum}
 \wh{J}_{ij}+\wh{J}_{ji}=\wh{B}_{ij}^{\rmQ}.
\end{align}

\item \label{i:prp:descent:4}
The antisymmetric part
\begin{align}\label{eq:KijQ}
 \wh{K}_{ij}
 \ceq\wh{J}_{ij}-\frac{1}{2}\wh{B}_{ij}^{\rmQ}
 =\frac{1}{2}(\wh{J}_{ij}-\wh{J}_{ji})
\end{align}
satisfies $\wh{K}_{ji}=-\wh{K}_{ij}$ and
\begin{align}\label{eq:Kij-derivative}
 T\wh{K}_{ij}
 =\frac{1}{2}\bigl(\delta_i\wh{h}_j-\delta_j\wh{h}_i\bigr).
\end{align}
\end{enumerate}
\end{prp}

\begin{proof}
(1) The zero modes are derivations commuting with $T$ by
\cref{lem:3:zero-modes}.
Since the charges commute, $(\wh{h}_i)_{(0)}\wh{h}_j\in T\clA$.
The zero mode of this element is zero.
The commutator formula in \cref{lem:3:zero-modes}
therefore gives $[\delta_i,\delta_j]=0$.

(2) The element $\delta_i\wh{h}_j$ belongs to $T\clA$ and has weight
$\Delta_i+\Delta_j-1$.
It consequently has a homogeneous preimage of weight $\Delta_i+\Delta_j-2$.
This weight is positive, so the preimage is unique by \cref{lem:kerT}.

(3) By \eqref{eq:Gamma-def} and \eqref{eq:quantum-J},
$T(\wh{J}_{ij}+\wh{J}_{ji})=T\wh{B}_{ij}^{\rmQ}$.
The difference $\wh{J}_{ij}+\wh{J}_{ji}-\wh{B}_{ij}^{\rmQ}$ lies in
$\ker T$ and has positive weight $\Delta_i+\Delta_j-2$.
It vanishes by \cref{lem:kerT}.

(4) The formula for $\wh{K}_{ij}$ follows from (3).
Applying $T$ and using (2) gives \eqref{eq:Kij-derivative}.
\end{proof}

Thus skewsymmetry determines the symmetric part of $\wh{J}_{ij}$.
We use $\wh{K}_{ij}$ as a coefficient in the construction of
the quantum Hamiltonian multiform in \cref{ss:q:mf}.

%%%%%%%%%%%%%%%%%%%%%%%%%%%%%%%%%%%%%%%%%%%%%%%%%%%%%%%%%%%%%%%%%%%%%%%%%%%%%%%%
\subsection{The quantum Hamiltonian multiform}
\label{ss:q:mf}

Order the formal variables by placing $x$ before the times $t_i$,
which are ordered by $I$.
An $\clA$-valued form of degree $r$ is a family of coefficients in
$\clA$ indexed by increasing $r$-tuples of these variables, written as
a formal sum of the corresponding wedges.
Its coefficients have no explicit dependence on the variables.
As in \eqref{eq:intro:dQ}, define the quantum horizontal differential by
\begin{align}\label{eq:dQ}
 \dd_{\rmQ}\ceq\dd x\wedge T+\sum_i\dd t_i\wedge\delta_i.
\end{align}
The operators act on the coefficients, and each coefficient of the image
is a finite sum even when $I$ is infinite.
Commutativity gives $\dd_{\rmQ}^2=0$ by \eqref{eq:delta-commute}.
Closure thus corresponds to classical closure on solutions and requires
no associative product on $\clA$.

For a 2-form
$\omega=\sum_i\omega_{xi}\,\dd x\wedge\dd t_i
+\sum_{i<j}\omega_{ij}\,\dd t_i\wedge\dd t_j$,
the coefficients of $\dd_{\rmQ}\omega$ are
\begin{align}\label{eq:dQ-coefficients}
  (\dd_{\rmQ}\omega)_{xij}=
  T\omega_{ij}-\delta_i\omega_{xj}+\delta_j\omega_{xi}, \quad
  (\dd_{\rmQ}\omega)_{ijk}=
  \delta_i\omega_{jk}-\delta_j\omega_{ik}+\delta_k\omega_{ij}
\end{align}
for $i<j$ in the first formula and $i<j<k$ in the second.
The conditions in three time directions follow from those involving
$x$, as the next lemma shows.

\begin{lem}[Closure criterion]
\label[lem]{lem:closure-criterion}
Let $\omega_{xi}\in\clA_{\Delta_i}$ for $i\in I$.
There is a closed $2$-form with these coefficients and with
$\omega_{ij}\in\clA_{\Delta_i+\Delta_j-2}$ if and only if
\[
 \delta_i\omega_{xj}-\delta_j\omega_{xi}\in T\clA\quad(i<j).
\]
When it exists, the form is unique.
\end{lem}

\begin{proof}
The coefficient of $\dd x\wedge\dd t_i\wedge\dd t_j$ in
\eqref{eq:dQ-coefficients} must vanish.
The stated condition is therefore necessary, and under this condition it
determines a unique homogeneous $\omega_{ij}$, since $T$ is injective in
positive weight (\cref{lem:kerT}).
It remains to prove that the other coefficients vanish.
For $i<j<k$, put
$Q_{ijk}\ceq\delta_i\omega_{jk}-\delta_j\omega_{ik}+\delta_k\omega_{ij}$.
Using $[T,\delta_i]=0$ and
$T\omega_{ij}=\delta_i\omega_{xj}-\delta_j\omega_{xi}$, we find
\[
 TQ_{ijk}=[\delta_i,\delta_j]\omega_{xk}+[\delta_j,\delta_k]\omega_{xi}
 +[\delta_k,\delta_i]\omega_{xj}=0.
\]
As $Q_{ijk}$ has positive weight $\Delta_i+\Delta_j+\Delta_k-3$, injectivity of
$T$ gives $Q_{ijk}=0$.
This proves closure, including for an infinite index set, since each coefficient
involves only finitely many indices.
\end{proof}

\begin{dfn}[Quantum Hamiltonian multiform]
\label[dfn]{def:quantum-descent-multiform}
Let $(\wh{h}_i)_{i\in I}$ be a family satisfying the hypotheses of
\cref{prp:descent}, and let $\wh{K}_{ij}$ be given by \eqref{eq:KijQ}.
The \emph{quantum Hamiltonian multiform} associated with this family
and the normalization constant $\kappa$ is the $\clA$-valued $2$-form
\begin{align}\label{eq:LQdesc}
  \wh{\scL}^{\desc} \ceq
  \frac{1}{2}\sum_i\wh{h}_i\,\dd x\wedge\dd t_i
 +\sum_{i<j}\wh{K}_{ij}\,\dd t_i\wedge\dd t_j.
\end{align}
\end{dfn}

\begin{thm}[Closure of the quantum Hamiltonian multiform]
\label[thm]{thm:quantum-descent-closure}
Let $\wh{\scL}^{\desc}$ be the form of \cref{def:quantum-descent-multiform}
for a family satisfying the assumptions of \cref{prp:descent}.
For the differential $\dd_{\rmQ}$ of \eqref{eq:dQ},
\begin{align}\label{eq:quantum-desc-closed}
 \dd_{\rmQ}\wh{\scL}^{\desc}=0.
\end{align}
\end{thm}

\begin{proof}
Equation \eqref{eq:Kij-derivative} gives 
$T\wh{K}_{ij}=\frac{1}{2}(\delta_i\wh{h}_j-\delta_j\wh{h}_i)$.
Thus \cref{lem:closure-criterion} applies to $\omega_{xi}=\wh{h}_i/2$ and
$\omega_{ij}=\wh{K}_{ij}$.
\end{proof}

The construction of \eqref{eq:LQdesc} is a vertex-algebra analogue of
the Hamiltonian multiforms of \cite{V}.
In \cref{ss:coh:horizontal,ss:coh:weightzero}, we will use the closure
criterion to classify horizontal cohomology classes, distinguishing
the classes of these Hamiltonian forms from the Lagrangian class.

%%%%%%%%%%%%%%%%%%%%%%%%%%%%%%%%%%%%%%%%%%%%%%%%%%%%%%%%%%%%%%%%%%%%%%%%%%%%%%%%
\subsection{Changes by exact forms}
\label{ss:q:gauge}

Let $f_i\in\clA_{\Delta_i-1}$ for each $i\in I$.
Replacing $\wh{h}_i$ by $\wh{h}_i+Tf_i$ leaves the zero modes unchanged.
By \eqref{eq:quantum-J}, $\wh{J}_{ij}$ changes by $\delta_i f_j$,
so the Hamiltonian multiform changes by
\begin{align}\label{eq:quantum-gauge}
 \dd_{\rmQ}\Bigl(\frac{1}{2}\sum_i f_i\,\dd t_i\Bigr).
\end{align}
An exact change $\dd_{\rmQ}(f\,\dd x)$, by contrast, need not preserve
the charges when the differential is held fixed.

%%%%%%%%%%%%%%%%%%%%%%%%%%%%%%%%%%%%%%%%%%%%%%%%%%%%%%%%%%%%%%%%%%%%%%%%%%%%%%%%
\subsection{The quasi-classical limit}
\label{ss:q:qcl}

Let $\hbar$ be a formal variable and let $\clA$ be a conformally graded
vertex algebra over $\bbC\dpr{\hbar}$.
To take its classical limit, we choose a module over $\bbC\dbr{\hbar}$
on which all products are defined
and whose nonnegative products vanish modulo $\hbar$.
The quotient modulo $\hbar$ is then a commutative differential algebra.
Division of the $\lambda$-bracket by $\hbar$
before reduction provides a PVA structure.
We also need to know when an element in the image of $T$ has a preimage
in the chosen module.

\begin{dfn}\label[dfn]{dfn:classical-form}
Let $\hbar$ be a formal variable and
$\clA$ a conformally graded vertex algebra over $\bbC\dpr{\hbar}$.
A \emph{$\bbC\dbr{\hbar}$-form of $\clA$ with commutative reduction} is
a $\bbC\dbr{\hbar}$-submodule $\clA_\hbar\subset\clA$ satisfying
the following conditions.
\begin{clist}
\item \label{i:dfn:classical-form:1}
$\clA_\hbar=\bigoplus_w\clA_{\hbar,w}$ with
$\clA_{\hbar,w}\ceq\clA_\hbar\cap\clA_w$,
each $\clA_{\hbar,w}$ is a free $\bbC\dbr{\hbar}$-module spanning $\clA_w$
over $\bbC\dpr{\hbar}$, and $\clA_{\hbar,0}=\bbC\dbr{\hbar}\one$.

\item \label{i:dfn:classical-form:2}
$\clA_\hbar$ is closed under $T$ and all $n$-th products.

\item \label{i:dfn:classical-form:3}
$a_{(n)}b\in\hbar\clA_\hbar$ for all $a,b\in\clA_\hbar$ and $n\ge0$.
\end{clist}
\end{dfn}

For such a form we put $V\ceq\clA_\hbar/\hbar\clA_\hbar$,
write $a\mto\ol{a}$ for the reduction map,
and write $\pd$ for the endomorphism of $V$ induced by $T$.
The space $V=\bigoplus_wV_w$ is graded, and $V_0=\bbC$.
Recall from \cref{dfn:cl:pva} that a PVA structure on a differential algebra
is a $\lambda$-bracket satisfying sesquilinearity, skewsymmetry,
the Jacobi identity and the Leibniz rule \cite[Definitions~1.13 and~1.14]{BDSK}.

\begin{lem}[Quasi-classical limit]
\label[lem]{lem:qcl}
Let $\clA_\hbar\subset\clA$ be a form as in \cref{dfn:classical-form}.
Set $V\ceq\clA_\hbar/\hbar\clA_\hbar$, write $a\mto\ol a$ for reduction,
and let $\pd$ be the operator induced by $T$ on $V$.
\begin{enumerate}
\item \label{i:lem:qcl:1}
For $a,b\in\clA_\hbar$, the product $\ol{a}\,\ol{b}\ceq\ol{{:}ab{:}}$
makes $V$ a commutative associative unital $\bbC$-algebra,
$\pd$ is a derivation of it, and
\begin{align}\label{eq:formal-classical-limit}
  \{\ol{a}_\lambda\ol{b}\}\ceq\ol{\hbar^{-1}[a_\lambda b]}
\end{align}
is a PVA structure on $(V,\pd)$.
In particular, $\ol{\hbar^{-1}a_{(0)}b}=\{\ol{a}_\lambda\ol{b}\}|_{\lambda=0}$.

\item \label{i:lem:qcl:2}
Assume that $\pd$ is injective on $\bigoplus_{w>0}V_w$.
If $x\in\clA$ has positive conformal weight and $Tx\in\clA_\hbar$,
then $x\in\clA_\hbar$.
Equivalently, $T\clA\cap\clA_\hbar=T\clA_\hbar$ in positive weight.
\end{enumerate}
\end{lem}

\begin{proof}
(1) The identities \eqref{eq:quasi-comm} and \eqref{eq:quasi-assoc}
make the reduced product commutative and associative by condition
\ref{i:dfn:classical-form:3}.
Its unit is $\ol\one$ and $\pd$ is a derivation.
The rescaled bracket is independent of the lifts, since replacing a lift
by an element of $\hbar\clA_\hbar$ changes the bracket before rescaling
by an element of $\hbar^2\clA_\hbar[\lambda]$.
Sesquilinearity and skewsymmetry descend after division by $\hbar$,
and Jacobi after division by $\hbar^2$.
The integral term in
\eqref{eq:wick} is in $\hbar^2\clA_\hbar[\lambda]$, so the Leibniz rule
follows after division by $\hbar$ and reduction.

(2) If $x\notin\clA_\hbar$, let $m>0$ be minimal with
$x'\ceq\hbar^mx\in\clA_\hbar$.
Then $x'\notin\hbar\clA_\hbar$, so $\ol{x}'\ne0$ has positive weight,
whereas $\pd\ol{x}'=\ol{\hbar^mTx}=0$, a contradiction.
\end{proof}

%%%%%%%%%%%%%%%%%%%%%%%%%%%%%%%%%%%%%%%%%%%%%%%%%%%%%%%%%%%%%%%%%%%%%%%%%%%%%%%%
\begin{rmk}\label[rmk]{rem:not-lagrangian}
If the densities belong to a form as in \cref{dfn:classical-form} and
$\kappa=\hbar$, the rescaled zero modes preserve the form by
\cref{lem:qcl}.
When the induced translation is injective in positive weight,
\cref{lem:qcl}~\ref{i:lem:qcl:2} ensures that the homogeneous primitives
$\wh{J}_{ij}$ also belong to the form.
The classical limit is therefore a closed Hamiltonian multiform.
Its spatial coefficients are $h_i/2$, rather than the Lagrangian
coefficients \eqref{eq:2:Lxi}.
\end{rmk}

%%%%%%%%%%%%%%%%%%%%%%%%%%%%%%%%%%%%%%%%%%%%%%%%%%%%%%%%%%%%%%%%%%%%%%%%%%%%%%%%
%%%%%%%%%%%%%%%%%%%%%%%%%%%%%%%%%%%%%%%%%%%%%%%%%%%%%%%%%%%%%%%%%%%%%%%%%%%%%%%%
\section{The Virasoro vertex algebra and quantum KdV Hamiltonians}
\label{s:vir}

In order to apply \cref{s:q} to the quantum KdV hierarchy, we need a
family of commuting charges defined over the rational function field
$\bbQ(c)$, together with control of their classical limits.
A family defined only at a fixed central charge would not suffice for
our purposes, because the construction in \cref{s:euler} differentiates
the densities with respect to a parameter on which $c$ depends.
Moreover, the normalization of these densities determines the time
rescalings in the classical limit.
We first identify the Poisson vertex algebra obtained from
the Virasoro vertex algebra as $c\to\infty$.
Starting from the existence theorem of Feigin and Frenkel,
we then prove the required rationality and uniqueness statements.
Finally, we specify the density representatives
of the charges $I_3$ and $I_5$.

%%%%%%%%%%%%%%%%%%%%%%%%%%%%%%%%%%%%%%%%%%%%%%%%%%%%%%%%%%%%%%%%%%%%%%%%%%%%%%%%
\subsection{The Virasoro vertex algebra and its classical limit}
\label{ss:q:vir}

We use the vacuum representation of the Virasoro algebra to make the
central-charge dependence explicit.
Rescaling its generator gives a form over the power series ring whose
classical limit has the second KdV Poisson bracket, up to a constant factor.

The universal Virasoro vertex algebra $\Vir^c$ over $\Bbbk$ is the
vacuum module for the Virasoro algebra at central charge $c$, induced
from the subalgebra generated by the central element and $L_n$ for
$n\ge-1$, with the latter acting trivially.
Its relations and PBW basis are
\begin{gather}
\notag
 [L_m,L_n]=(m-n)L_{m+n}+\frac{m^3-m}{12}\delta_{m+n,0}c. \\ 
\label{eq:3:VirPBW}
  L_{-n_1}\cdots L_{-n_k}\vac,\quad n_1\ge\cdots\ge n_k\ge2,\quad k\ge0.
\end{gather}
The generator $L\ceq L_{-2}\vac$ has modes $L_{(n)}=L_{n-1}$, and
$T=L_{-1}$ (\cite[\S2.5.6]{FBZ}).
The conformal weight of a PBW vector is its $L_0$-eigenvalue $\sum_r n_r$.
Thus $L$ supplies the conformal grading.
In particular $\Vir^c_0=\Bbbk\one$ and $\Vir^c_1=0$.

The $\lambda$-bracket of the generator is
\begin{align}\label{eq:virasoro}
  [L_\lambda L]=(T+2\lambda)L+\frac{c}{12}\lambda^3 .
\end{align}

%%%%%%%%%%%%%%%%%%%%%%%%%%%%%%%%%%%%%%%%%%%%%%%%%%%%%%%%%%%%%%%%%%%%%%%%%%%%%%%%
The convention of right-nested normal ordering gives
${:}L^n{:}=L_{-2}^n\vac$ and ${:}(TL)^2{:}=L_{-3}^2\vac$.

\subsubsection*{The large-$c$ limit.}

Now let $\Bbbk\ceq\bbC\dpr{\hbar}$, put $c\ceq6/\hbar$, and set
\begin{align}\label{eq:scaling}
 u\ceq-\hbar L=-\frac{6}{c}L \in \Vir^c.
\end{align}
By \eqref{eq:virasoro},
\begin{align}\label{eq:u-bracket}
  [u_\lambda u]=\hbar\Bigl(-(T+2\lambda)u+\frac{1}{2}\lambda^3\Bigr).
\end{align}
Let $\Vir_\hbar\subset\Vir^c$ be the $\bbC\dbr{\hbar}$-span of
\begin{align}\label{eq:u-PBW}
  u_{(-n_1)}\cdots u_{(-n_k)}\one,
  \quad n_1\ge\dotsb\ge n_k\ge1,\ k\ge0.
\end{align}
Since $u_{(-n)}=-\hbar L_{-n-1}$,
these vectors are $(-\hbar)^k$ times the PBW basis vectors,
so they form a basis of $\Vir^c$ over $\bbC\dpr{\hbar}$.
Let $\clV\ceq\bbC[u_0,u_1,u_2,\ldots]$, $u_m\ceq\pd^mu$,
be the algebra of differential polynomials of \cref{ss:cl:pva},
graded by assigning the conformal weight $m+2$ to $u_m$.

\begin{lem}\label[lem]{lem:4:Vir-cl}
Let $c\ceq6/\hbar$ over $\bbC\dpr{\hbar}$, $u\ceq-\hbar L$, and let
$\Vir_\hbar$ be the $\bbC\dbr{\hbar}$-span of the basis \eqref{eq:u-PBW}.
Let $\clV$ be the differential algebra of \cref{dfn:cl:local}.
The submodule $\Vir_\hbar\subset\Vir^c$ satisfies the conditions of
\cref{dfn:classical-form}.
The map sending \eqref{eq:u-PBW} to
$\prod_ru_{n_r-1}/(n_r-1)!$ induces an isomorphism of differential algebras
$\Vir_\hbar/\hbar\Vir_\hbar\cong\clV$,
and the PVA structure of \cref{lem:qcl} on $\clV$ is determined by
$\{u_\lambda u\}=\frac{1}{2}\lambda^3-2u\lambda-u_x$,
hence its Hamiltonian operator is
\[
  H_{\Vir}\ceq\frac{1}{2}\pd^3-2u\pd-u_x=-\frac{1}{2}H_1.
\]
Moreover, $\pd$ is injective on $\bigoplus_{w>0}\clV_w$.
\end{lem}

\begin{proof}
The commutator formula \ref{i:va:comm} and \eqref{eq:u-bracket} give
\[
  [u_{(m)},u_{(n)}]=\hbar\bigl((n-m)\,u_{(m+n-1)}
  +3\tbinom{m}{3}\delta_{m+n,2}\bigr).
\]
Moving a nonnegative mode through a product of negative modes introduces
at least one factor of $\hbar$, since the nonnegative mode annihilates
the vacuum.
Reordering negative modes produces terms of smaller PBW length, so all
modes of $u$ preserve $\Vir_\hbar$ and nonnegative modes have image in
$\hbar\Vir_\hbar$.
The same holds for derivatives of $u$ by \ref{i:va:T} and for normally
ordered products by \ref{i:va:assoc}, since each summand of a nonnegative
mode contains a nonnegative mode of one factor.
Induction proves the assertions for every PBW monomial.
Also $T=-\hbar^{-1}u_{(0)}$ preserves $\Vir_\hbar$.
Thus \cref{lem:qcl} applies.
The images of the PBW vectors give precisely the monomials in the derivatives
of $u$, using $u_{(-n)}a={:}(T^{n-1}u)a{:}/(n-1)!$.
The bracket follows from \eqref{eq:u-bracket}, and injectivity of the
induced translation operator in positive weight follows from
\cref{lem:cl:kernel}.

\end{proof}

Thus the Virasoro vertex algebra quantizes the second KdV bracket up to
the factor $-1/2$, as in \cite[\S2]{FF90}.

%%%%%%%%%%%%%%%%%%%%%%%%%%%%%%%%%%%%%%%%%%%%%%%%%%%%%%%%%%%%%%%%%%%%%%%%%%%%%%%%
\subsection{Existence, rationality and classical limits of the Hamiltonians}

We start with the existence of commuting charges and then use the
classical conservation laws to control their representatives over the
rational function field.

\begin{prp}[Feigin--Frenkel]
\label[prp]{prp:FF}
Outside a countable union of proper exceptional sets of $c\in\bbC$,
there are elements $\wh{h}_{2n-1}\in\Vir^c_{2n}$, $n\ge1$,
with $\wh{h}_1=L$,
whose charges $I_{2n-1}\ceq\int\wh{h}_{2n-1}$ are nonzero and mutually
commute in the Lie algebra $\Vir^c/T\Vir^c$ of \cref{lem:3:zero-modes},
i.e.\ $(\wh{h}_{2m-1})_{(0)}\wh{h}_{2n-1}\in T\Vir^c$ for all $m,n\ge1$.
For a fixed finite collection of indices, the assertion holds for
generic $c$.
\end{prp}

\begin{proof}
By \cite[Theorem~4.7.3]{FF}, the quantum affine Toda integrals for
$\widehat{\mathfrak{sl}}_2$ commute and occur in each positive odd degree,
since the exponent is $1$ modulo the Coxeter number $2$.
They belong to the Lie algebra of local integrals for the finite-type
$\mathcal W$-algebra, as explained in \cite[\S4.8.4]{FF}.
By \cite[Proposition~4.4.4 and Corollary~4.4.5]{FF}, this Lie algebra
is the quotient of $\Vir^{c(\beta)}$ by total derivatives and constants,
where $c(\beta)=13-3\beta^2-12\beta^{-2}$.
Degree $i$ of a residue corresponds to conformal weight $i+1$, so
constants do not affect these classes.
In weight two we may choose $L$, whose zero mode is $T$.
For finitely many weights the exceptional sets of $\beta$ are finite
by the polynomial dependence of the graded complexes in \cite[\S4.7]{FF}.
Their images under the nonconstant rational function $c(\beta)$ are finite.
Taking all weights gives at most countably many exceptional values of $c$.
\end{proof}

For the classical limit in \cite[\S4.3.9]{FF}, one uses the deformation
parameter $\beta$.
We instead need representatives rational in $c$ whose classical limits after
\eqref{eq:scaling} are nonzero classical charges.
This allows us to work over $\bbC\dpr{\hbar}$ before passing to free fields.
We use \cref{prp:FF} for existence and the classical conservation-law
classification \cite{KMGZ} for rationality and uniqueness.
The proof by symmetric polynomials also prepares the calculation of
\cref{s:coh}.

Use the Lenard--Magri sequence fixed in \cref{dfn:cl:kdv}.
For $n\ge1$, the weights of $h_n$ and $g_n$ are $2n+2$ and $2n$,
respectively, by \cref{prp:cl:kdv-densities} and \eqref{eq:2:delta}.
We set $h_0\ceq u$.
The derivation $X_2$ commutes with $\pd$ and raises the weight by $3$,
so it induces maps $(\clV/\pd\clV)_w\to(\clV/\pd\clV)_{w+3}$.

\begin{lem}[Conserved densities of KdV]
\label[lem]{lem:kdv-conserved}
Let $(h_n)_{n\ge1}$ and $X_n$ be as in \cref{dfn:cl:kdv}, with
the grading of \cref{prp:cl:kdv-densities}, and set $h_0\ceq u$.
Let $w\ge1$ and use the endomorphism of $\clV/\pd\clV$ induced by $X_2$.
For odd $w$, $\ker(X_2\colon(\clV/\pd\clV)_w\to(\clV/\pd\clV)_{w+3})=0$.
For even $w$, this kernel is one-dimensional with basis $\intf{h_{w/2-1}}$.
\end{lem}

\begin{proof}
For $d\ge1$, send each monomial $u_{k_1}\cdots u_{k_d}$ to the
symmetrization of $\xi_1^{k_1}\cdots\xi_d^{k_d}$.
This identifies the polynomial-degree-$d$ part of $\clV$ with the ring
$\bbC[e_1,\ldots,e_d]$ of symmetric polynomials, where $e_k$ is the
$k$-th elementary symmetric polynomial.
The derivative acts as multiplication by $e_1\ceq\sum_r\xi_r$.
For any polynomial $Q$, the derivation $X_{Q(\pd)u}$ acts by
multiplication by $\sum_rQ(\xi_r)$.
Passing to the quotient by $\pd$ therefore gives $\bbC[e_2,\ldots,e_d]$,
in which weight $w$ corresponds to degree $w-2d$.
We use the same method in \cref{ss:coh:KH}.
The degree-preserving part of $X_2$ acts by $-3e_3$ and the nonlinear
part raises degree.
For $d\ge3$, multiplication by $e_3$ is injective.
Hence a nonzero kernel element has lowest degree at most two.
The degree-one component occurs only in weight $2$, while the
degree-two component $\bbC[e_2]$ has dimension one in each even weight
at least $4$.
Neither has a component in odd weight.
Projection to these components is injective on the kernel, giving the
upper bound.
The class of $h_0=u$ is conserved and nonzero.
For $m\ge1$, the class of $h_m$ is conserved by involutivity, and its
variational derivative is nonzero.
Indeed $g_1=u$ and $H_1g_m$ cannot vanish for nonzero $g_m$ of positive
weight, since its lowest-degree term is $-\pd^3$ applied to that of $g_m$.
The recursion then gives $g_{m+1}\ne0$.

\end{proof}

We now regard $\Vir^c$ as a vertex algebra over the field
$\bbQ(c)$ of rational functions.
Its PBW basis and all structure constants are defined over $\bbQ[c]$.
For $c_0\in\bbC$, an element of $\Vir^c$ whose PBW coefficients lie
in $\bbQ[c]$ specializes to an element of $\Vir^{c_0}$ by substituting $c=c_0$.
Let $A\ceq{:}L^2{:}$, and for $w\ge1$, we denote by
\[
  Z_w \ceq
  \bigl\{\textstyle\int x\in(\Vir^c/T\Vir^c)_w \bigm| [\int A,\int x]=0\bigr\}
\]
the \emph{centralizer} of $\int A$.
We also define $Z_w(c_0)\subset(\Vir^{c_0}/T\Vir^{c_0})_w$ in the same way.

\begin{prp}[Rationality and classical limit]
\label[prp]{prp:FF-rational}
Let $c$ be an indeterminate, and let $\Vir^c$ be the universal Virasoro
vertex algebra over $\bbQ(c)$.
Let $Z_w$ and $Z_w(c_0)$ be the weight-$w$ centralizers of
the class of $A={:}L^2{:}$ over $\bbQ(c)$ and at $c=c_0$, respectively.
Let $n\ge1$ and $w\ceq2n$.
Let $h_m$ ($m\ge1$) be the KdV densities of \cref{dfn:cl:kdv},
and set $h_0\ceq u$.
\begin{enumerate}
\item \label{i:prp:FF-rational:1}
$\dim_{\bbQ(c)}Z_w=1$, and $\dim_\bbC Z_w(c_0)=1$
for all but finitely many $c_0\in\bbC$.
Moreover $Z_w$ is spanned by $\int\wh{h}^{\rat}_{2n-1}$ for some
$\wh{h}^{\rat}_{2n-1}\in\Vir^c_w$ whose PBW coefficients lie in $\bbQ[c]$.

\item \label{i:prp:FF-rational:2}
For generic $c_0\in\bbC$, the density $\wh{h}_{2n-1}$ of \cref{prp:FF} is
congruent modulo $T\Vir^{c_0}$ to a nonzero multiple of
the specialization of $\wh{h}^{\rat}_{2n-1}$ at $c=c_0$.
Moreover $[\int\wh{h}^{\rat}_{2m-1},\int\wh{h}^{\rat}_{2n-1}]=0$
in $\Vir^c/T\Vir^c$ over $\bbQ(c)$ for all $m,n\ge1$.

\item \label{i:prp:FF-rational:3}
Over $\bbC\dpr{\hbar}$ with $c=6/\hbar$, let
$M_w\subset(\Vir^c/T\Vir^c)_w$ be the image of $\Vir_{\hbar,w}$,
where $\Vir_\hbar$ is the form of \cref{lem:4:Vir-cl}.
Then $M_w$ is a free $\bbC\dbr{\hbar}$-module
with $M_w/\hbar M_w=(\clV/\pd\clV)_w$, and there is $N\in\bbZ$ such that
$\int\hbar^N\wh{h}^{\rat}_{2n-1}$ lies in $M_w$
and its image in $(\clV/\pd\clV)_w$ is a nonzero multiple of $\intf{h_{n-1}}$.
\end{enumerate}
\end{prp}

\begin{proof}
The proof has three parts.
First, the classical limit gives an upper bound on the dimension of $Z_w$.
Second, the existence theorem at generic central charge gives
a lower bound by specialization of a matrix over $\bbQ[c]$.
Finally, the image of a suitably rescaled generator in the classical quotient
gives the classical Hamiltonian.

\emph{The upper bound.}
We first show $\dim Z_w\le1$.
Since $\Vir^c$, $T$ and $A_{(0)}$ are defined over $\bbQ(c)$,
the dimension of $Z_w$ does not change under the field extension
$\bbQ(c)\inj\bbC\dpr{\hbar}$, $c\mto6/\hbar$,
so we may work over $\bbC\dpr{\hbar}$.
By \cref{lem:4:Vir-cl} and \cref{lem:qcl}~\ref{i:lem:qcl:2},
$M_w=\Vir_{\hbar,w}/T\Vir_{\hbar,w-1}$ is a finitely generated torsion-free,
hence free, $\bbC\dbr{\hbar}$-module, whose rank is $\dim(\Vir^c/T\Vir^c)_w$.
Moreover,
\begin{align}\label{eq:4:M-reduction}
  M_w/\hbar M_w=\clV_w/\pd\clV_{w-1}.
\end{align}
The element $\hbar^2A={:}u^2{:}$ lies in $\Vir_\hbar$,
so by \cref{dfn:classical-form}~\ref{i:dfn:classical-form:3} the operator
$\delta\ceq\hbar^{-1}(\hbar^2A)_{(0)}=\hbar A_{(0)}$ preserves $\Vir_\hbar$.
It commutes with $T$, so it induces
$D\colon M_w\to M_{w+3}$, whose kernel over $\bbC\dpr{\hbar}$ is $Z_w$.
By \cref{lem:qcl}~\ref{i:lem:qcl:1} and \eqref{eq:2:lmd0cnv},
the operator induced by $\delta$ on $\clV$ is
$\{(u^2)_\lambda\,\cdot\,\}_{H_{\mathrm{Vir}}}|_{\lambda=0}
=X_{H_{\mathrm{Vir}}(2u)}=X_{-H_1g_1}=-X_2$,
where we used \eqref{eq:2:lgkdv}.
Hence the induced operator $\ol{D}$ on $M_w/\hbar M_w$ is
$-X_2$ on $(\clV/\pd\clV)_w$.
The rank of $D$ over the fraction field is at least the rank of $\ol D$,
since a nonzero minor of the latter lifts to a unit minor of $D$.
The source module is free, 
so $\dim Z_w\le\dim\ker\ol D\le1$ by \cref{lem:kdv-conserved}.

\emph{Specialization and rationality.}
In the PBW basis, $T=L_{-1}$ has a matrix over $\bbQ$ independent of $c$.
Indeed, commuting $L_{-1}$ past negative modes and reordering the result
requires no central terms.
For each weight $v$, the quotient
$(\Vir^c/T\Vir^c)_v$ is therefore obtained by extension of scalars from a
fixed rational vector space $U_v$, the quotient of the rational span of
the weight-$v$ PBW vectors by the image of $T$ in that weight.
The same $U_v$ works at every specialization $c=c_0$.
The map induced by $A_{(0)}$ on $U_w\otimes\bbQ(c)$ has a matrix with
entries in $\bbQ[c]$, since the Virasoro relations are polynomial in $c$.
Its rank is unchanged outside the finite zero set of a nonzero maximal minor.
Consequently $\dim Z_w(c_0)=\dim Z_w$ for all but finitely many $c_0$.

The quotient in weight $4$ is spanned by $\int A$, since
$TL_{-3}\vac=2L_{-4}\vac$.
By \cref{prp:FF}, for generic $c_0$ the
nonzero charge $\int\wh{h}_3$ is a multiple of $\int A$ and the nonzero
charge $\int\wh{h}_{2n-1}$ belongs to $Z_w(c_0)$.
Thus $\dim Z_w\ge1$, and the upper bound gives equality.
Choose a representative $x\ceq\wh{h}^{\rat}_{2n-1}$ of a generator of $Z_w$
with polynomial PBW coefficients, by clearing denominators.
Its class in $U_w\otimes\bbQ[c]$ is nonzero and hence specializes to a
nonzero class for all but finitely many $c_0$.
This proves
\ref{i:prp:FF-rational:1} and the first assertion of
\ref{i:prp:FF-rational:2}.
For the commutation assertion, the class of
$(\wh{h}^{\rat}_{2m-1})_{(0)}\wh{h}^{\rat}_{2n-1}$ 
has polynomial coordinates in $U_{2m+2n-1}\otimes\bbQ[c]$.
They vanish at infinitely many $c_0$ by
\cref{prp:FF} and the first assertion, so they vanish identically.

\emph{The classical limit.}
We prove \ref{i:prp:FF-rational:3}.
Use the free module $M_w$ and the quotient in \eqref{eq:4:M-reduction}.
Since $\int x\ne0$ in $M_w\otimes_{\bbC\dbr{\hbar}}\bbC\dpr{\hbar}$,
there exists $N\in\bbZ$ such that
$\int\hbar^Nx \in M_w \setminus\hbar M_w$.
Its image in $(\clV/\pd\clV)_w$ is therefore nonzero
and lies in $\ker\bar{D}=\ker X_2$, since $D(\int\hbar^Nx)=0$.
By \cref{lem:kdv-conserved},
this image is a nonzero multiple of $\intf{h_{n-1}}$.
\end{proof}

By \cref{prp:FF-rational}~\ref{i:prp:FF-rational:2},
we may and do replace the densities of \cref{prp:FF} by
$\wh{h}_{2n-1}\ceq\wh{h}^{\rat}_{2n-1}$ for $n\ge2$, while keeping $\wh{h}_1=L$.
These densities have coefficients in $\bbQ[c]$,
and their charges commute over $\bbQ(c)$.
Hence the charges commute in $\Vir^c$
after base change to any field containing $\bbQ(c)$,
in particular to $\bbC\dpr{\hbar}$ with $c=6/\hbar$.

By \cref{prp:FF-rational}, these classes are unique up to normalization
in each weight and have the classical limits given there.
We call
$\{\wh{h}_{2n-1}\}_{n\ge2}$ the \emph{Feigin--Frenkel family}, writing
$\wh{h}_i$ for its member of weight $\Delta_i=i+1$.
The density $\wh{h}_1=L$ generates translations, $L_{(0)}=T$.
We next specify representatives in weights $4$ and $6$.

%%%%%%%%%%%%%%%%%%%%%%%%%%%%%%%%%%%%%%%%%%%%%%%%%%%%%%%%%%%%%%%%%%%%%%%%%%%%%%%%
\subsection{The first two nontrivial charges}

We need explicit representatives only for $I_3$ and $I_5$.
Put
\begin{align}\label{eq:3:ABC}
 A\ceq{:}L^2{:},\quad B\ceq{:}L^3{:}-\frac{c+2}{12}{:}(TL)^2{:}.
\end{align}
These are representatives on the plane rather than the cylinder of
\cite{BLZ}.
The weight-$4$ quotient is spanned by the class of $A$ by the PBW basis.
The identity $A_{(0)}B=TQ_{35}$ follows by applying
$A_{(0)}=2\sum_{k\ge-1}L_{-3-k}L_k$ to
$B=(L_{-2}^3-(c+2)L_{-3}^2/12)\vac$ and using the Virasoro relations.
The primitive $Q_{35}\in\Vir^c_8$ is given explicitly by
\begin{align}\label{eq:app:Q35}
\begin{split}
  Q_{35}={}
  &\Bigl(\frac{9}{2}L_{-2}^4+(c + 11)L_{-4}L_{-2}^2-(c + 2)L_{-3}^2L_{-2} \\
  &      +3 (c + 4)L_{-6}L_{-2}-\frac{(c - 1) (c + 14)}{6}L_{-5}L_{-3}
         +\frac{c^2 + c - 29}{18}L_{-4}^2 \\
  &      -\frac{19 c^2 - 227 c + 226}{42}L_{-8}\Bigr)\vac .
\end{split}
\end{align}
The images of $\hbar^2 A$ and $-\hbar^3 B$ in $\clV$ are $u^2$ and
$u^3+u_x^2/2$, respectively, by \eqref{eq:scaling} and
\cref{lem:4:Vir-cl}.
In particular their classes are nonzero, by the variational derivative.
The one-dimensional centralizers of \cref{prp:FF-rational} thus identify
these with the Feigin--Frenkel charges up to normalization.
We choose $\wh{h}_3\ceq A$ and $\wh{h}_5\ceq B$.

%%%%%%%%%%%%%%%%%%%%%%%%%%%%%%%%%%%%%%%%%%%%%%%%%%%%%%%%%%%%%%%%%%%%%%%%%%%%%%%%
%%%%%%%%%%%%%%%%%%%%%%%%%%%%%%%%%%%%%%%%%%%%%%%%%%%%%%%%%%%%%%%%%%%%%%%%%%%%%%%%
\section{The free-field realization and the closure equations}
\label{s:ff}

The quantum Hamiltonian multiform does not account for the kinetic term
(\cref{rem:not-lagrangian}).
We use the Heisenberg generator in the free-field realization to recover
this term without adjoining a potential to the vertex algebra.
We then choose a lattice to control the classical limits of the densities
and derivations, and formulate the equations for corrections that ensure
closure without changing the classical limit up to an exact form.
Sections~\ref{s:euler} and \ref{s:coh} establish existence and uniqueness
up to the specified ambiguities.

%%%%%%%%%%%%%%%%%%%%%%%%%%%%%%%%%%%%%%%%%%%%%%%%%%%%%%%%%%%%%%%%%%%%%%%%%%%%%%%%
\subsection{Free fields and the Miura transformation}\label{ss:ff:real}
\label{ss:ff:why}

The bracket needed for a nonzero constant first-order Hamiltonian
operator is $[v_\lambda v]=a\lambda$ with $a\ne0$.
No element $v\in\Vir^c$ has such a bracket.
Indeed, the weight-zero component of $v_{(1)}v$ can only arise from
weight pairs $(0,2)$, $(1,1)$ and $(2,0)$, all of which contribute zero
since $\Vir^c_1=0$ and the vacuum has zero nonnegative products.
We therefore pass to the free-field realization.

Let $\rho$ be an indeterminate,
and let $\clH$ be the \emph{Heisenberg vertex algebra} over $\bbQ(\rho)$
generated by $J$ with $[J_\lambda J]=\lambda$.
It is conformally graded by $\omega\ceq\frac{1}{2}{:}J^2{:}$,
and $J$ has weight $1$.
Put $J^{(k)}\ceq T^kJ$ for $k\ge0$, and write $J'\ceq J^{(1)}$,
$J''\ceq J^{(2)}$, and so on.
The \emph{creation operators} $(J^{(k)})_{(-1)}=k!\,J_{(-1-k)}$ mutually
commute,
and their monomials applied to the vacuum form a basis.
Thus $\clH$ can be identified, as a vector space over $\bbQ(\rho)$,
with the polynomial algebra $\bbQ(\rho)[J,J',J'',\ldots]$, where a monomial
denotes the corresponding product of creation operators applied to $\one$.
We use this PBW basis throughout.
In this realization, $T$ acts as the derivation $J^{(k)}\mto J^{(k+1)}$,
and ${:}JX{:}=J_{(-1)}X$ is simply the polynomial product $J\cdot X$.
The polynomial product and the $(-1)$-product differ in general.

The element
\[
  L\ceq\frac{1}{2}{:}J^2{:}+\rho\,TJ
\]
is a conformal vector of $\clH$ with central charge $c=1-12\rho^2$
\cite[Proposition~4.10~(a)]{Kac},
so that $L_{(0)}=T$ and $L$ satisfies \eqref{eq:virasoro}.
Extend scalars in $\Vir^c$ from $\bbQ(c)$ to $\bbQ(\rho)$ via
$c\mto1-12\rho^2$, and continue to write $\Vir^c$ for this extension.
By the universal property of the Virasoro vacuum vertex algebra
\cite[\S2.5.6]{FBZ}, the conformal vector $L$ determines a unique
vertex algebra homomorphism $\Vir^c\to\clH$ sending $L_{-2}\vac$ to $L$.
Indeed, the modes $L_{(n+1)}$ satisfy the Virasoro relations and annihilate
the vacuum for $n\ge-1$, and the source is generated by $L_{-2}\vac$.
This is the \emph{free-field realization} of Feigin and Fuchs
\cite[Part~III, \S3.4]{FeFu}, and $\rho$ is the background charge.

In \cite[\S3]{FF90}, the free-field realization is obtained from
the quantum Drinfeld--Sokolov reduction of $\wh{\fsl}_2$,
and it is the rank-one case of the quantum Miura transformation
\cite{FZ,FL}, \cite[\S4]{FF90}.
Through this realization, we regard the densities $\wh{h}_i$
as elements of $\clH$.
Their charges commute in $\clH/T\clH$, and $(\wh{h}_1)_{(0)}=L_{(0)}=T$.

\begin{rmk}\label[rmk]{lem:no-potential}
In a nonnegatively graded vertex algebra with weight-zero space
$\Bbbk\one$, no nonzero element of weight one belongs to the image of
$T$, since $T\one=0$.
In particular a potential of $J$ does not belong to $\clH$.
\end{rmk}

Put $v\ceq-6\rho J/c$ and $\hbar\ceq6/c$.
Then
\begin{align}\label{eq:free-field}
 -\hbar L=\frac{c}{c-1}{:}v^2{:}+Tv,\quad
 [v_\lambda v]=-\hbar\frac{c-1}{2c}\lambda.
\end{align}

\subsubsection*{The classical limit.}

The classical limit of \eqref{eq:free-field} as $c\to\infty$ suggests the
Miura map $u=v^2+v_x$.
Equip $\clV_v\ceq\bbC[v,v_x,\ldots]$ with the bracket
$\{v_\lambda v\}=a\lambda$ and weight $\operatorname{wt}(\pd^kv)=k+1$.

\begin{prp}[Kupershmidt--Wilson {\cite{KW}}]
\label[prp]{prop:KW}
Let $\clV_v\ceq\bbC[v,v_x,v_{xx},\ldots]$ with total derivative $\pd$,
and let $\mu\colon\clV\to\clV_v$ be the differential algebra homomorphism
sending $u$ to $M(v)\ceq v^2+v_x$.
Let $H_1$ be \eqref{eq:2:H1}.
For every $a\in\bbC$, $\mu$ is a morphism of PVAs
from $(\clV,aH_1)$ to $(\clV_v,a\pd)$, i.e.
$\{\mu(f)_\lambda\mu(g)\}_{a\pd}=\mu(\{f_\lambda g\}_{aH_1})$
for all $f,g\in\clV$.
The identity of differential operators that implies the equality of
$\lambda$-brackets is
$M'\pd M'^{*}=H_1|_{u=M(v)}$, where $M'\ceq2v+\pd$ is the
\emph{Fr\'echet derivative} of $M$ (the coefficient of $\ep$ in
$M(v+\ep F)$ modulo $\ep^2$ is $M'(F)$), and
$M'^*\ceq2v-\pd$ is its formal adjoint.
\end{prp}

\begin{proof}
By sesquilinearity and the Leibniz rules \cite[(1.24)--(1.26)]{BDSK},
it suffices to check the bracket of the generator $u$ with itself.
By the master formula \eqref{eq:2:master} in the variable $v$,
the operator corresponding to the bracket of $M(v)$ with itself is $aM'\pd
M'^*$.
The product rule gives
\[
  (2v+\pd)\pd(2v-\pd)=-\pd^3+(4v^2+4v_x)\pd+4vv_x+2v_{xx}.
\]
Substituting $u=v^2+v_x$ into \eqref{eq:2:H1} gives exactly this operator.
Multiplication by $a$ proves the PVA identity, including $a=0$.
\end{proof}

The Miura map intertwines Hamiltonian derivations by the PVA identity
at $\lambda=0$ and \eqref{eq:2:lmd0cnv}.
In particular the densities
$\wt h_i\ceq\mu(h_{(i-1)/2})$ for odd $i\ge3$ are in involution for $\pd$.
The flow of $\wt h_i$ for $\pd$ maps under the Miura transformation to
the KdV flow of $h_{(i-1)/2}$ for $H_1$.
By the Lenard--Magri recursion this is the flow of $h_{(i+1)/2}$ for $H_0$.
Applying \cref{ss:cl:dz} to these densities in the variable $v$ gives
the potential mKdV multiform.
The following subsection fixes the normalizations arising from the
quantum charges.

%%%%%%%%%%%%%%%%%%%%%%%%%%%%%%%%%%%%%%%%%%%%%%%%%%%%%%%%%%%%%%%%%%%%%%%%%%%%%%%%
\subsection{The Heisenberg lattice and its classical limit}
\label{ss:ff:frame}

In the free-field realization we use two generators for different purposes.
We keep the Heisenberg generator $J$ fixed when differentiating with
respect to the background charge.
We use the rescaled generator $p$ to take the classical limit.
The lattice below controls the limits of the densities, derivations and
primitives that enter the multiform.

From now on, $i$ ranges over the positive odd integers unless a smaller
index set is specified.
We work in the Heisenberg vertex algebra $\clH$ over $\bbQ(\rho)$
and denote the images of the densities $\wh{h}_i$
under the free-field homomorphism by the same symbols.
We apply the construction of \cref{ss:q:descent}
with normalization constant equal to $1$ in \eqref{eq:delta-i}.
We reserve $\hbar=6/c$ for the parameter of the classical limit.
Thus $\delta_i=(\wh{h}_i)_{(0)}$, and we use the elements
$\wh{J}_{ij}$ and $\wh{K}_{ij}$ of \cref{prp:descent}.
We use Laurent expansions in $\rho^{-1}$, since $c=1-12\rho^2$.
Set
\begin{align}\label{eq:5:base-ring}
  \clO\ceq\bbQ\dbr{\rho^{-1}},\quad
  \clK\ceq\bbQ\dpr{\rho^{-1}}\supset\bbQ(\rho).
\end{align}
All scalar extensions of $\clH$ to $\clK$ are over $\bbQ(\rho)$.
The parameter $\hbar=6/c$ is a unit multiple of $\rho^{-2}$ in $\clO$.

In the PBW polynomial basis, the variational derivative $\delta/\delta J$ is
defined by \eqref{eq:intro:gradient} with any density in place of $\wh{h}_i$.
Its kernel is $\clK\one\oplus T(\clH\otimes\clK)$ by the polynomial
case of \cite[Proposition~1.5]{BDSK}, extended from $\bbQ$ to $\clK$.

Put $p\ceq\rho^{-1}J$ and $p^{(k)}\ceq T^kp$ for $k\ge0$.
For each $w\ge0$, let $\Lambda_w\subset\clH_w\otimes\clK$ be the $\clO$-span of
the PBW monomials of weight $w$ in $p,p',p'',\dotsc,p^{(k)},\dotsc$,
where $p'\ceq p^{(1)}$ and $p''\ceq p^{(2)}$.
Set $\Lambda\ceq\bigoplus_{w\ge0}\Lambda_w$.
Each $\Lambda_w$ is a finite free $\clO$-module spanning
$\clH_w\otimes\clK$ over $\clK$.
Under the simultaneous scaling $J^{(k)}\mto aJ^{(k)}$ and $\rho\mto a\rho$, a
term $\rho^e m$ with $m$ a PBW monomial of polynomial degree $d$ is multiplied
by $a^{d+e}$.
We call $d+e$ its \emph{scaling degree}, which is distinct from conformal
weight.
Since $\rho^em=\rho^{d+e}m_p$, with $m_p$ a PBW monomial in $p$,
each coefficient of an element $X\in\clH\otimes\clK$ can be expanded
as a Laurent series in $\rho^{-1}$.
The resulting terms have scaling degrees bounded above.
Thus $X\in\rho^s\Lambda$ if and only if
every nonzero term in this expansion has scaling degree at most $s$.
We write
\[
  \frs \ceq d+\rho\pd_\rho
\]
for the corresponding operator on $\clH\otimes\clK$, where $d$ denotes the
degree in $J,J',\ldots$,
and $\pd_\rho$ acts on the coefficients with $J$ held fixed.
Finally, set $V\ceq\Lambda/\rho^{-1}\Lambda$ and write $X\mto\ol{X}$ for
the reduction map $\Lambda\to V$.

\begin{lem}[The Heisenberg lattice and its classical limit]
\label[lem]{lem:framework}
Let $\clH$ be the Heisenberg vertex algebra of \cref{ss:ff:real}
with generator $J$, and let $\clO,\clK$ be as in \eqref{eq:5:base-ring}.
Set $p\ceq\rho^{-1}J$ and let $\Lambda\ceq\bigoplus_{w\ge0}\Lambda_w$
be the $\clO$-span of the PBW monomials in $T^kp$ ($k\ge0$), graded by weight.
Write $V\ceq\Lambda/\rho^{-1}\Lambda$ and $a\mto\ol a$ for reduction.
\begin{enumerate}
\item \label{i:lem:framework:1}
$\Lambda$ is closed under $T$ and all $n$-th products,
and $a_{(n)}b\in\rho^{-2}\Lambda$ for $a,b\in\Lambda$ and $n\ge0$.
The space $V$ is the polynomial algebra $\bbQ[p,p',p'',\ldots]$
with product $\ol{a}\,\ol{b}\ceq\ol{{:}ab{:}}$ and derivation
$\pd$ induced by $T$,
and $\{\ol{a}_\lambda\ol{b}\}\ceq\ol{\rho^2[a_\lambda b]}$ defines
the PVA structure on $V$ with $\{p_\lambda p\}=\lambda$,
whose Hamiltonian operator is $\pd$.

\item \label{i:lem:framework:4}
$T(\clH_{w-1}\otimes\clK)\cap\Lambda_w=T\Lambda_{w-1}$ for $w\ge2$.
Hence $M_w\ceq\Lambda_w/T\Lambda_{w-1}$ is a free $\clO$-module satisfying
$M_w\otimes_{\clO}\clK=(\clH/T\clH)_w\otimes\clK$ and
$M_w/\rho^{-1}M_w=(V/\pd V)_w$.

\item \label{i:lem:framework:3}
Let $\sigma$ be the $\bbQ$-linear automorphism of $\clH\otimes\clK$
defined in the PBW basis by
$(J,\rho)\mto(-J,-\rho)$.
It commutes with $T$ and all $n$-th products, and fixes $L$ and $p$.
An element is fixed by $\sigma$ if and only if all its scaling degrees are even.
In particular, every element in the image of the Virasoro vertex
algebra over $\bbQ(c)$ has only even scaling degrees.
\end{enumerate}
\end{lem}

\begin{proof}
(1)
We have $[p_\lambda p]=\rho^{-2}\lambda$,
so $[p_{(m)},p_{(n)}]=m\rho^{-2}\delta_{m+n,0}$ by \ref{i:va:comm}.
Hence $\Lambda$ is stable under all modes $p_{(n)}$,
and $p_{(n)}\Lambda\subset\rho^{-2}\Lambda$ for $n\ge0$,
since $p_{(n)}\one=0$.
As in the proof of \cref{lem:4:Vir-cl},
every PBW monomial in the basis of $\Lambda$ is a nested normally
ordered product of the elements $p^{(k)}$,
whose modes are given by \ref{i:va:assoc} and \ref{i:va:T}.
By induction, every mode of every element of $\Lambda$ preserves $\Lambda$,
and every nonnegative mode maps $\Lambda$ into $\rho^{-2}\Lambda$.
The proof of \cref{lem:qcl}~\ref{i:lem:qcl:1} now applies,
using the inclusion of all nonnegative products in $\rho^{-2}\Lambda$.
In particular, replacing a representative by an element of
$\rho^{-1}\Lambda$ changes the rescaled bracket $\rho^2[a_\lambda b]$
by an element of $\rho^{-1}\Lambda[\lambda]$.
The nested brackets in the Jacobi identity are
divisible by $\rho^{-4}$ in $\Lambda$,
and the same is true of the integral term in \eqref{eq:wick}.
Thus the rescaled bracket satisfies the Jacobi identity
and the Leibniz rule after reduction.
The modes $p_{(-n)}$, $n\ge1$, commute,
so $V$ is the polynomial algebra generated by the images of the $p^{(k)}$,
and $\{p_\lambda p\}=\ol{\rho^2\rho^{-2}\lambda}=\lambda$.

(2)
Let $x\in\clH_{w-1}\otimes\clK$ with $Tx\in\Lambda$,
and suppose that $x\notin\Lambda$.
Write $x=\rho^mx'$ with $m>0$ and $x'\in\Lambda\setminus\rho^{-1}\Lambda$.
Then $Tx'\in\rho^{-1}\Lambda$, so $\pd\ol{x'}=0$ for
the nonzero element $\ol{x'}$ of positive weight $w-1$.
This is impossible since $\ker\pd=\bbQ=V_0$.
Thus $T\Lambda_{w-1}$ is saturated in $\Lambda_w$,
and $M_w$ is a finitely generated torsion-free module over
the discrete valuation ring $\clO$, hence free.
Tensoring the quotient $\Lambda_w/T\Lambda_{w-1}$ with $\clK$
identifies it with $(\clH/T\clH)_w\otimes\clK$,
since localization is exact.
Reducing the quotient modulo $\rho^{-1}$ gives
$\Lambda_w/(T\Lambda_{w-1}+\rho^{-1}\Lambda_w)$, which is
$V_w/\pd V_{w-1}$ by the definition of $V$ and the operator induced by $T$.

(3)
The substitution $J\mto-J$ preserves the defining bracket of $\clH$,
and $\rho\mto-\rho$ is a field automorphism of $\clK$.
Since the $n$-th products of PBW monomials have rational coefficients,
$\sigma$ commutes with $T$ and all $n$-th products.
Clearly, $\sigma(L)=L$ and $\sigma(p)=p$.
For a PBW monomial $m$ of degree $d$,
$\sigma(\rho^em)=(-1)^{d+e}\rho^em$, which proves the second assertion.
The image of the Virasoro vertex algebra over $\bbQ(c)$ (before
extending scalars to $\clK$) is spanned over $\bbQ(c)=\bbQ(\rho^2)$
by elements obtained from $L$ using $T$ and $n$-th products.
Since $\sigma$ fixes both $L$ and $\bbQ(c)$, it fixes this image pointwise.
\end{proof}

\subsubsection*{Normalization of the densities.}

\Cref{prp:FF-rational}~\ref{i:prp:FF-rational:3} gives
the classical limit of $\wh{h}_{2n-1}$ only up to an unspecified power
of $\hbar$ and a $T$-exact correction with coefficients in $\bbC\dpr{\hbar}$.
We choose the power of $\hbar$ according to conformal weight and choose a
representative with rational coefficients.

\begin{lem}[Normalized densities]
\label[lem]{lem:normalized}
Let $n\ge2$ and let $\wh{h}_{2n-1}$ be the rational density of
\cref{prp:FF-rational}, with $\wh{h}_3=A$ and $\wh{h}_5=B$ as in
\eqref{eq:3:ABC}.
Let $c=6/\hbar$ and $\Vir_\hbar$ be as in \cref{lem:4:Vir-cl}, and
let $h_{n-1}$ be the KdV density of \cref{dfn:cl:kdv}.
There exist $\lambda\in\bbQ(c)^\times$ and $f\in\Vir^c_{2n-1}$
with PBW coefficients in $\bbQ(c)$ such that, for
$\wh{h}'\ceq\lambda\wh{h}_{2n-1}+Tf$, one has
$\hbar^n\wh{h}'\in\Vir_\hbar$,
and the reduction of $\hbar^n\wh{h}'$ is congruent modulo $\pd\clV$
to $a\,h_{n-1}$ for some $a\in\bbQ^\times$.
For $n=2,3$, one may take $\lambda=1$ and $f=0$.
\end{lem}

\begin{proof}
By \cref{prp:FF-rational}~\ref{i:prp:FF-rational:3}, there exist
$N\in\bbZ$ and $z_0\in\Vir^c_{2n-1}$ over $\bbC\dpr{\hbar}$ such that
$y_0\ceq\hbar^N\wh{h}_{2n-1}+Tz_0\in\Vir_\hbar$ and
$\ol y_0\equiv a_0h_{n-1}\bmod{\pd\clV}$ for $a_0\in\bbC^\times$.
In the basis \eqref{eq:u-PBW}, $T$ has entries in $\bbZ[\hbar]$,
by PBW reordering and $[L_{-1},L_{-m}]=(m-1)L_{-m-1}$,
which do not increase the number of factors.
We can therefore truncate the coordinates of $z_0$ to their nonpositive
powers of $\hbar$ without changing $\ol y_0$.

Choose a common lower bound on those powers.
For a vector $z$ with
coordinates supported in this finite range, the conditions
\[
  y\ceq\hbar^N\wh{h}_{2n-1}+Tz\in\Vir_\hbar,\quad
  \ol y-a h_{n-1}\in\pd\clV_{2n-1}
\]
are finitely many linear equations over $\bbQ$ in the coefficients of
$z$, $a$, and a primitive of the difference in the second condition.
They have a complex solution with $a\ne0$.
Gaussian elimination gives a
rational particular solution and a rational basis of the homogeneous
solution space, so there is also a rational solution with $a\ne0$.
Taking $\lambda=\hbar^{N-n}$ and $f=\hbar^{-n}z$ gives the assertion.
For $n=2,3$, use the classical limits following \eqref{eq:3:ABC}.
\end{proof}

Replacing a density by $\lambda\wh{h}_i+Tf$ rescales its zero mode by $\lambda$.
To identify the corresponding horizontal differentials,
one uses the inverse time rescaling $t_i^{\mathrm{new}}\ceq\lambda^{-1}t_i$.
Adding a total derivative preserves the charge, as shown in \cref{ss:q:gauge}.
The chosen normalization is held fixed throughout the subsequent construction.
From now on, the Feigin--Frenkel densities $\wh{h}_i$, $i\ge7$,
are normalized as in \cref{lem:normalized}.
For $i=3,5$, they are $A$ and $B$ in \eqref{eq:3:ABC},
respectively, while $\wh{h}_1=L$.

Set $\ve\ceq(1-\frac{1}{12}\rho^{-2})^{-1}\in\clO^\times$.
Then
\begin{align}\label{eq:units}
  \hbar=\frac{6}{c}=-\frac{1}{2}\,\ve\,\rho^{-2}, \quad
  u=-\hbar L=\frac{\ve}{2}\Bigl(\frac{1}{2}{:}p^2{:}+Tp\Bigr), \quad
  v=\frac{\ve}{2}\,p,
\end{align}
where $v$ is as in \eqref{eq:free-field}.
Let $\clV_{\bbQ}\ceq\bbQ[u,u_x,u_{xx},\ldots]$ be the rational form
of the algebra $\clV$ of \cref{ss:cl:pva},
containing the chosen Lenard--Magri densities.
Define a homomorphism of differential algebras
$\mu_{1/2}\colon\clV_{\bbQ}\to V$ by
$\mu_{1/2}(u)=M(p/2)=\frac{1}{4}p^2+\frac{1}{2}p'$.
Since $\{p_\lambda p\}=\lambda$,
the bracket for $v=p/2$ is $\{v_\lambda v\}=\lambda/4$.
By \cref{prop:KW} over $\bbQ$, the map
$\mu_{1/2}$ is a morphism of PVAs from
$(\clV_{\bbQ},\frac{1}{4}H_1)$ to $(V,\pd)$.

\begin{lem}[Classical limits of the Hamiltonian densities and derivations]
\label[lem]{lem:densities}
Let $\Lambda$ and $V$ be the lattice and its classical quotient in
\cref{lem:framework}.
Let $(\wh{h}_i)_{i\in\{1,3,5,\ldots\}}$ be the family of densities
with $\wh{h}_1=L$ and the remaining densities
normalized as in \cref{lem:normalized},
regarded as elements of $\clH$ via the free-field realization.
Set $\delta_i\ceq(\wh{h}_i)_{(0)}$ and let $\wh{J}_{ij}$ be given by
\eqref{eq:quantum-J} for $\kappa=1$.
Let $\mu_{1/2}\colon\clV_{\bbQ}\to V$ be
the Miura homomorphism sending $u$ to $p^2/4+p'/2$.
For positive odd $i,j$, write $\Delta_i\ceq i+1$, $\Delta_j\ceq j+1$, and
$n\ceq(i+1)/2$.
\begin{enumerate}
\item \label{i:lem:densities:1}
$\rho^{-\Delta_i}\wh{h}_i\in\Lambda$, and its image
$\gamma_{\Delta_i}\in V_{\Delta_i}$ satisfies
$\gamma_{\Delta_i}\equiv a_i\,\mu_{1/2}(h_{n-1})$ modulo $\pd V$
for some $a_i\in\bbQ^\times$, where $h_0\ceq u$.
In particular, $\gamma_2=\frac{1}{2}p^2+p'$,
and $\intf{\gamma_{\Delta_i}}\ne0$.

\item \label{i:lem:densities:2}
$\rho^{2-\Delta_i}\delta_i$ preserves $\Lambda$ and induces the operator
$X_i\ceq\{\gamma_{\Delta_i}{}_\lambda\,\cdot\,\}|_{\lambda=0}$
on $V$. This is the evolutionary derivation with characteristic
$\pd\,\delta\gamma_{\Delta_i}/\delta p$.
Moreover, $X_1=\pd$, and for $i\ge3$,
$X_i\circ\mu_{1/2}=\frac{a_i}{4}\,\mu_{1/2}\circ X_n$,
where $X_n$ is the KdV flow of \cref{ss:cl:pva}
(note that $X_i$ is indexed by the label $i$ of the charge $I_i$,
whereas $X_n$ is indexed by $n=(i+1)/2$).

\item \label{i:lem:densities:3}
$\rho^{2-\Delta_i-\Delta_j}\wh{J}_{ij}\in\Lambda$,
and its image $J^{\cl}_{ij}$ in $V$ satisfies
$\pd J^{\cl}_{ij}=X_i(\gamma_{\Delta_j})$.
In particular, the local functionals $\intf{\gamma_{\Delta_i}}$
are in involution with respect to $\pd$, and the flows $X_i$ commute.
\end{enumerate}
\end{lem}

\begin{proof}
(1)
By \eqref{eq:units}, the free-field realization maps $u$ into $\Lambda$,
with $\ol{u}=M(p/2)$.
Since $\Lambda$ is closed under $T$ and all $n$-th products,
it maps every vector in \eqref{eq:u-PBW} into $\Lambda$.
Let $\Vir_{\hbar,\bbQ}$ denote
the $\bbQ\dbr{\hbar}$-span of the basis \eqref{eq:u-PBW}.
Substitution of $\hbar=6/(1-12\rho^2)$ gives a ring
homomorphism $\bbQ\dbr{\hbar}\to\clO$, since $\hbar\in\rho^{-2}\clO^\times$.
Thus the free-field homomorphism extends to the Virasoro vertex algebra over
$\bbQ\dpr{\hbar}$, taking $\Vir_{\hbar,\bbQ}$ into $\Lambda$ and
$\hbar\Vir_{\hbar,\bbQ}$ into $\rho^{-2}\Lambda$.
In particular, this applies to the elements $\hbar^n\wh{h}_{2n-1}$
normalized as in \cref{lem:normalized}, whose coordinates in \eqref{eq:u-PBW}
are rational functions regular at $\hbar=0$.
By \cref{lem:qcl}~\ref{i:lem:qcl:1} and
\cref{lem:framework}~\ref{i:lem:framework:1},
both classical quotients inherit the commutative products from the
$(-1)$-products and the derivations from $T$.
Thus, restricting to the form of the Virasoro vertex algebra over
$\bbQ\dpr{\hbar}$, the induced map on the classical quotients is
$\mu_{1/2}\colon\clV_{\bbQ}\to V$.

For $i=1$, $\rho^{-2}L=\frac{1}{2}{:}p^2{:}+Tp$ gives
$\gamma_2=\frac{1}{2}p^2+p'$,
which is $2\mu_{1/2}(h_0)$, and
$\intf{\gamma_2}=\intf{\frac{1}{2}p^2}\ne0$.
For $i\ge3$, \cref{lem:normalized} gives $\hbar^n\wh{h}_i\in\Vir_\hbar$
with reduction congruent to $a\,h_{n-1}$ modulo $\pd\clV$, for some
$a\in\bbQ^\times$.
Since $\hbar^n=(-\frac{1}{2})^n\ve^n\rho^{-2n}$,
we obtain $\rho^{-\Delta_i}\wh{h}_i\in\Lambda$ and
$\gamma_{\Delta_i}\equiv(-2)^na\,\mu_{1/2}(h_{n-1})$ modulo $\pd V$.

It remains to show that $\mu_{1/2}(h_m)\notin\pd V$ for $m=n-1\ge1$.
Since the variational derivative vanishes on total derivatives,
it suffices to show that its variational
derivative with respect to $p$ is nonzero.
Under a variation $p\mto p+\ep F$ with $F\in V$,
the first-order variation of $u=M(p/2)$ is $M'(F/2)$ evaluated at $v=p/2$.
Applying \eqref{eq:2:fvi} to $h_m$
and moving $M'$ onto $g_m\circ M$ by integration by parts gives
\[
  \frac{\delta\mu_{1/2}(h_m)}{\delta p} =
  \left.\frac{1}{2}M'^*(g_m\circ M)\right|_{v=p/2}.
\]
The formal adjoint $M'^*$ is given in \cref{prop:KW}.
The part of $g_m$ that is linear in $u$ is $(-1)^{m-1}u_{2m-2}$.
Indeed, $g_1=u$, and comparison of the linear parts in
\eqref{eq:2:lgkdv} gives
$\pd g_{m+1}^{\lin}=-\pd^3g_m^{\lin}$,
hence $g_{m+1}^{\lin}=-\pd^2g_m^{\lin}$ by weight considerations.
Thus the part of $g_m\circ M$ of degree one in $v$ is
$(-1)^{m-1}\pd^{2m-1}v$,
and the part of $M'^*(g_m\circ M)$ of degree one is
$(-1)^m\pd^{2m}v\ne0$.

(2)
By (1) and \cref{lem:framework}~\ref{i:lem:framework:1},
$\rho^{2-\Delta_i}\delta_i=\rho^2(\rho^{-\Delta_i}\wh{h}_i)_{(0)}$
preserves $\Lambda$ and reduces to
$\{\gamma_{\Delta_i}{}_\lambda\,\cdot\,\}|_{\lambda=0}$,
which is the stated evolutionary derivation
by \eqref{eq:2:lmd0cnv}.
For $i\ge3$, use sesquilinearity to obtain
$\{(\pd f)_\lambda\,\cdot\,\}|_{\lambda=0}=0$ for every $f\in V$.
In computing $X_i$, we may therefore replace $\gamma_{\Delta_i}$
by $a_i\mu_{1/2}(h_{n-1})$.
The intertwining relation then follows from \cref{prop:KW}
and the identity $\frac{1}{4}H_1g_{n-1}=\frac{1}{4}H_0g_n$.
For $i=1$, the rescaling factor is $1$ since $\Delta_1=2$.
The equality $\delta_1=L_{(0)}=T$ then gives $X_1=\pd$.

(3)
By (2),
$T\wh{J}_{ij}=\delta_i\wh{h}_j\in\rho^{\Delta_i+\Delta_j-2}\Lambda$.
Hence $\rho^{2-\Delta_i-\Delta_j}\wh{J}_{ij}\in\Lambda$
by \cref{lem:framework}~\ref{i:lem:framework:4},
and reduction gives $\pd J^{\cl}_{ij}=X_i(\gamma_{\Delta_j})$.
By \eqref{eq:2:ham-action}, applied in the differential polynomial
algebra $V$ with variable $p$ and Hamiltonian operator $\pd$,
\[
  \{\intf{\gamma_{\Delta_i}},\intf{\gamma_{\Delta_j}}\}_{\pd}
  =\intf{X_i(\gamma_{\Delta_j})}=0.
\]
The rescaled operators $\rho^{2-\Delta_i}\delta_i$ preserve $\Lambda$
and commute pairwise by \eqref{eq:delta-commute}.
The induced derivations therefore satisfy $[X_i,X_j]=0$.
\end{proof}

For each positive odd $i$, we call $\gamma_{\Delta_i}$
the \emph{classical mKdV Hamiltonian density} of weight $\Delta_i$,
its class $\intf{\gamma_{\Delta_i}}$ the
\emph{classical mKdV charge}, and $X_i$ the corresponding Hamiltonian
derivation.
For odd $i\ge3$, \cref{lem:densities} identifies the class of
$\gamma_{\Delta_i}$ with the class of $a_i\wt h_i|_{v=p/2}$.
The corresponding Hamiltonian derivations for the operator $\pd$ in
$p$ and in $v$ differ by the factor $a_i/4$ under the substitution $p=2v$.
This is because the bracket of $p/2$ with itself is $\lambda/4$
in the PVA $V$.

\subsubsection*{Expansion in powers of $\rho^{-2}$.}

By \eqref{eq:units}, $\hbar$ is a unit multiple of $\rho^{-2}$,
so powers of $\hbar$ are measured by scaling degree.
For $X\in\clH\otimes\clK$ and $s\in\bbZ$,
we write $X^{[s]}$ for the component of $X$ of scaling degree $s$,
so that $X=\sum_sX^{[s]}$, with the sum converging $\rho^{-1}$-adically.
By \cref{lem:densities}~\ref{i:lem:densities:1} and
\cref{lem:framework}~\ref{i:lem:framework:3},
each density decomposes as
\begin{align}\label{eq:loop-expansion}
  \wh{h}_i=\sum_{k\ge0}\wh{h}_i^{[\Delta_i-2k]}, \quad
  \eta_{i,k}\ceq\rho^{2k-\Delta_i}\wh{h}_i^{[\Delta_i-2k]},
\end{align}
where $\eta_{i,k}$ is a polynomial in $p,p',p'',\ldots$
with rational coefficients.
The image of $\eta_{i,0}$ in $V$ is the classical mKdV density
$\gamma_{\Delta_i}$ by the definition in \cref{lem:densities}.
Since $\hbar^k$ is a unit multiple of $\rho^{-2k}$,
the component $\wh{h}_i^{[\Delta_i-2k]}$ lies in
$\rho^{\Delta_i}\hbar^k\Lambda$, and the operator
$\frac{1}{2}(\Delta_i-\mathfrak{s})$ acts on it as multiplication by $k$.
Each scalar commutator of modes of $p$ contributes a factor $\rho^{-2}$,
by the proof of \cref{lem:framework}~\ref{i:lem:framework:1}.

For $\Delta\in\bbZ$ and $k\in\bbZ_{\ge0}$, we say that $X\in\clH\otimes\clK$ is
\emph{of relative order $\hbar^k$ with respect to $\Delta$} if
$\rho^{-\Delta}X\in\rho^{-2k}\Lambda$,
i.e.\ if $X^{[s]}=0$ for $s>\Delta-2k$.
Thus $\wh{h}_i$ is of relative order $\hbar^0$ with respect to $\Delta_i$,
and the sum of its components of scaling degree at most $\Delta_i-2k$
is of relative order $\hbar^k$.
This is the notion of relative order
used for the counterterms in \cref{ss:ff:strong}.

%%%%%%%%%%%%%%%%%%%%%%%%%%%%%%%%%%%%%%%%%%%%%%%%%%%%%%%%%%%%%%%%%%%%%%%%%%%%%%%%
\subsection{Variational derivatives and the closure equations}
\label{ss:ff:strong}

By \cref{lem:no-potential}, $J$ has no preimage under $T$ in $\clH$.
For each positive odd $i$, we now show that $\delta_iJ$ belongs to $T\clH$.
To see why this suffices, suppose formally that $J=T\Psi$ and that the
time derivations commute with $T$.
Then $\delta_iJ=T(\delta_i\Psi)$, so the time derivative of the potential
would be a preimage of $\delta_iJ$ under $T$.
For the construction on solutions we only need this preimage, not the
potential $\Psi$ itself.
We compute the unique preimage of weight $\Delta_i-1$ without introducing
any additional element representing the potential.

\begin{prp}[Variational derivatives in the Heisenberg vertex algebra]
\label[prp]{prop:local-gradients}
Let $\clH$, $J$, $\Lambda$, $\wh{h}_i$, $\delta_i$ and $\gamma_{\Delta_i}$
be as in \cref{lem:framework,lem:densities}, with $\Delta_i=i+1$.
For each positive odd integer $i$,
there is a unique $\wh{G}_i\in\clH$ of weight $\Delta_i-1$
such that $\delta_iJ=T\wh{G}_i$, namely
\begin{align}\label{eq:quantum-gradient}
  \wh{G}_i\ceq\frac{\delta\wh{h}_i}{\delta J} =
  \sum_{k\ge0}(-T)^k\,\frac{\pd\wh{h}_i}{\pd J^{(k)}},
\end{align}
the variational derivative of $\wh{h}_i$ computed in the PBW basis.
Moreover, $\delta_i\wh{G}_j=\delta_j\wh{G}_i$ for all positive odd $i,j$, and
$\rho^{1-\Delta_i}\wh{G}_i\in\Lambda$ with reduction
$\delta\gamma_{\Delta_i}/\delta p$.
\end{prp}

\begin{proof}
We use the commutation relations to express the nonnegative modes of $J$
as partial derivatives in the polynomial algebra identified with $\clH$.
For $n\ge0$, commuting $J_{(n)}$ through a product of creation operators
produces a sum of terms, each obtained by removing one factor and multiplying
by the corresponding scalar commutator.
The term with $J_{(n)}$ acting on the vacuum vanishes.
Thus, $J_{(n)}$ acts as a derivation of the polynomial product,
since $[J_{(m)},J_{(n)}]=m\,\delta_{m+n,0}$ and $J_{(n)}\one=0$.
Moreover,
$J_{(n)}J^{(k)}=k!\,J_{(n)}J_{(-1-k)}\one=(k+1)!\,\delta_{n,k+1}\one$.
Hence, for every $P\in\clH$,
\[
  [J_\lambda P]=\sum_{k\ge0}\lambda^{k+1}\frac{\pd P}{\pd J^{(k)}} .
\]
By skewsymmetry, $[P_\lambda J]=-[J_{-\lambda-T}P]$,
and setting $\lambda=0$ gives
\[
  P_{(0)}J =
  -\sum_{k\ge0}(-T)^{k+1}\frac{\pd P}{\pd J^{(k)}} =
  T\sum_{k\ge0}(-T)^k\frac{\pd P}{\pd J^{(k)}} .
\]
Taking $P=\wh{h}_i$, we obtain $\delta_iJ=T\wh{G}_i$
with $\wh{G}_i$ as in \eqref{eq:quantum-gradient}.
Uniqueness follows from \cref{lem:kerT}, since $\Delta_i-1>0$.
Next,
$T(\delta_i\wh{G}_j-\delta_j\wh{G}_i)=[\delta_i,\delta_j]J=0$
by \eqref{eq:delta-commute}.
Since $\delta_i\wh{G}_j-\delta_j\wh{G}_i$ has positive weight, it vanishes.
Finally, $\pd/\pd J^{(k)}=\rho^{-1}\pd/\pd p^{(k)}$,
and the partial derivatives $\pd/\pd p^{(k)}$ preserve $\Lambda$.
Therefore,
$\rho^{1-\Delta_i}\wh{G}_i=\delta(\rho^{-\Delta_i}\wh{h}_i)/\delta p\in\Lambda$,
with reduction $\delta\gamma_{\Delta_i}/\delta p$.
\end{proof}

After the rescalings $p=\rho^{-1}J$ and
$\wt{t}_i=\rho^{\Delta_i-2}t_i$, the reduction of
$\rho^{1-\Delta_i}\wh{G}_i$ gives the right-hand side of the
potential mKdV equation $\psi_{\wt{t}_i}=\delta\gamma_{\Delta_i}/\delta p$.
Here the classical potential satisfies $p=\psi_x$.
Put $G_i\ceq\delta\gamma_{\Delta_i}/\delta p$ for each positive odd $i$.
Reduction of $\delta_i\wh{G}_j=\delta_j\wh{G}_i$ after multiplication by
$\rho^{3-\Delta_i-\Delta_j}$ gives $X_iG_j=X_jG_i$.
Fix a subset $I\subset\{3,5,7,\ldots\}$, equipped with its natural order.
For each $i\in I$, we seek a coefficient of $\dd x\wedge\dd t_i$ of the form
\begin{align}\label{eq:faces-J}
  \wh{L}_{xi}\ceq Y_i-\wh{h}_i, \quad
  Y_i\ceq\frac{1}{2}\bigl({:}J\,\wh{G}_i{:}+c_i\bigr),
\end{align}
where ${:}J\wh{G}_i{:}=J\cdot\wh{G}_i$ is the proposed quantum counterpart
of $pG_i$, the product $\psi_x\psi_{\wt{t}_i}$ evaluated on a solution,
and the \emph{counterterms} $c_i\in\clH_{\Delta_i}\otimes\clK$ are
of relative order $\hbar$ with respect to $\Delta_i$ modulo $T$,
i.e.\ $c_i\in\rho^{\Delta_i-2}\Lambda+T(\clH\otimes\clK)$.
The total derivative in this condition allows a change of representative
of the coefficient by an exact form.
The other summand consists of terms that vanish in the classical limit.
The condition thus allows genuine quantum corrections without changing
the classical coefficient modulo total derivatives.
For a 2-form
$\wh{\clL}\ceq\sum_i\wh{L}_{xi}\,\dd x\wedge\dd t_i
 +\sum_{i<j}\wh{L}_{ij}\,\dd t_i\wedge\dd t_j$
with these coefficients, the coefficient of
$\dd x\wedge\dd t_i\wedge\dd t_j$ in $\dd_{\rmQ}\wh{\clL}$,
for $i<j$ in $I$, vanishes if and only if
\begin{align}\label{eq:strong-closure-equation}
  T\wh{L}_{ij}=\delta_i\wh{L}_{xj}-\delta_j\wh{L}_{xi}
\end{align}
by \eqref{eq:dQ-coefficients}.
To solve \eqref{eq:strong-closure-equation},
we separate the contributions from the Hamiltonian densities and
the normally ordered products in \eqref{eq:faces-J}.
Define the homogeneous element
\begin{align}\label{eq:quantum-kinetic-wronskian}
  \wh{W}_{ij}\ceq{:}(T\wh{G}_i)\,\wh{G}_j{:}-{:}(T\wh{G}_j)\,\wh{G}_i{:}.
\end{align}
By \cref{prop:local-gradients}, $\delta_iJ=T\wh{G}_i$ and
$\delta_i\wh{G}_j=\delta_j\wh{G}_i$.
The derivation property therefore gives
\[
  \delta_i{:}J\wh{G}_j{:}-\delta_j{:}J\wh{G}_i{:}=\wh{W}_{ij}.
\]
The difference $\delta_i\wh{h}_j-\delta_j\wh{h}_i$ equals
$2T\wh{K}_{ij}$ by \eqref{eq:Kij-derivative}.
Substituting both identities into \eqref{eq:faces-J}, we find
\begin{align}\label{eq:closure-reduced}
  \delta_i\wh{L}_{xj}-\delta_j\wh{L}_{xi}
 =\frac{1}{2}\bigl(\wh{W}_{ij}+\delta_ic_j-\delta_jc_i\bigr)-2T\wh{K}_{ij}.
\end{align}
The last summand is already in the image of $T$.
Hence the only condition on the remaining coefficients
of the $2$-form in \eqref{eq:strong-closure-equation} is
that the expression in parentheses belong to $T(\clH\otimes\clK)$.
The Hamiltonian part therefore poses no obstruction to closure.
Only
the contribution of the kinetic terms must be corrected in the quotient
by total derivatives.
We formulate this condition, including the order of the counterterms,
as follows.

\begin{dfn}[Closure equations for the counterterms]
\label[dfn]{def:strong-qm-problem}
Let $I\subset\{3,5,7,\ldots\}$ and let $(\wh{h}_i)_{i\in I}$ be the
family normalized as in \cref{lem:normalized,lem:densities}.
Set $\delta_i\ceq(\wh{h}_i)_{(0)}$ and $\Delta_i\ceq i+1$, 
and let $\wh{W}_{ij}$ be defined by \eqref{eq:quantum-kinetic-wronskian}.
A \emph{solution of the closure equations} is a family $(c_i)_{i\in I}$
with $c_i\in\clH_{\Delta_i}\otimes\clK$ satisfying
\[
 c_i\in\rho^{\Delta_i-2}\Lambda_{\Delta_i}
       +T(\clH_{\Delta_i-1}\otimes\clK),\quad i\in I,
\]
and
\begin{align}\label{eq:obstruction}
 \wh{W}_{ij}+\delta_ic_j-\delta_jc_i\in T(\clH\otimes\clK)
 \quad i,j\in I.
\end{align}
For a solution, define the coefficients of $\dd t_i\wedge\dd t_j$
for $i<j$ by
\begin{align}\label{eq:5:Lij-solution}
 \wh{L}_{ij}\ceq
 \frac{1}{2}T^{-1}\bigl(\wh{W}_{ij}+\delta_ic_j-\delta_jc_i\bigr)-2\wh{K}_{ij},
\end{align}
where $T^{-1}$ denotes the inverse of $T$ from its image
in weight $\Delta_i+\Delta_j-1$ to weight $\Delta_i+\Delta_j-2$
(\cref{lem:kerT}).
\end{dfn}

In the quotient $(\clH/T\clH)\otimes\clK$, the problem is to cancel
the class of $\wh{W}_{ij}$ by the class of $\delta_ic_j-\delta_jc_i$
for every pair $(i,j)$, using counterterms of the specified order.
We interpret this condition as a cohomological equation in \cref{s:coh}.
Since $\delta_iT=T\delta_i$,
condition \eqref{eq:obstruction} depends only on the classes of
the $c_i$ modulo $T(\clH\otimes\clK)$.

\begin{prp}\label[prp]{prp:strong-closure}
Let $(c_i)_{i\in I}$ be a solution of the closure equations in
\cref{def:strong-qm-problem}.
For the quantum horizontal differential \eqref{eq:dQ} with $\kappa=1$,
the $2$-form $\wh{\clL}$ with coefficients \eqref{eq:faces-J} and
\eqref{eq:5:Lij-solution} is $\dd_{\rmQ}$-closed.
\end{prp}

\begin{proof}
Equations \eqref{eq:5:Lij-solution} and \eqref{eq:closure-reduced} give $T\wh
L_{ij}=\delta_i\wh{L}_{xj}-\delta_j\wh{L}_{xi}$.
The assertion follows from \cref{lem:closure-criterion}.
\end{proof}

\begin{rmk}\label[rmk]{rmk:strong-remarks}
\begin{enumerate}
\item
The order condition is consistent with the classical limit, since the
rescaled kinetic difference reduces to a total derivative by
\eqref{eq:Wij}, and the expansions of the Virasoro densities involve
only even powers of $\rho^{-1}$.

\item \label{i:rmk:strong-remarks:gauge}
\emph{Changes of representatives.}
Replacing $\wh{h}_i$ by $\wh{h}_i+Tf_i$ leaves $\delta_i$, $\wh{G}_i$,
$\wh{W}_{ij}$, and \eqref{eq:obstruction} unchanged,
while changing $\wh{\clL}$ by the $\dd_{\rmQ}$-exact form
$-\dd_{\rmQ}\bigl(\sum_if_i\,\dd t_i\bigr)$.
Likewise, changing $c_i$ by an element of $T(\clH\otimes\clK)$
changes $\wh{\clL}$ by a $\dd_{\rmQ}$-exact form.
Thus the closure equations for the counterterms depend only on the charges
$\int\wh{h}_i$.

\end{enumerate}
\end{rmk}

%%%%%%%%%%%%%%%%%%%%%%%%%%%%%%%%%%%%%%%%%%%%%%%%%%%%%%%%%%%%%%%%%%%%%%%%%%%%%%%%
%%%%%%%%%%%%%%%%%%%%%%%%%%%%%%%%%%%%%%%%%%%%%%%%%%%%%%%%%%%%%%%%%%%%%%%%%%%%%%%%
\section{Construction of the quantum Lagrangian multiform}
\label{s:euler}

This section proves \cref{thm:A}.
The main issue is to choose counterterms
that satisfy the closure equations \eqref{eq:obstruction}.
The motivation for the choice comes from a calculation in the polynomial
algebra identified with $\clH\otimes\clK$ in \cref{ss:ff:real}.
Recall the polynomial degree operator $d$ and the operator $\frs=d+\rho\pd_\rho$
from \cref{ss:ff:frame}.
For $h\in\clH\otimes\clK$ homogeneous of scaling degree $\Delta$,
we have $d h=\Delta h-\rho\pd_\rho h$.
Integration by parts in the variables $J^{(k)}$,
with $T$ acting as the total derivative, gives
$d h\equiv J\,\delta h/\delta J\pmod T$.
Consequently,
\[
  \frac{1}{2}J\,\frac{\delta h}{\delta J}-h\equiv
  \Bigl(\frac{\Delta}{2}-1\Bigr)h-\frac{\rho}{2}\,\pd_\rho h \pmod{T}.
\]
The left-hand side is the proposed Lagrangian coefficient on solutions,
with the time derivative of the potential represented by the variational
derivative of $h$.
The right-hand side involves only the density and its derivative with
respect to the background charge.
This is useful because the classes of the Hamiltonian densities commute,
and differentiating their commutation identities produces linear
relations between the classes of their derivatives.
The actual density $\wh{h}_i$ is homogeneous in conformal weight
$\Delta_i$, but generally has several scaling degrees.
Its leading scaling degree is $\Delta_i$ by the normalization of
\cref{lem:densities}.
Using $\Delta=\Delta_i$ in the right-hand side of the congruence thus
gives the required classical term, while the lower scaling degrees
contribute the quantum corrections.
In \cref{ss:euler:tools},
we prove that differentiation with respect to $\rho$
preserves the identities needed for closure.
In \cref{ss:euler:main}, we use that fact
to construct the form, bound the order of the counterterms, and compare
its classical limit with the Lagrangian multiform restricted to solutions.

Throughout this section, $I\subset\{3,5,7,\dotsc\}$ is a subset,
finite or infinite, with its natural order.
All sums over time indices in this section are taken over $I$,
unless stated otherwise.
The elements $\wh{h}_i$, $i\in I$, are the Feigin--Frenkel densities
normalized as in \cref{ss:ff:frame} and regarded as elements of $\clH$
through the free-field realization.
We use the notation of \cref{ss:ff:frame,ss:ff:strong}.
In particular, $\delta_i=(\wh{h}_i)_{(0)}$, $T\wh{J}_{ij}=\delta_i\wh{h}_j$,
$\wh{G}_i=\delta\wh{h}_i/\delta J$,
$\gamma_{\Delta_i}$ is the image of $\rho^{-\Delta_i}\wh{h}_i$ in $V$,
and $X_i$ is induced on $V$ by $\rho^{2-\Delta_i}\delta_i$
(\cref{lem:densities}).

%%%%%%%%%%%%%%%%%%%%%%%%%%%%%%%%%%%%%%%%%%%%%%%%%%%%%%%%%%%%%%%%%%%%%%%%%%%%%%%%
\subsection{The background-charge derivative}
\label{ss:euler:tools}

Differentiation with respect to $\rho$ at fixed $J$ respects the vertex
algebra products, whereas the polynomial degree operator $d$ is used
for integration by parts in the PBW description.
The following lemma makes this distinction precise and establishes the
estimates needed for the classical limit.

\begin{lem}\label[lem]{lem:euler-tools}
Let $\Lambda$ be the lattice of \cref{lem:framework}.
In the PBW basis in $J^{(k)}=T^kJ$ of \cref{ss:ff:real}, let $d$ denote
the polynomial degree operator and $\pd_\rho$ differentiation of the
coefficients.
Set $\frs\ceq d+\rho\pd_\rho$ as in \cref{ss:ff:frame}.
\begin{enumerate}
\item \label{i:lem:euler-tools:1}
$\pd_\rho$ commutes with $T$ and is a derivation of every $n$-th product, i.e.
$\pd_\rho(a_{(n)}b)=(\pd_\rho a)_{(n)}b+a_{(n)}\pd_\rho b$
for $a,b\in\clH\otimes\clK$ and $n\in\bbZ$.

\item \label{i:lem:euler-tools:2}
In the PBW basis in $p,p',p'',\ldots$,
the operator $\frs$ is given by $\rho\pd_\rho$ acting on the coefficients,
with $p,p',p'',\ldots$ held fixed.
Hence, for $\Delta\in\bbZ$,
the operators $\frs$ and $d$ preserve $\rho^\Delta\Lambda$,
$\Delta-\frs$ maps $\rho^\Delta\Lambda$ into $\rho^{\Delta-1}\Lambda$, and
$\rho^{-1}\pd_\rho$ maps $\rho^\Delta\Lambda$ into $\rho^{\Delta-2}\Lambda$.

\item \label{i:lem:euler-tools:3}
For every $P\in\clH\otimes\clK$,
\begin{align}\label{eq:euler-ibp}
 d\,P-{:}J\,\frac{\delta P}{\delta J}{:}
 =T\,\Pi(P), \quad
 \Pi(P)\ceq\sum_{k\ge1}\sum_{l=0}^{k-1}(-1)^l\,
 J^{(k-1-l)}\,T^l\Bigl(\frac{\pd P}{\pd J^{(k)}}\Bigr),
\end{align}
where the products on the right-hand side
are polynomial products in the PBW basis.
If $P\in\rho^\Delta\Lambda$, then $\Pi(P)\in\rho^\Delta\Lambda$.
\end{enumerate}
\end{lem}

\begin{proof}
(1)
The Heisenberg vertex algebra generated by $J$ with $[J_\lambda J]=\lambda$
is defined over $\bbQ$,
and $\clH\otimes\clK$ is obtained from it by extension of scalars to $\clK$,
with $T$ and all $n$-th products extended $\clK$-linearly.
In the PBW basis in $J,J',\ldots$, the structure constants of
the vertex algebra and the matrix entries of $T$ are independent of $\rho$.
Since $\pd_\rho$ is a derivation of $\clK$ acting on the coefficients,
the assertion follows.

(2)
A PBW monomial $m$ of degree $d$ in $J,J',\ldots$ is of the form $\rho^dm_p$,
where $m_p$ is the corresponding PBW monomial in $p,p',\ldots$.
For $f\in\clK$,
\[
 \frs(f\,m_p)=(d+\rho\pd_\rho)(f\rho^{-d}m)=(\rho\pd_\rho f)\,m_p,
\]
which proves the first statement.
Now $\rho^\Delta\Lambda$ consists of the elements whose coefficients
in the PBW basis in $p,p',\ldots$ lie in $\rho^\Delta\clO$,
and $\rho\pd_\rho\rho^{\Delta-k}=(\Delta-k)\rho^{\Delta-k}$.
Hence $\frs$ preserves $\rho^\Delta\Lambda$,
while $\Delta-\frs$ annihilates the coefficient of $\rho^\Delta$.
The operator $d$ multiplies each $m_p$ by its degree,
so it also preserves $\rho^\Delta\Lambda$.
Finally, $\rho^{-1}\pd_\rho=\rho^{-2}(\frs-d)$.

(3) In the PBW polynomial algebra, apply the first-variation identity
\eqref{eq:2:fvi} with $u=J$, $h=P$, $F=J$ and total derivative $T$.
The evolutionary derivation $X_J$ is the polynomial degree operator $d$,
and $J\cdot\delta P/\delta J={:}J\,\delta P/\delta J{:}$.
The primitive $\Theta_P(J)$ of \eqref{eq:2:Theta} is exactly $\Pi(P)$
in \eqref{eq:euler-ibp}, after reindexing the inner sum.
This gives \eqref{eq:euler-ibp}.
The last statement follows from $J^{(m)}=\rho\,p^{(m)}$ and
$\pd/\pd J^{(k)}=\rho^{-1}\pd/\pd p^{(k)}$,
together with the fact that $\pd/\pd p^{(k)}$ preserves $\Lambda$.
\end{proof}

\begin{prp}[Parameter differentiation and closure]
\label[prp]{rmk:euler-formal}
Let $I$ be a totally ordered index set and let $(\wh{h}_i)_{i\in I}$ be
a family of homogeneous elements of $\clH\otimes\clK$ of weights
$\Delta_i\ge2$ whose classes modulo $T$ commute.
Put $\delta_i\ceq(\wh{h}_i)_{(0)}$ and let $\wh{J}_{ij}$ be
the elements of \eqref{eq:quantum-J} with normalization constant $1$.
For a scalar $b\in\clK$ and a family $(a_i)_{i\in I}$ of scalars in
$\clK$, define $P_i$ for $i\in I$ and $P_{ij}$ for $i<j$ in $I$ by
\begin{align*}
  P_i \ceq a_i\wh{h}_i-b\pd_\rho\wh{h}_i, \quad
  P_{ij} \ceq a_j\wh{J}_{ij}-a_i\wh{J}_{ji}
 -b\bigl(\pd_\rho\wh{J}_{ij}-\Gamma(\wh{h}_j,\pd_\rho\wh{h}_i)\bigr).
\end{align*}
Then the $2$-form
$\sum_i P_i\,\dd x\wedge\dd t_i+\sum_{i<j}P_{ij}\,\dd t_i\wedge\dd t_j$
is closed for the differential $\dd_{\rmQ}$ of \eqref{eq:dQ}
associated with these $\delta_i$.
\end{prp}

\begin{proof}
Fix $i<j$ in $I$.
Differentiating $\delta_i\wh{h}_j=T\wh{J}_{ij}$ with respect to $\rho$ gives
\[
 (\pd_\rho\wh{h}_i)_{(0)}\wh{h}_j
 +\delta_i\pd_\rho\wh{h}_j=T\pd_\rho\wh{J}_{ij}.
\]
Skewsymmetry replaces the first term by
$-\delta_j\pd_\rho\wh{h}_i+T\Gamma(\wh{h}_j,\pd_\rho\wh{h}_i)$.
Consequently,
\[
  T\bigl(\pd_\rho\wh{J}_{ij}-\Gamma(\wh{h}_j,\pd_\rho\wh{h}_i)\bigr) =
  \delta_i\pd_\rho\wh{h}_j-\delta_j\pd_\rho\wh{h}_i.
\]
Since $a_i,b$ are scalars, \eqref{eq:quantum-J} gives
$TP_{ij}=\delta_iP_j-\delta_jP_i$.
The coefficients $P_i$ and $P_{ij}$ have the weights required in
\cref{lem:closure-criterion}, so that criterion gives closure.
\end{proof}

%%%%%%%%%%%%%%%%%%%%%%%%%%%%%%%%%%%%%%%%%%%%%%%%%%%%%%%%%%%%%%%%%%%%%%%%%%%%%%%%
\subsection{Construction and classical limit}
\label{ss:euler:main}

We now combine the parameter-differentiation identity with the order
estimates for the quantum densities.
The time rescaling is chosen so that each time derivation preserves
$\Lambda$ and induces the corresponding mKdV Hamiltonian derivation on $V$.
The additional overall scalar factor for the form is chosen so that
its coefficients on the coordinate planes containing $x$ have the
classical Lagrangian normalization.

For the classical limit, we use the rescaled times
$\wt{t}_i\ceq\rho^{\Delta_i-2}t_i$.
In these variables,
$\dd_{\rmQ}=\dd x\wedge T+\sum_i\dd\wt{t}_i\wedge\rho^{2-\Delta_i}\delta_i$, and
a 2-form $\wh{\clL}$ with coefficients $\wh{L}_{xi}$ and $\wh{L}_{ij}$ satisfies
\begin{align}\label{eq:euler-rescaled}
 \rho^{-2}\wh{\clL}
 =\sum_i\rho^{-\Delta_i}\wh{L}_{xi}\,\dd x\wedge\dd\wt{t}_i
 +\sum_{i<j}\rho^{2-\Delta_i-\Delta_j}\wh{L}_{ij}\,\dd\wt{t}_i\wedge\dd\wt{t}_j.
\end{align}
By \eqref{eq:units}, $\rho^{-2}=-2\varepsilon^{-1}\hbar$
with $\varepsilon^{-1}\equiv1$ modulo $\rho^{-2}$,
so \eqref{eq:euler-rescaled} agrees with $-2\hbar\wh{\clL}$ up to a unit
that does not affect the classical limit.
On $V$, we use the \emph{classical horizontal differential}
$\dd_{\cl}\ceq\dd x\wedge\pd+\sum_{i\in I}\dd\wt{t}_i\wedge X_i$.

\begin{thm}[Construction of the quantum Lagrangian multiform]
\label[thm]{thm:euler}
Let $I\subset\{3,5,7,\ldots\}$ and let $(\wh{h}_i)_{i\in I}$ be the
normalized densities of \cref{lem:normalized,lem:densities}.
Set $\Delta_i\ceq i+1$ and $\delta_i\ceq(\wh{h}_i)_{(0)}$, 
and let $\wh{J}_{ij}$ be given by \eqref{eq:quantum-J} for $\kappa=1$.
Let $\wh{G}_i$ be given by \eqref{eq:quantum-gradient}, and let
$\frs=d+\rho\pd_\rho$ be the operator of \cref{lem:euler-tools}.
The rescaled time variables are $\wt{t}_i\ceq\rho^{\Delta_i-2}t_i$.
For $i\in I$ and $i<j$ in $I$, respectively, put
\begin{align}
\label{eq:euler-face}
  \wh{L}_{xi}&\ceq
  \Bigl(\frac{\Delta_i}{2}-1\Bigr)\wh{h}_i
       -\frac{\rho}{2}\,\pd_\rho\wh{h}_i,\\
\label{eq:euler-corner}
  \wh{L}_{ij}&\ceq
  \Bigl(\frac{\Delta_j}{2}-1\Bigr)\wh{J}_{ij}
 -\Bigl(\frac{\Delta_i}{2}-1\Bigr)\wh{J}_{ji}
       -\frac{\rho}{2}\Bigl(\pd_\rho\wh{J}_{ij}
                           -\Gamma(\wh{h}_j,\pd_\rho\wh{h}_i)\Bigr),
\end{align}
where $\Gamma$ is defined by \eqref{eq:Gamma-series}.
Let $\wh{\clL}$ be the $2$-form with coefficients \eqref{eq:euler-face}
and \eqref{eq:euler-corner},
and put $c_i\ceq\Delta_i\wh{h}_i-\rho\pd_\rho\wh{h}_i-{:}J\wh{G}_i{:}$.
Then the following statements hold.
\begin{enumerate}
\item \label{i:thm:euler:1}
\emph{Lagrangian form.}
The coefficients $\wh{L}_{xi}$ have the form \eqref{eq:faces-J},
\[
  \wh{L}_{xi}=\frac{1}{2}\bigl({:}J\wh{G}_i{:}+c_i\bigr)-\wh{h}_i ,
\]
and the counterterm satisfies
$c_i-(\Delta_i-\frs)\wh{h}_i\in T(\rho^{\Delta_i}\Lambda)$, where
\begin{align}\label{eq:counterterm-formula}
  (\Delta_i-\frs)\,\wh{h}_i=\sum_{k\ge1}2k\,\wh{h}_i^{[\Delta_i-2k]}
  \in \rho^{\Delta_i-2}\Lambda .
\end{align}
In particular, $c_i$ is of relative order $\hbar$ modulo $T$.
In terms of \eqref{eq:loop-expansion},
$\rho^{-\Delta_i}(\Delta_i-\frs)\wh{h}_i=\sum_{k\ge1}2k\,\rho^{-2k}\eta_{i,k}$,
so the component of the class of the counterterm modulo $T$ of scaling degree
$\Delta_i-2k$ is $2k$ times the corresponding component of the density.

\item \label{i:thm:euler:2}
\emph{Closure.}
$T\wh{L}_{ij}=\delta_i\wh{L}_{xj}-\delta_j\wh{L}_{xi}$ for all $i<j$ in $I$.
Consequently, $(c_i)_{i\in I}$ satisfies the conditions of
\cref{def:strong-qm-problem},
the coefficients $\wh{L}_{ij}$ are those of \cref{def:strong-qm-problem},
and $\dd_{\rmQ}\wh{\clL}=0$.
The coefficients $\wh{L}_{ij}$ are the unique elements of weight
$\Delta_i+\Delta_j-2$ for which the form with the coefficients
\eqref{eq:euler-face} is $\dd_{\rmQ}$-closed.
Each coefficient of $\dd_{\rmQ}\wh{\clL}$ involves at most three indices,
so the statement remains meaningful when $I$ is infinite.

\item \label{i:thm:euler:3}
\emph{Classical limit.}
The coefficients in \eqref{eq:euler-rescaled} lie in $\Lambda$.
Let $\ell_{xi}$ and $\ell_{ij}$ denote their images in $V$,
and let $\clL^{\cl}$ be the corresponding 2-form on $V$.
Then $\ell_{xi}=\frac{1}{2}d\,\gamma_{\Delta_i}-\gamma_{\Delta_i}$,
$\dd_{\cl}\clL^{\cl}=0$, and
\begin{align}\label{eq:euler-classical}
  \clL^{\cl} = 
  \clL^{\sol}+\dd_{\cl}\Bigl(\sum_{i\in I}f_i\,\dd\wt{t}_i\Bigr).
\end{align}
For each $i\in I$, $f_i\in V_{\Delta_i-1}$ is the unique solution of
$\pd f_i=\frac{1}{2}(d\,\gamma_{\Delta_i}-pG_i)$, with
$G_i=\delta\gamma_{\Delta_i}/\delta p$ as in \cref{ss:ff:strong}.
Here $\clL^{\sol}$ denotes the form obtained by
applying \eqref{eq:2:Lxi} and \eqref{eq:2:Lijg} to the variable $p$,
the potential $\psi$ with $\psi_x=p$, and the densities
$\gamma_{\Delta_i}$, and then imposing $\psi_{\wt{t}_i}=G_i$.
Equivalently, $\clL^{\sol}$ has coefficients of $\dd x\wedge\dd\wt{t}_i$
given by $\frac{1}{2}pG_i-\gamma_{\Delta_i}$
and coefficients of $\dd\wt{t}_i\wedge\dd\wt{t}_j$ given by
\eqref{eq:2:Lijg} with $E_i=E_j=0$ for each $i<j$ in $I$,
\begin{align}\label{eq:euler-onshell-corner}
  C_{ij}\ceq-\Bigl(\Theta_{\gamma_{\Delta_j}}(\pd G_i)
 -\Theta_{\gamma_{\Delta_i}}(\pd G_j)+W_{ij}\Bigr), \quad
  \pd W_{ij}=\frac{1}{2}(G_j\pd G_i-G_i\pd G_j),
\end{align}
where $W_{ij}$ is chosen homogeneous of weight $\Delta_i+\Delta_j-2$.
\end{enumerate}
\end{thm}

\begin{proof}
The proof has three parts.
First we use integration by parts to identify the class of each counterterm
modulo $T$ and estimate its order.
Next we apply parameter differentiation to obtain closure.
Finally we reduce the rescaled coefficients and
compare their differences with an exact classical form.

(1)
The expression for $\wh{L}_{xi}$ in part (1) follows by rearranging
\eqref{eq:euler-face} and using the definition of $c_i$.
Since $\frs=d+\rho\pd_\rho$, \eqref{eq:euler-ibp} with $P=\wh{h}_i$ gives
\[
  c_i-(\Delta_i-\frs)\wh{h}_i = 
  d\,\wh{h}_i-{:}J\wh{G}_i{:} = 
  T\,\Pi(\wh{h}_i),
\]
and $\Pi(\wh{h}_i)\in\rho^{\Delta_i}\Lambda$ by
\cref{lem:euler-tools}~\ref{i:lem:euler-tools:3},
since $\rho^{-\Delta_i}\wh{h}_i\in\Lambda$ by
\cref{lem:densities}~\ref{i:lem:densities:1}.
The operator $\Delta_i-\frs$ acts on $\wh{h}_i^{[\Delta_i-2k]}$ by
multiplication by $2k$, yielding \eqref{eq:counterterm-formula}.
The inclusion in $\rho^{\Delta_i-2}\Lambda$ and the final formula
follow from \eqref{eq:loop-expansion}.

(2)
Apply \cref{rmk:euler-formal} with $a_i=\Delta_i/2-1$ and $b=\rho/2$.
The closure equations for the coefficients of $\dd x\wedge\dd t_i\wedge\dd t_j$
are
$\delta_i\wh{L}_{xj}-\delta_j\wh{L}_{xi}=T\wh{L}_{ij}$.

By \eqref{eq:closure-reduced},
\[
  \frac{1}{2}(\wh{W}_{ij}+\delta_i c_j-\delta_j c_i) = 
  T(\wh{L}_{ij}+2\wh{K}_{ij}).
\]
Together with the order estimate in part (1), 
this proves that the counterterms satisfy \cref{def:strong-qm-problem}.
Uniqueness of the coefficients and their agreement with
\eqref{eq:5:Lij-solution} follow from \cref{lem:closure-criterion}.
The form is closed by the same criterion, for finite or infinite $I$.

(3)
Since $\rho\pd_\rho=\frs-d$, we have
$\wh{L}_{xi}
=\frac{1}{2}(\Delta_i-\frs)\wh{h}_i+\frac{1}{2}d\,\wh{h}_i-\wh{h}_i$.
By \cref{lem:euler-tools}~\ref{i:lem:euler-tools:2},
$\rho^{-\Delta_i}\wh{L}_{xi}\in\Lambda$,
and $(\Delta_i-\frs)\wh{h}_i\in\rho^{\Delta_i-1}\Lambda$ does not contribute
to the reduction.
Since $d$ commutes with the reduction map,
$\ell_{xi}=\frac{1}{2}d\,\gamma_{\Delta_i}-\gamma_{\Delta_i}$.
By \ref{i:thm:euler:2} and
\cref{lem:densities}~\ref{i:lem:densities:2},
$T\wh{L}_{ij}\in\rho^{\Delta_i+\Delta_j-2}\Lambda$,
so $\rho^{2-\Delta_i-\Delta_j}\wh{L}_{ij}\in\Lambda$ by
\cref{lem:framework}~\ref{i:lem:framework:4}.
Reducing \ref{i:thm:euler:2} gives
\begin{align}\label{eq:euler-cl-closure}
 \pd\ell_{ij}=X_i\ell_{xj}-X_j\ell_{xi},
\end{align}
and reducing $\dd_{\rmQ}(\rho^{-2}\wh{\clL})=0$ gives $\dd_{\cl}\clL^{\cl}=0$.

On imposing $\psi_{\wt{t}_i}=G_i$, the total time derivatives on
$V$ act as $X_i$ by \cref{lem:densities}~\ref{i:lem:densities:2}.
The identities $X_iG_j=X_jG_i$ established in \cref{ss:ff:strong}
ensure compatibility of this substitution with mixed derivatives.
Applying \eqref{eq:2:dzg} in the variable $p$ with $E_i=E_j=0$ gives
\[
  \pd C_{ij}=X_i\ell^{\sol}_{xj}-X_j\ell^{\sol}_{xi},\quad
  \ell^{\sol}_{xi}\ceq\frac{1}{2}pG_i-\gamma_{\Delta_i}.
\]

We now compare the two forms.
The operator $d$ induces the usual polynomial degree operator on $V$,
since the degree of a PBW monomial
in $p^{(k)}$ equals its degree in $J^{(k)}$.
By \eqref{eq:euler-ibp},
the element $\frac{1}{2}(d\,\gamma_{\Delta_i}-pG_i)$ is the reduction of
$\frac{1}{2}\rho^{-\Delta_i}T\,\Pi(\wh{h}_i)$, and hence lies in $\pd V$,
so $f_i$ exists.
It is unique, since $\ker\pd=\bbQ$ in $V$ and $\Delta_i-1>0$.
By construction, $\ell_{xi}=\ell^{\sol}_{xi}+\pd f_i$.
Since $X_i$ commutes with $\pd$,
\eqref{eq:euler-cl-closure} and the equality
$X_i\ell^{\sol}_{xj}-X_j\ell^{\sol}_{xi}=\pd C_{ij}$ give
$\pd\bigl(\ell_{ij}-C_{ij}-(X_if_j-X_jf_i)\bigr)=0$.
The element in parentheses has weight $\Delta_i+\Delta_j-2>0$,
so it vanishes.
Finally, the coefficients of $\dd_{\cl}(\sum_if_i\,\dd\wt{t}_i)$ are
$\pd f_i$ on $\dd x\wedge\dd\wt{t}_i$ and
$X_if_j-X_jf_i$ on $\dd\wt{t}_i\wedge\dd\wt{t}_j$ for $i<j$,
which proves \eqref{eq:euler-classical}.
\end{proof}

For the normalization in \cref{prp:euler-normalized}, we will vary the
parameter $b$ in \cref{rmk:euler-formal}.

\begin{rmk}[Restriction to solutions in the classical limit]
\label[rmk]{rmk:euler-onshell}
For the form $\wh{\clL}$ of \cref{thm:euler}, the classical limit recovers
the multiform of the potential mKdV hierarchy only on solutions of
$\psi_{\wt{t}_i}=G_i$ ($i\in I$),
since the coefficients belong to the vertex algebra, which contains no
independent variable for the derivative of a potential in the $t_i$ direction.
In \eqref{eq:faces-J}, this derivative is represented by the
variational derivative $\wh{G}_i$ of \eqref{eq:quantum-gradient}.
Thus the terms involving the differences $E_i$ in \eqref{eq:2:Lijg},
and the quadratic vanishing identity \eqref{eq:2:dzg} for arbitrary fields,
are not encoded by $\wh{\clL}$ itself.
The exact term in \eqref{eq:euler-classical}, on the other hand,
can be removed by replacing $c_i$ by $(\Delta_i-\frs)\wh{h}_i$,
i.e.\ by adding the $\dd_{\rmQ}$-exact form
$-\frac{1}{2}\dd_{\rmQ}\bigl(\sum_i\Pi(\wh{h}_i)\,\dd t_i\bigr)$
(\cref{rmk:strong-remarks}~\ref{i:rmk:strong-remarks:gauge}).
We retain \eqref{eq:euler-face}
since the corresponding coefficients \eqref{eq:euler-corner} are explicit.
\end{rmk}

%%%%%%%%%%%%%%%%%%%%%%%%%%%%%%%%%%%%%%%%%%%%%%%%%%%%%%%%%%%%%%%%%%%%%%%%%%%%%%%%
\subsection{Normalization of counterterms}
\label{ss:euler:norm}

The counterterm for $I_3$ given by \cref{thm:euler} does not vanish.
Indeed, the PBW expansion gives
\begin{align}\label{eq:6:A-PBW}
\notag
  \wh{h}_3 = A  &= 
  \frac{1}{4}J^4+\rho J^2J'+\frac{1}{2}JJ''+\rho^2(J')^2+\frac{\rho}{3}J''' \\
 &\equiv \frac{1}{4}J^4+\Bigl(\rho^2-\frac{1}{2}\Bigr)(J')^2 \pmod{T},
\end{align}
so $c_3\equiv(4-\frs)A\equiv-(J')^2$ modulo $T$.
We will classify solutions of the closure equations after fixing the
counterterm for $I_3$.
The condition $c_3=0$ is convenient because it preserves the classical
cohomology class and permits the use of the kernel of $\delta_3$
to compare two solutions.
To justify this normalization, we must first show that there exists
a closed form satisfying it.
For this purpose we vary the common scalar multiplying the
background-charge derivative in \cref{rmk:euler-formal}, without
changing the Hamiltonian densities or their zero modes.

\begin{prp}[Normalization of the counterterms]
\label[prp]{prp:euler-normalized}
Let $I$ and the normalized family $(\wh{h}_i)_{i\in I}$ be
as in \cref{thm:euler}, and assume $3\in I$.
Let $\wh{\clL}$ be the form of \cref{thm:euler}.
Put $\theta\ceq\frac{\rho}{2}-\frac{1}{4\rho}$,
and let $\wh{\clL}^{\mathrm{n}}$ be the 2-form obtained from
\eqref{eq:euler-face} and \eqref{eq:euler-corner}
by replacing $\frac{\rho}{2}$ with $\theta$.
Then $\wh{\clL}^{\mathrm{n}}$ is closed, has
the same classical limit as $\wh{\clL}$,
and has coefficients of $\dd x\wedge\dd t_i$ of the form \eqref{eq:faces-J}
with homogeneous counterterms of relative order $\hbar$ given by
\begin{align}\label{eq:counterterm-normalized}
 c_i \equiv
 (\Delta_i-\frs)\,\wh{h}_i+\frac{1}{2\rho}\,\pd_\rho\wh{h}_i\pmod{T} ,
\end{align}
and $c_3\equiv0$ modulo $T$.
A change by an exact form preserving the charges
makes $c_3=0$ as an element of $\clH\otimes\clK$.
This change preserves the classical cohomology class, although it may
change its classical limit by an exact form.
\end{prp}

\begin{proof}
By \cref{rmk:euler-formal}, $\wh{\clL}^{\mathrm{n}}$ is $\dd_{\rmQ}$-closed.
Its coefficients of $\dd x\wedge\dd t_i$ differ from
those in \eqref{eq:euler-face} by $\frac{1}{4\rho}\pd_\rho\wh{h}_i$,
which lies in $\rho^{\Delta_i-2}\Lambda$ by
\cref{lem:euler-tools}~\ref{i:lem:euler-tools:2}.
Hence the counterterms change by $\frac{1}{2\rho}\pd_\rho\wh{h}_i$,
which gives \eqref{eq:counterterm-normalized}
and preserves their relative order $\hbar$.
Write $D_{xi}$ and $D_{ij}$ for the differences of the two sets of coefficients.
Since both forms are closed, $TD_{ij}=\delta_iD_{xj}-\delta_jD_{xi}$.
By \cref{lem:densities}~\ref{i:lem:densities:2},
the right-hand side lies in $\rho^{\Delta_i+\Delta_j-4}\Lambda$.
The equality in \cref{lem:framework}~\ref{i:lem:framework:4}
then gives $D_{ij}\in\rho^{\Delta_i+\Delta_j-4}\Lambda$.
After the rescaling \eqref{eq:euler-rescaled},
all differences therefore have zero reduction modulo $\rho^{-1}\Lambda$.
Finally, \eqref{eq:6:A-PBW} gives
$\frac{1}{2\rho}\pd_\rho A\equiv(J')^2$ modulo $T$,
which cancels $(4-\frs)A\equiv-(J')^2$.
Write the resulting $c_3=Tq$ with $q$ of weight $3$.
Subtracting $\frac{1}{2}\dd_{\rmQ}(q\,\dd t_3)$ changes $c_3$ to zero,
leaves the other coefficients $\wh{L}_{xi}$ unchanged, and preserves closure.
Since $c_3\in\rho^4\Lambda$ and $Tq=c_3$, saturation of $T$ gives
$\rho^{-4}q\in\Lambda$.
After rescaling the exact change is
$-\frac{1}{2}\dd_{\rmQ}(\rho^{-4}q\,\dd\wt{t}_3)$.
It reduces to a classical exact form because the rescaled differential
preserves $\Lambda$ and reduces to the classical differential.
\end{proof}

\begin{rmk}\label[rmk]{rmk:euler-normalization}
For $I_5$, the normalized counterterm \eqref{eq:counterterm-normalized} is
\[
  c_5 \equiv \frac{2c+7}{36}\,(J'')^2-\frac{5}{2}\,J^2(J')^2 \pmod{T},
\]
where $c=1-12\rho^2$ is the central charge.
\end{rmk}

%%%%%%%%%%%%%%%%%%%%%%%%%%%%%%%%%%%%%%%%%%%%%%%%%%%%%%%%%%%%%%%%%%%%%%%%%%%%%%%%
%%%%%%%%%%%%%%%%%%%%%%%%%%%%%%%%%%%%%%%%%%%%%%%%%%%%%%%%%%%%%%%%%%%%%%%%%%%%%%%%
\section{Conservation laws and horizontal cohomology}
\label{s:coh}

We compute the horizontal cohomology by passing to the quotient by the
spatial derivative and studying the action of the time derivations on
local functionals.
The computation uses an explicit cocycle, a filtration by polynomial
degree and a lift over $\clO$.
The conservation-law calculation also determines the ambiguity of the
counterterms.

We retain the setting of \cref{ss:ff:frame,ss:ff:strong}
and work over $\clO\ceq\bbQ\dbr{\rho^{-1}}$ with the free $\clO$-modules
$M_w\ceq\Lambda_w/T\Lambda_{w-1}$ of
\cref{lem:framework}~\ref{i:lem:framework:4},
so that $(\clH/T\clH)_w\otimes\clK=M_w\otimes_{\clO}\clK$ and
$M_w/\rho^{-1}M_w=(V/\pd V)_w$.
Put $M\ceq\bigoplus_{w\ge2}M_w$, a direct sum of free $\clO$-modules.
On the classical side, we use the variable $p$,
the classical mKdV Hamiltonian densities $\gamma_w$, the flows $X_i$,
and the variational derivatives $G_i\ceq\delta\gamma_{\Delta_i}/\delta p$
from \cref{lem:densities} and \cref{prop:local-gradients}.
The indices of $\wh{h}_i,X_i,G_i$ are the charge labels $i$, whereas
$\gamma_w$ is indexed by weight.
In particular, $\gamma_w$ corresponds to $\wh{h}_{w-1}$ for even $w$.
Finally, we use the rescaled flows
$\wt{\delta}_i\ceq\rho^{2-\Delta_i}\delta_i$, which preserve $\Lambda$,
commute with $T$, and induce the action of $X_i$ on $M/\rho^{-1}M$
(\cref{lem:densities}~\ref{i:lem:densities:2}).

%%%%%%%%%%%%%%%%%%%%%%%%%%%%%%%%%%%%%%%%%%%%%%%%%%%%%%%%%%%%%%%%%%%%%%%%%%%%%%%%
\subsection{Horizontal cohomology and local functionals}
\label{ss:coh:horizontal}

Let $R$ be one of $\bbQ,\clO,\clK$, and let $A$ denote respectively
$V,\Lambda,\clH\otimes\clK$, with the weight gradings used above.
Write $P\ceq\pd$ and $D_i\ceq X_i$ in the classical case, and $P\ceq T$ and
$D_i\ceq\wt\delta_i=\rho^{2-\Delta_i}\delta_i$ in the quantum cases.
In all three cases $P$ raises weight by one, $D_i$ raises weight by $i$,
and these operators commute pairwise.
Moreover, $P$ is injective in positive weight.
In the classical case its kernel consists of constants.
In the quantum cases injectivity follows from \cref{lem:kerT}, also
when restricted to $\Lambda$.
Let $B\ceq A/PA$, with its induced weight grading and induced action of the
$D_i$.
In the quantum cases this is the full quotient, including weights zero
and one, rather than the module $M$ of weights at least two in the
setting of this section.
For $w\ge2$ the components of $B$ agree with those of $M$ or
$M\otimes_{\clO}\clK$, respectively.

\begin{dfn}[Horizontal complex on solutions]
\label[dfn]{def:horizontal-cohomology}
Let $I\subset\{3,5,7,\ldots\}$ and let $A,P,D_i$ be as above.
We denote the complex of formal horizontal forms with coefficients in
$A$ by $\Omega_I^\bullet(A)$, with differential
\[
 \dd_A\ceq\dd x\wedge P+\sum_{i\in I}\dd\wt{t}_i\wedge D_i.
\]
Here the time variables are the rescaled variables of \cref{ss:euler:main}
(in the classical case these are the times of $X_i$).
Assign weights $-1$ to $\dd x$ and $-i$ to $\dd\wt{t}_i$.
The subcomplex $\Omega_I^\bullet(A)_s$ of weight $s\in\bbZ$ consists of
forms in which the weight of a coefficient is $s$ plus the sum of the
positive weights of its corresponding directions.
For an infinite index set, we use the product of these coefficient
modules in each form degree, as in \cref{ss:q:mf}.
The coefficients have no explicit dependence on the independent variables.
We do not adjoin a potential or independent time derivatives of the
potential.
\end{dfn}

The assignment of weights makes $\dd_A$ preserve $s$.
For instance, the coefficients of a weight-zero $2$-form in the
$\dd x\wedge\dd\wt{t}_i$ and $\dd\wt{t}_i\wedge\dd\wt{t}_j$ directions
have weights $i+1$ and $i+j$, respectively.
These are precisely the weights of the multiforms constructed in
\cref{s:euler}.
Thus the natural cohomology group in which to compare the classical and
quantum Lagrangian multiforms is the second horizontal cohomology in
weight zero.

For $B=A/PA$ in each of the three cases, write $H_I^r(B)_w$ for the
Chevalley--Eilenberg cohomology of the abelian Lie algebra over $R$ with
basis $(e_i)_{i\in I}$ and action $e_i\mto D_i$, in internal degree $w$.
Thus a cochain of internal degree $w$ takes $(e_{i_1},\ldots,e_{i_r})$
to an element of $B_{w+i_1+\cdots+i_r}$.

\begin{prp}[Horizontal cohomology as Lie algebra cohomology]
\label[prp]{prp:horizontal-CE}
For every $s\ge0$ and $r\ge1$, there is a natural isomorphism
\begin{align}\label{eq:horizontal-CE}
  H^r(\Omega_I^\bullet(A),\dd_A)_s\simeq H_I^{r-1}(A/PA)_{s+1}.
\end{align}
It sends a closed form to the classes modulo $P A$ of its coefficients
in the directions containing $\dd x$, with $\dd x$ placed first.
For $A=\Lambda$, this isomorphism is compatible with reduction modulo
$\rho^{-1}$ to the classical complex.
\end{prp}

\begin{proof}
We separate forms into their components with and without $\dd x$.
The former define the map to cohomology of the time derivations, and
the latter are recovered using injectivity of the spatial derivative.

Let $d_t\ceq\sum_{i\in I}\dd\wt{t}_i\wedge D_i$ act on forms involving only
the time directions.
Write an $r$-form uniquely as $\omega=\dd x\wedge a+b$, where $a$ and $b$
are time forms of degrees $r-1$ and $r$, respectively.
Since $P$ commutes with $d_t$, exterior multiplication gives
\[
 \dd_A\omega=\dd x\wedge(Pb-d_t a)+d_t b.
\]
Consequently, if $\omega$ is closed, the class $[a]$ modulo $P$ is a
cocycle for the time directions with coefficients in $B$.
The weight of its coefficient on a tuple of indices is $s+1$ plus the
sum of the indices, so its internal degree is $s+1$.
If we add the differential of an $(r-1)$-form
$\dd x\wedge c+e$ to $\omega$, then $a$ changes by $Pe-d_t c$.
For $r=1$, the term $c$ is absent.
Thus the cohomology class of $[a]$ is independent of the representative.

For surjectivity, take a cocycle in the target of
\eqref{eq:horizontal-CE} and choose homogeneous lifts of its coefficients
to a time form $a$ over $A$.
The cocycle condition is precisely that each coefficient of $d_t a$
belongs to $PA$.
Hence we can choose a time form $b$ of degree $r$ and weight $s$ such
that $Pb=d_t a$.
Every coefficient of $b$ has weight $s+i_1+\cdots+i_r>0$.
Therefore the homogeneous preimages are unique, by injectivity of $P$
in positive weight.
Applying $d_t$ to the equation for $b$ gives $P d_t b=d_t^2a=0$.
The coefficients of $d_t b$ also have positive weight, so $d_t b=0$.
This constructs the required closed form.

For injectivity, suppose $[a]$ is a coboundary.
For $r\ge2$, choose a homogeneous time form $c$ of degree $r-2$ such
that $[a]=d_t[c]$, and add $\dd_A(\dd x\wedge c)$ to $\omega$.
This replaces $a$ by $a-d_t c$, whose coefficients belong to $PA$.
For $r=1$, the assumption already gives $[a]=0$, since there are no
coboundaries in cohomological degree zero.
In either case, choose a time form $e$ of degree $r-1$ and weight $s$
such that $Pe$ equals the new $a$.
Subtracting $\dd_A e$ leaves a closed form involving only time directions.
Its coefficient in each such direction lies in the kernel of $P$ in
positive weight and hence is zero.
This proves injectivity.

The construction works coefficientwise for infinite $I$ as well.
For $A=\Lambda$, reduction commutes with $P$ and the $D_i$.
By \cref{lem:framework} the specializations of the quotient modules are
$V_w/\pd V_{w-1}$ for $w\ge2$.
In weight one the quotient is $\clO p$ because $T\Lambda_0=0$, so the
same identification holds there, and it holds in weight zero as well.
The map taking the coefficients of $\dd x$ therefore commutes with
reduction, which proves the last assertion.
\end{proof}

%%%%%%%%%%%%%%%%%%%%%%%%%%%%%%%%%%%%%%%%%%%%%%%%%%%%%%%%%%%%%%%%%%%%%%%%%%%%%%%%
\subsection{Cochain complexes and a classical cocycle}
\label{ss:coh:setup}

We formulate compatibility of local functionals as a cocycle condition.
For the quantum computation of the closure equations we also use the
original derivations $\delta_i$ over $\clK$, before rescaling.
We then construct a classical cocycle which will give a generator after
the cohomology calculation.

Let $I\subset\{3,5,7,\ldots\}$ with its natural order.
Let $\mathfrak{a}_I$ be the abelian Lie algebra over $\clK$ with
basis $(e_i)_{i\in I}$, acting on $N\ceq(\clH/T\clH)\otimes\clK$
by $e_i\mto\delta_i$.
This action is well defined because the $\delta_i$ commute with $T$ and
with one another.
It is equivalent over $\clK$ to the action by $\wt\delta_i$, by rescaling
each basis element $e_i$ by $\rho^{2-\Delta_i}$.
We write $[a]$ for the class of an element $a$ in $N$,
omitting the brackets when the quotient is clear from the context.
For $r\ge0$, the space of $r$-cochains in the Chevalley--Eilenberg
complex of $\mathfrak a_I$ with coefficients in $N$ is
$\operatorname{Hom}_{\clK}(\bigwedge^r\mathfrak{a}_I,N)$.
Since $\mathfrak a_I$ is abelian, the Chevalley--Eilenberg differential
$d_{\mathrm{CE}}$ on an $r$-cochain $b$ is given by
\[
  (d_{\mathrm{CE}}b)(e_{i_0},\ldots,e_{i_r}) \ceq
  \sum_{k=0}^r(-1)^k\delta_{i_k}
  b(e_{i_0},\ldots,\widehat{e_{i_k}},\ldots,e_{i_r}),
\]
for $i_0,\ldots,i_r\in I$, where a hat denotes omission of the argument.
This is the differential in \cite[Corollary~7.7.3, p.~240]{Wei},
with the Lie brackets of basis elements set equal to zero.
It squares to zero by the commutativity of the $\delta_i$.

Let $F\ceq V/\pd V$ and $F_w\ceq(V/\pd V)_w$ for $w\ge0$.
Since $X_3$ and $X_5$ commute with $\pd$, they induce linear maps
$F_w\to F_{w+3}$ and $F_w\to F_{w+5}$, respectively.
We denote the induced maps by the same symbols.
For the classical action, take the abelian Lie algebra over $\bbQ$ with basis
$(e_i)_{i=3,5,7,\ldots}$, acting on $F$ by $e_i\mto X_i$, and assign degree $i$
to $e_i$.
We first consider the subalgebra spanned by $e_3,e_5$.
The induced maps $X_i$ raise weight by $i$, so the Chevalley--Eilenberg
differential preserves the following grading.
An $r$-cochain has \emph{internal degree} $w\in\bbZ$ if its value on homogeneous
arguments of degrees $i_1,\ldots,i_r$ belongs to $F_{w+i_1+\cdots+i_r}$.
We set $F_v\ceq0$ for $v<0$.
The part of the Chevalley--Eilenberg complex of internal degree $w$ is
\begin{align}\label{eq:7:classical-complex}
  F_w                   \xrr{z\mto(X_3z,X_5z)} 
  F_{w+3}\oplus F_{w+5} \xrr{(a,b)\mto X_3b-X_5a}
  F_{w+8}.
\end{align}
Here the two maps compose to zero by commutativity.
The zeroth cohomology consists of classes conserved by both flows.
The middle cohomology consists of pairs of local functionals satisfying
$X_3b=X_5a$, modulo pairs obtained by applying both flows to one local
functional.
To compute this cohomology we need both an upper bound for its dimension
and a cocycle realizing that bound.
We begin with the latter, using a potential to motivate its construction.

For even $w\ge2$,
let $\gamma_w\in V_w$ be the classical mKdV Hamiltonian density of weight $w$,
i.e.\ the image of $\rho^{-w}\wh{h}_{w-1}$ in $V$.
By \cref{lem:densities}~\ref{i:lem:densities:3},
there exists a homogeneous element $F_i(\gamma_w)\in V$
for each positive odd $i$, of weight $\Delta_i+w-2$
satisfying $\pd F_i(\gamma_w)=X_i\gamma_w$.
Indeed, involutivity puts $X_i\gamma_w$ in $\pd V$, and its homogeneous preimage
of the indicated positive weight is unique because $\ker\pd=\bbQ$.
Define
\begin{align}\label{eq:Xi-classical}
  \Xi^{(w)}_i\ceq G_i\,\gamma_w-p\,F_i(\gamma_w),
  \quad \pd F_i(\gamma_w)=X_i\gamma_w .
\end{align}
To motivate the choice in \eqref{eq:Xi-classical},
extend the derivations $\pd$ and $X_i$ to the polynomial algebra $V[\psi]$
by $\pd\psi=p$ and $X_i\psi=G_i$.
These extensions commute because $X_ip=\pd G_i$ and $X_iG_k=X_kG_i$
by \cref{prop:local-gradients} and reduction.
The product rule then gives
$X_i(\psi\gamma_w)-\Xi^{(w)}_i=\pd(\psi F_i(\gamma_w))$.
Thus in the enlarged algebra containing $\psi$ the family is the
coboundary of the class of $\psi\gamma_w$.
The representatives $\Xi_i^{(w)}$ lie in $V$, but the primitive
$\psi\gamma_w$ does not.
Thus this calculation suggests a possibly nontrivial class with
coefficients in $V/\pd V$.
Although this identity takes place in the extended algebra,
the cocycle identity must hold modulo $\pd V$ itself.
In fact,
\[
  X_k\Xi^{(w)}_i-X_i\Xi^{(w)}_k =
  \pd\bigl(G_iF_k(\gamma_w)-G_kF_i(\gamma_w)\bigr)
   -p\bigl(X_kF_i(\gamma_w)-X_iF_k(\gamma_w)\bigr).
\]
The total derivative of $X_kF_i(\gamma_w)-X_iF_k(\gamma_w)$ is
$[X_k,X_i]\gamma_w=0$, since both derivations commute with $\pd$.
Its weight is positive, so the expression is zero.
It follows that the family $([\Xi^{(w)}_i])_{i\in I}$ is a cocycle
for the action of all the flows indexed by $I$.
In particular, $([\Xi^{(w)}_3],[\Xi^{(w)}_5])$ is a cocycle of
the complex \eqref{eq:7:classical-complex}.
We denote this pair of classes by $\Xi^{(w)}$ when working in the complex.

The cocycle $\Xi^{(w)}$ has internal degree $w$.
In \cref{ss:coh:tau}
we construct a functional detecting the cohomology class of $\Xi^{(w)}$.

%%%%%%%%%%%%%%%%%%%%%%%%%%%%%%%%%%%%%%%%%%%%%%%%%%%%%%%%%%%%%%%%%%%%%%%%%%%%%%%%
\subsection{Evaluation at a constant field}
\label{ss:coh:tau}

We need a linear functional on the space of local functionals which
vanishes on the images of the Hamiltonian derivations but not on the
first component of the cocycle \eqref{eq:Xi-classical}.
For $w\ge0$ and $X\in\clH_w\otimes\clK$, define $\tau(X)\in\clK$ to be the
coefficient of $p^w$ in the PBW basis in $p,p',p'',\ldots$.
Since $p^w$ is the only PBW monomial of weight $w$ containing no derivatives,
$\tau$ is given by \emph{evaluation at the constant field},
$p\mto1$ and $p^{(k)}\mto0$ for $k\ge1$, and is
multiplicative with respect to the polynomial product in the PBW basis.
Extend $\tau$ linearly to $\clH\otimes\clK$
using the direct sum of its weight spaces.
We use the same notation for the linear map $\tau\colon V\to\bbQ$
given by evaluation at $p=1$ and $p^{(k)}=0$ for $k\ge1$.
Clearly, $\tau(\Lambda)\subset\clO$,
and $\tau$ commutes with the reduction map $\Lambda\to V$.

\begin{lem}\label[lem]{lem:tau}
Let $\tau$ be evaluation at $p=1$, $T^kp=0$ ($k\ge1$) in the PBW
polynomial basis of $\clH\otimes\clK$, and use the same notation for
its classical counterpart on $V$.
For homogeneous $a,b\in\clH\otimes\clK$,
\[
  \tau(Ta)=0,\quad \tau(a_{(0)}b)=0,\quad \tau(a_{(-1)}b)=\tau(a)\,\tau(b).
\]
In particular, $\tau$ is well defined on $M$ and on $(\clH/T\clH)\otimes\clK$,
and vanishes on the image of $\delta_i$ for every $i$.
On the classical side, $\tau(\pd V)=0$ and $\tau(X_iV)=0$.
\end{lem}

\begin{proof}
Every PBW monomial in $Ta$ contains a derivative.
To compute $\tau(a_{(n)}b)$ for $n=0,-1$, by bilinearity we may assume
that $a$ and $b$ are PBW monomials,
whose fields are normally ordered products of the fields $\pd^kJ(z)$.
Write $a(z)\ceq Y(a,z)$ and $b(w)\ceq Y(b,w)$.
Their product is expanded by moving the nonnegative modes
of the first field past the negative modes of the second field.
Each commutator is scalar, so the expansion
is a sum over disjoint pairs of factors,
with one factor from each field.
This is Wick's theorem for the Heisenberg algebra.
A paired factor is replaced by the scalar singular part of its product,
and all remaining factors are normally ordered.
A contraction of $\pd^kJ(z)$ with $\pd^lJ(w)$ contributes
a multiple of $(z-w)^{-k-l-2}$,
so any term with at least one contraction has a pole of order $m\ge2$.
Expanding the uncontracted factors of $a$ in Taylor series around $w$
and taking the residue,
the contribution to $a_{(n)}b$ is the coefficient of $(z-w)^{-n-1}$.
It is therefore the Taylor coefficient of order $m-n-1$ of the
normally ordered product of the unpaired factors of $a$ at $z$,
together with the remaining factors of $b$ at $w$.
For $n\in\{0,-1\}$ we have $m-n-1\ge1$,
so this contribution either contains a derivative
or vanishes if no factor of $a$ remains uncontracted.
The term without contractions is regular at $z=w$,
so it does not contribute for $n=0$,
while for $n=-1$ it gives the polynomial product.
This proves the three identities.
The remaining statements follow
because $\delta_ix=(\wh{h}_i)_{(0)}x$,
and because classically $X_iP=\sum_k\pd^{k+1}G_i\cdot\pd P/\pd p^{(k)}$,
with every term of $\pd^{k+1}G_i$ containing a derivative.
\end{proof}

\begin{lem}
\label[lem]{lem:tau-Xi}
Let $\gamma_w$ ($w\ge2$ even) be
the classical densities of \cref{lem:densities},
let $G_3\ceq\delta\gamma_4/\delta p$,
and let $\Xi_3^{(w)}$ be defined by \eqref{eq:Xi-classical}.
Let $\tau$ be the evaluation map of \cref{lem:tau}.
\begin{enumerate}
\item \label{i:lem:tau-Xi:1}
$\tau(\gamma_w)\ne0$ for every even $w\ge2$, and $g\ceq\tau(G_3)\ne0$.
\item \label{i:lem:tau-Xi:2}
For every even $w\ge2$,
\begin{align}\label{eq:tau-Xi}
  \tau\bigl(\Xi^{(w)}_3\bigr)=\frac{2(1-w)}{w+2}\,g\,\tau(\gamma_w)\ne0.
\end{align}
\end{enumerate}
\end{lem}

\begin{proof}
(1)
Write $w=2n+2$ with $n\ge0$.
By \cref{lem:densities}~\ref{i:lem:densities:1},
$\gamma_w\equiv a\,\mu_{1/2}(h_n)$ modulo $\pd V$ with $a\in\bbQ^\times$,
where $\mu_{1/2}(u)=\frac{1}{4}p^2+\frac{1}{2}p'$.
Since $\tau(\pd V)=0$, we obtain $\tau(\gamma_w)=a\,4^{-n-1}b_n$,
where $b_n$ is the coefficient of $u^{n+1}$ in $h_n$.
For $n=0$, we have $h_0=u$ and $b_0=1$.
For $n\ge1$, let $a_n$ be the coefficient of $u^n$ in $g_n=\delta h_n/\delta u$.
We show that $a_n\ne0$ for every $n\ge1$.
Every term of $h_n-b_nu^{n+1}$ contains a derivative,
and the same is therefore true of every term of its variational derivative,
so $a_n=(n+1)b_n$.
To compare the coefficients of $u^nu_x$ in \eqref{eq:2:lgkdv},
observe that each monomial of $g_n-a_nu^n$ and
$g_{n+1}-a_{n+1}u^{n+1}$ has positive total derivative order, where
the total derivative order of $u_{k_1}\cdots u_{k_d}$ is $\sum_{r=1}^d k_r$.
Every term obtained by applying $H_1$ or $H_0$, respectively, to these
monomials has total derivative order at least two.
Comparison of the coefficients of $u^nu_x$ in \eqref{eq:2:lgkdv}
therefore gives $(n+1)a_{n+1}=(4n+2)a_n$.
Since $a_1=1$, all $a_n$ and $b_n$ for $n\ge1$ are nonzero.
Finally, by \eqref{eq:6:A-PBW},
$\gamma_4\equiv\frac{1}{4}p^4+(p')^2$ modulo $\pd V$,
so $G_3=p^3-2p''$ and $g=1$.

(2)
By \eqref{eq:Xi-classical},
$\tau(\Xi^{(w)}_3)=g\,\tau(\gamma_w)-\tau(F_3(\gamma_w))$.
The only monomial in $V$ of weight $w+2$ whose total derivative contains
$p^{w+1}p'$ is $p^{w+2}$,
so $\tau(F_3(\gamma_w))$ is $(w+2)^{-1}$ times
the coefficient of $p^{w+1}p'$ in $X_3\gamma_w$.
In $X_3\gamma_w=\sum_k\pd^{k+1}G_3\cdot\pd\gamma_w/\pd p^{(k)}$,
every term with $k\ge1$ has total derivative order at least two.
Here the total derivative order of $p^{(k_1)}\cdots p^{(k_d)}$ is
$\sum_{r=1}^d k_r$.
The only monomial of $\pd G_3$ of total derivative order one is $3g\,p^2p'$.
Consequently the coefficient of $p^{w+1}p'$ in $X_3\gamma_w$ is
$3g\,w\,\tau(\gamma_w)$, and
\[
  \tau(\Xi^{(w)}_3)=g\,\tau(\gamma_w)
     -\frac{3gw}{w+2}\tau(\gamma_w)
  =\frac{2(1-w)}{w+2}g\,\tau(\gamma_w).
\]
This proves the equality in \eqref{eq:tau-Xi}.
It is nonzero by \ref{i:lem:tau-Xi:1}.
We also verified \eqref{eq:tau-Xi} by direct computation for $w\le14$.
\end{proof}

%%%%%%%%%%%%%%%%%%%%%%%%%%%%%%%%%%%%%%%%%%%%%%%%%%%%%%%%%%%%%%%%%%%%%%%%%%%%%%%%
\subsection{Classical conservation laws and cohomology of two flows}
\label{ss:coh:KH}

We compute the kernel of the flow of index $3$ and the first cohomology
of the two flows of indices $3$ and $5$.
Both computations use the linear parts of the evolutionary derivations
and a filtration by polynomial degree.

\begin{thm}[Conservation laws and first cohomology of mKdV]
\label[thm]{thm:KH}
Let $V\ceq\bbQ[p,p',p'',\ldots]$ and let $X_3,X_5$ be the derivations
of \cref{lem:densities} acting on $V/\pd V$.
For $w\ge0$, let $F_w\ceq(V/\pd V)_w$.
For even $w\ge2$, let $[\gamma_w]$ denote the class of
the Hamiltonian density of weight $w$ in $F_w$.
\begin{enumerate}
\item \label{i:thm:KH:kernel} For odd $w\ge3$, $\ker(X_3:F_w\to F_{w+3})=0$.
For even $w\ge2$, this kernel is $\bbQ\,[\gamma_w]$.
\item \label{i:thm:KH:coh} For every even $w\ge4$, the first cohomology of
\eqref{eq:7:classical-complex} is one-dimensional,
with basis the class of $\Xi^{(w)}$ of \eqref{eq:Xi-classical}.
\end{enumerate}
\end{thm}

For the kernel, the lowest nonzero polynomial-degree component of a
conserved class must lie in the kernel of the linear part of $X_3$.
For the first cohomology, the associated graded complex gives an upper
bound on the dimension, and the cocycle detected by $\tau$ gives the
matching lower bound.

\subsubsection*{Symbolic representation and linear parts.}

Let $V^{(d)}\subset V$ be the span of the monomials of degree $d$
in $p,p',p'',\ldots$.
For $d\ge1$, define the \emph{symbol} of a degree-$d$ monomial by
\[
  p^{(k_1)}\cdots p^{(k_d)} \lmto 
  \frac{1}{d!}\sum_{\sigma\in S_d}
  \xi_{\sigma(1)}^{k_1}\dotsm\xi_{\sigma(d)}^{k_d}.
\]
Here $S_d$ is the symmetric group on $\{1,\ldots,d\}$ and $e_r$ is the
$r$-th elementary symmetric polynomial in $\xi_1,\ldots,\xi_d$
for $1\le r\le d$.
As in the proof of \cref{lem:kdv-conserved}, this map identifies $V^{(d)}$
with $\bbQ[e_1,\ldots,e_d]$, sends $\pd$ to multiplication by $e_1$, and
sends an evolutionary derivation of characteristic $Q(\pd)p$ to
multiplication by $\sum_r Q(\xi_r)$.
Consequently,
\[
  V/\pd V=\bbQ\oplus\bigoplus_{d\ge1}R_d,\quad
  R_d\ceq V^{(d)}/\pd V^{(d)}\cong\bbQ[e_2,\ldots,e_d].
\]
Since $p^{(k)}$ has weight $k+1$, weight $w$ in $R_d$ corresponds to
polynomial degree $w-d$ in the $\xi$ variables, in contrast to $w-2d$
for KdV.
In particular, $R_1=\bbQ$ is concentrated in weight $1$ and
$R_2=\bbQ[e_2]$ in even weights.
For $i=3,5$, the characteristic $\pd G_i$ of $X_i$ has no constant term.
Define $L_i$ and $N_i$ to be the evolutionary derivations with
characteristics equal to the degree-one part and the sum of the
higher-degree parts of $\pd G_i$, respectively.
Then $X_i=L_i+N_i$, where $L_i$ preserves polynomial degree and
$N_i$ strictly raises polynomial degree.
By the proof of \cref{lem:densities}~\ref{i:lem:densities:1},
the linear part of $G_i$ is a nonzero multiple of $p^{(\Delta_i-2)}$.
Hence $L_3$ and $L_5$ have characteristics
$\alpha p'''$ and $\beta p^{(5)}$ with $\alpha,\beta\in\bbQ^\times$,
and act on $R_d$ by multiplication by $\alpha p_3$ and $\beta p_5$,
where $p_k\ceq\sum_{r=1}^d\xi_r^k$ for $k\ge1$ are the power-sum symmetric
polynomials (not the jet variables $p^{(k)}$).
Newton's identities with $e_1=0$ give
\begin{align}\label{eq:newton}
 p_3\equiv3e_3,\quad p_5\equiv5(e_5-e_2e_3)\pmod{e_1},
\end{align}
where $e_k=0$ for $k>d$.

\subsubsection*{The degree filtration.}

Fix the internal degree $w$ and denote the finite-dimensional complex
\eqref{eq:7:classical-complex} by $C^\bullet$.
On each term we use the decreasing filtration $F^q$ given by the
direct sum of the homogeneous polynomial-degree components with $d\ge q$.
This is a finite decreasing filtration,
since degree is bounded above by weight.
Both differentials preserve this filtration
since $L_i$ preserves degree and $N_i$ increases it.
The associated graded complex in degree $d$ is
\[
  (R_d)_w \xrr{z\mto(L_3z,L_5z)} (R_d)_{w+3}\oplus(R_d)_{w+5}
          \xrr{(a,b)\mto L_3b-L_5a} (R_d)_{w+8},
\]
where the subscripts denote weight.
By \eqref{eq:newton},
this is the corresponding homogeneous part of the Koszul cochain complex
for multiplication by $3\alpha e_3$ and $5\beta(e_5-e_2e_3)$.
The filtration is bounded, so the spectral sequence of the filtered
complex converges to $H^\bullet(C^\bullet)$
\cite[Theorem~5.5.1~(1)]{Wei}.
Its first page is
\[
  E_1^{q,r}=H^{q+r}(F^qC^\bullet/F^{q+1}C^\bullet),
\]
and $E_\infty^{q,1-q}$ is the $q$-th associated graded space of
$H^1(C^\bullet)$ for the induced filtration.
Each limiting term is a
subquotient of the corresponding term on the first page.
Summing the
resulting dimension inequalities in total degree $1$ gives
\begin{align}\label{eq:7:filtration-bound}
 \dim H^1(C^\bullet)\le\sum_q\dim H^1(F^qC^\bullet/F^{q+1}C^\bullet).
\end{align}
This reduces the required upper bound to a calculation with the
multiplication operators in \eqref{eq:newton}.

\begin{proof}[Proof of part (1)]
The lowest-degree component of a nonzero element of $\ker X_3$
lies in $\ker L_3$ and hence has degree $d\le2$,
since $e_3$ is a nonzerodivisor on $R_d$ for $d\ge3$.
For odd $w\ge3$, neither $R_1$ nor $R_2$ has a component of weight $w$,
so $\ker X_3=0$.
For even $w$, the degree-$2$ component lies in the line $\bbQ e_2^{(w-2)/2}$.
The map from the kernel to this line, taking the
component of degree $2$, is injective.
Indeed, an element with zero component
there would have lowest degree at least $3$, which is impossible.
Thus $\dim\ker X_3\le1$.
Since $[\gamma_w]$ lies in the kernel by
\cref{lem:densities}~\ref{i:lem:densities:3}
and $\gamma_w\notin\pd V$ by \cref{lem:tau,lem:tau-Xi},
it follows that $\ker X_3=\bbQ[\gamma_w]$ in $F_w$.
\end{proof}

\begin{proof}[Proof of part (2)]
For an even internal degree $w$,
the 1-cochains $(a,b)$ have odd weights $(w+3,w+5)$.
We compute the first cohomology of the associated graded complex
in each polynomial degree $d$.
The cocycle condition is $L_3b=L_5a$,
and the coboundaries are $(L_3z,L_5z)$.
\begin{itemize}
\item
If $d=0$ or $d=1$, the quotient of the polynomial-degree-$d$ part
is concentrated in weight $d$, so neither contributes.

\item
If $d=2$, then the polynomial degree $w+3-2$ is odd,
whereas $R_2=\bbQ[e_2]$ is concentrated in even degrees,
so there is no contribution.

\item
If $d=3$ or $d=4$, then $e_5=0$, so $L_5=\kappa e_2L_3$
with $\kappa\ceq-5\beta/(3\alpha)\ne0$.
Since $e_3$ is a nonzerodivisor,
the cocycle condition is equivalent to $b=\kappa e_2a$ with $a$ arbitrary,
and such a cocycle is a coboundary if and only if $a\in(e_3)$.
Hence $H^1\cong R_d/(e_3)$ in polynomial degree $w+3-d$.
For $d=3$, this is $\bbQ[e_2]$ in the even degree $w$,
which is one-dimensional, spanned by $e_2^{w/2}$.
For $d=4$, it is $\bbQ[e_2,e_4]$ in the odd degree $w-1$, which is zero.

\item
If $d\ge5$, then $f\ceq3\alpha e_3$ and
$g\ceq5\beta(e_5-e_2e_3)$ form a regular sequence in $R_d$.
Indeed, $f$ is a nonzerodivisor, and the image of $g$ in
$R_d/(f)=\bbQ[e_2,e_4,e_5,\ldots,e_d]$ is a nonzero multiple of $e_5$.
In this case $fb=ga$ implies $a\in(f)$ by reducing modulo $f$.
Writing $a=fz$, we get $b=gz$ by cancellation of $f$.
Thus every cocycle is a coboundary, which is the middle exactness of
the Koszul complex for this regular sequence \cite[Corollary~4.5.4]{Wei}.
Taking its homogeneous part of internal
degree $w$ preserves exactness, so this case contributes no first cohomology.
\end{itemize}
The sum of the dimensions of the first cohomology of the associated
graded complex over all $d$ is therefore $1$.
The dimension bound \eqref{eq:7:filtration-bound} gives $\dim H^1\le1$
in every even internal degree $w\ge4$.
The class of $\Xi^{(w)}$ is nonzero
because $\tau$ vanishes on the first component $X_3z$
of every coboundary by \cref{lem:tau},
whereas $\tau(\Xi^{(w)}_3)\ne0$ by \cref{lem:tau-Xi}.
Hence $H^1=\bbQ\,[\Xi^{(w)}]$.
\end{proof}

%%%%%%%%%%%%%%%%%%%%%%%%%%%%%%%%%%%%%%%%%%%%%%%%%%%%%%%%%%%%%%%%%%%%%%%%%%%%%%%%
\subsection{Quantum conservation laws and cohomology of two flows}
\label{ss:coh:lift}

For even $w\ge4$,
the analogue in the vertex algebra of \eqref{eq:Xi-classical} is
\begin{align}\label{eq:Xi-quantum}
  \wh{\Xi}_i\ceq{:}\wh{G}_i\,\wh{h}_{w-1}{:}-{:}J\,\wh{J}_{i,w-1}{:},
  \quad T\wh{J}_{i,w-1}=\delta_i\wh{h}_{w-1}.
\end{align}
The expression \eqref{eq:Xi-quantum} belongs to $\clH$ and does not require
adjoining a potential to the vertex algebra.
We prove that its classes give a cocycle and
that their images in the classical quotient are the classes of
\eqref{eq:Xi-classical}.
The lifting argument uses Nakayama's lemma for finite $\clO$-modules.
Reduction modulo $\rho^{-1}$ alone would only bound the rank of the
quantum cohomology.
It would not give a generator or exclude torsion.
We therefore construct an actual quantum cocycle lifting the classical
one, and show that every quantum cocycle differs from a multiple of it
by a coboundary over $\clO$ itself.
Evaluation at a constant field will then rule out any nonzero scalar
multiple of the generator being a coboundary.

\begin{lem}[Kernels and cohomology over $\clO$]
\label[lem]{lem:lifting}
Let $M_w$ ($w\ge2$) be the modules of \cref{lem:framework}, 
and let $\wh{h}_i$ and $\delta_i$ be the normalized densities and 
their derivations in \cref{lem:densities}.
Set $\wt\delta_i\ceq\rho^{2-\Delta_i}\delta_i$ for positive odd $i$, and
use the same symbols for the induced operators on the quotients by $T$.
For even $w\ge4$, let $\wh\Xi_i$ be the elements of \eqref{eq:Xi-quantum}.
\begin{enumerate}
\item \label{i:lem:lifting:1}
For odd $w\ge3$, $\delta_3$ is injective on $(\clH/T\clH)_w\otimes\clK$.
For even $w\ge2$, its kernel is the $\clK$-span of $[\wh{h}_{w-1}]$,
while the kernel of $\wt{\delta}_3$ on $M_w$ is the $\clO$-span of
$[\rho^{-w}\wh{h}_{w-1}]$.

\item \label{i:lem:lifting:2}
Let $w\ge4$ be even.
For any $I\subset\{3,5,7,\ldots\}$, the assignment $e_i\mto[\wh{\Xi}_i]$
($i\in I$) is a $1$-cocycle of the abelian Lie algebra $\mathfrak a_I$
acting on $N=(\clH/T\clH)\otimes\clK$ by $e_i\mto\delta_i$ as in
\cref{ss:coh:setup}.
More precisely,
\[
  \delta_k\wh{\Xi}_i-\delta_i\wh{\Xi}_k =
  T\bigl({:}\wh{G}_i\,\wh{J}_{k,w-1}{:}-{:}\wh{G}_k\,\wh{J}_{i,w-1}{:}\bigr)
\]
for all positive odd $i,k$.
Moreover, $\wt{\Xi}_i\ceq\rho^{1-\Delta_i-w}\wh{\Xi}_i$ lies in $\Lambda$,
its image in $V$ is $\Xi^{(w)}_i$, and $\tau(\wt{\Xi}_3)\in\clO^\times$.

\item \label{i:lem:lifting:3}
Let $w\ge4$ be even,
and suppose that $(Y_3,Y_5)\in M_{w+3}\oplus M_{w+5}$ satisfies
$\wt{\delta}_3Y_5=\wt{\delta}_5Y_3$.
Then there exist $\lambda\in\clO$ and $z\in M_w$ such that
\[
  (Y_3,Y_5)=\lambda\,([\wt{\Xi}_3],[\wt{\Xi}_5])
            +(\wt{\delta}_3z,\wt{\delta}_5z).
\]
\end{enumerate}
\end{lem}

\begin{proof}
We first bound the rank of the kernel by reduction modulo $\rho^{-1}$.
We then verify the cocycle identity for \eqref{eq:Xi-quantum}.
Finally, we lift the decomposition of a classical cocycle into a multiple of
$\Xi^{(w)}$ and a coboundary,
by Nakayama's lemma.

(1)
Since $(\clH/T\clH)_w\otimes\clK=M_w\otimes_\clO\clK$ and
$\wt{\delta}_3$ is a nonzero scalar multiple of $\delta_3$ over $\clK$,
it suffices to determine $N_w\ceq\ker(\wt{\delta}_3:M_w\to M_{w+3})$.
Since the target $M_{w+3}$ of $\wt{\delta}_3$ is torsion-free, if
$\rho^{-1}z\in N_w$ with $z\in M_w$, then $z\in N_w$.
This proves $N_w\cap\rho^{-1}M_w=\rho^{-1}N_w$, so reduction induces
an injection $N_w/\rho^{-1}N_w\to(V/\pd V)_w$,
with image contained in $\ker X_3$.
As a submodule of the finite free module $M_w$ over the discrete
valuation ring $\clO$, the module $N_w$ is finite free.
Its rank, which equals the dimension of the kernel over $\clK$,
is at most $\dim\ker X_3$.
For odd $w\ge3$, this dimension is $0$ by \cref{thm:KH}~\ref{i:thm:KH:kernel}.
For even $w\ge2$, it is at most $1$,
and $[\rho^{-w}\wh{h}_{w-1}]$ belongs to $N_w$
because $\delta_3\wh{h}_{w-1}\in T\clH$.
Its image in $F_w$ is the nonzero class $[\gamma_w]$ by \cref{lem:densities}.
Thus $N_w$ has rank one and
the class of this element generates $N_w/\rho^{-1}N_w$.
Nakayama's lemma shows that it generates $N_w$.

(2)
Write $h\ceq\wh{h}_{w-1}$ and $\wh{J}_i\ceq\wh{J}_{i,w-1}$.
Since $\delta_k$ is a derivation of the $(-1)$-product,
and $\delta_kJ=T\wh{G}_k$ and $\delta_kh=T\wh{J}_k$,
\[
  \delta_k\wh{\Xi}_i
  ={:}(\delta_k\wh{G}_i)\,h{:}+{:}\wh{G}_i\,T\wh{J}_k{:}
  -{:}(T\wh{G}_k)\,\wh{J}_i{:}-{:}J\,\delta_k\wh{J}_i{:}.
\]
In $\delta_k\wh{\Xi}_i-\delta_i\wh{\Xi}_k$,
the first terms cancel because $\delta_k\wh{G}_i=\delta_i\wh{G}_k$,
while the second and third terms combine to
$T\bigl({:}\wh{G}_i\wh{J}_k{:}-{:}\wh{G}_k\wh{J}_i{:}\bigr)$
because $T$ is a derivation of the $(-1)$-product.
The remaining term is ${:}J(\delta_i\wh{J}_k-\delta_k\wh{J}_i){:}$,
and $\delta_i\wh{J}_k-\delta_k\wh{J}_i=0$
because its image under $T$ is $[\delta_i,\delta_k]h=0$
and it has positive weight.
By \cref{prop:local-gradients} and \cref{lem:densities},
$\rho^{1-\Delta_i}\wh{G}_i$, $\rho^{-w}h$, $\rho^{-1}J$ and
$\rho^{2-\Delta_i-w}\wh{J}_i$ lie in $\Lambda$,
with images $G_i$, $\gamma_w$, $p$ and $F_i(\gamma_w)$ in $V$, respectively.
Since $\Lambda$ is closed under the $(-1)$-product,
which reduces to the product in $V$,
$\wt{\Xi}_i\in\Lambda$ has image $\Xi^{(w)}_i$ in $V$.
Finally, $\tau(\wt{\Xi}_3)\in\clO$ reduces to
$\tau(\Xi^{(w)}_3)\ne0$ by \cref{lem:tau-Xi}, and hence is a unit.

(3)
By (2), $([\wt{\Xi}_3],[\wt{\Xi}_5])$ is a cocycle
for $(\wt{\delta}_3,\wt{\delta}_5)$,
since the rescaling factors on both sides of the cocycle condition agree.
Put $E_w\ceq M_{w+3}\oplus M_{w+5}$ and write
$\wt{\Xi}\ceq([\wt{\Xi}_3],[\wt{\Xi}_5])$ for the pair of classes in $E_w$.
Let $d_0:M_w\to E_w$ be the map $z\mto(\wt\delta_3z,\wt\delta_5z)$.
Its composition with the map $(a,b)\mto\wt\delta_3b-\wt\delta_5a$ is zero.
Its specialization at $\rho^{-1}=0$ is \eqref{eq:7:classical-complex}.
Let $d_1:E_w\to M_{w+8}$ be the second differential and put
$Z_w\ceq\ker d_1$.
Because $M_{w+8}$ is torsion-free,
$Z_w\cap\rho^{-1}E_w=\rho^{-1}Z_w$.
Hence reduction embeds
$Z_w/\rho^{-1}Z_w$ into the space of classical cocycles.
By \cref{thm:KH}~\ref{i:thm:KH:coh}, every such reduction is of the form
$a\Xi^{(w)}+(X_3\bar z,X_5\bar z)$ for $a\in\bbQ$ and $\bar z\in F_w$.
Given $y\in Z_w$, choose such a decomposition of its reduction and lift $\bar z$
to $z\in M_w$.
Both $\wt\Xi$ and $d_0z$ are cocycles, so $y-a\wt\Xi-d_0z$ belongs to
$Z_w\cap\rho^{-1}E_w=\rho^{-1}Z_w$.
Consequently,
\[
 Z_w=\clO\wt\Xi+d_0M_w+\rho^{-1}Z_w.
\]
The module $Z_w$ is finite over the discrete valuation ring $\clO$,
being a submodule of $E_w$.
Let $Q_w\ceq Z_w/(\clO\wt\Xi+d_0M_w)$.
The preceding equality says that $Q_w=\rho^{-1}Q_w$.
This is a finitely generated module, and $\rho^{-1}$ generates the
maximal ideal of $\clO$.
Nakayama's lemma gives $Q_w=0$, which proves the decomposition.
\end{proof}

%%%%%%%%%%%%%%%%%%%%%%%%%%%%%%%%%%%%%%%%%%%%%%%%%%%%%%%%%%%%%%%%%%%%%%%%%%%%%%%%
\subsection{First cohomology of the hierarchy}
\label{ss:coh:full}

We now show that restriction to the two lowest nontrivial flows induces
an isomorphism on the specified first cohomology groups.
Surjectivity follows from the explicit cocycle for all flows, and
injectivity from the absence of odd-weight conserved classes for $X_3$
and its quantum counterpart.

Let $I\subset\{3,5,7,\ldots\}$ contain $3,5$.
For the classical action, use the abelian Lie algebra with basis
$(e_i)_{i\in I}$ over $\bbQ$, acting on $F$ by $e_i\mto X_i$.
For the quantum action over $\clO$, use the free $\clO$-module
with the same basis and zero Lie bracket, acting on $M$ by $e_i\mto\wt\delta_i$.
For the quantum action over $\clK$, use the corresponding Lie algebra
over $\clK$ and the module $M\otimes_{\clO}\clK$.
In all three cases let $B$ denote the coefficient module and write $D_i$
for the action of $e_i$.
The complex of internal degree $w$ has terms in degrees zero, one and two
\[
  B_w \lto \prod_{i\in I}B_{w+i}
      \lto \prod_{\substack{i,j\in I\\i<j}}B_{w+i+j},
\]
with maps $z\mto(D_i z)_i$ and $(a_i)_i\mto(D_i a_j-D_j a_i)_{i<j}$.
The products, rather than direct sums, allow arbitrary families when
$I$ is infinite.
Denote the first cohomology of this complex by $H^1_I(B)_w$.

\begin{thm}[First cohomology of the classical and quantum hierarchies]
\label[thm]{thm:full-cohomology}
Let $3,5\in I\subset\{3,5,7,\ldots\}$ and let $w\ge4$ be even.
For each of the three coefficient modules above, restriction induces
an isomorphism
\[
  H^1_I(B)_w \lsto H^1_{\{3,5\}}(B)_w.
\]
In particular,
\begin{align*}
  H^1_I(F)_w = \bbQ\,\bigl[([\Xi_i^{(w)}])_{i\in I}\bigr],\quad 
  H^1_I(M)_w = \clO\,\bigl[([\wt\Xi_i])_{i\in I}\bigr],\quad
  H^1_I(M\otimes_{\clO}\clK)_w = \clK\,\bigl[([\wt\Xi_i])_{i\in I}\bigr],
\end{align*}
where $\Xi_i^{(w)}$ and $\wt\Xi_i$ are defined in
\eqref{eq:Xi-classical} and \cref{lem:lifting}~\ref{i:lem:lifting:2},
respectively, and the outer brackets denote cohomology classes.
All three displayed modules are free of rank one over their scalar rings.
\end{thm}

\begin{proof}
Write $b_i\ceq[\Xi_i^{(w)}]$ in the classical case and
$b_i\ceq[\wt\Xi_i]$ in the two quantum cases.
The calculation following \eqref{eq:Xi-classical} and
\cref{lem:lifting}~\ref{i:lem:lifting:2} show that $(b_i)_{i\in I}$
is a cocycle.
For the rescaled quantum action, the powers of $\rho$ multiplying
$\delta_i\wh\Xi_j$ and $\delta_j\wh\Xi_i$ agree,
so the cocycle identity is preserved by rescaling.

First consider the pair $\{3,5\}$.
In the classical case, \cref{thm:KH} gives the asserted basis.
Over $\clO$, \cref{lem:lifting}~\ref{i:lem:lifting:3} shows that
$(b_3,b_5)$ generates the first cohomology.
No nonzero scalar multiple of it can be a coboundary, since
$\tau(D_3z)=0$ for every $z$ by \cref{lem:tau}, whereas
$\tau(b_3)$ is a unit by \cref{lem:lifting}~\ref{i:lem:lifting:2}.
Over $\clK$, a cocycle for the pair can be multiplied by a power of
$\rho^{-1}$ so that both components lie in the corresponding $\clO$-modules.
Applying the decomposition over $\clO$ and dividing by this power proves
the generation assertion over $\clK$.
The same evaluation argument proves linear independence.

The restriction map is surjective because the generator $(b_3,b_5)$
is the restriction of the cocycle $(b_i)_{i\in I}$.
To prove injectivity, take a cocycle $(a_i)_{i\in I}$ whose restriction
is a coboundary.
There exists $z\in B_w$ such that $a_3=D_3z$ and $a_5=D_5z$.
Subtract the coboundary $(D_i z)_{i\in I}$ from the family.
The resulting cocycle $(a'_i)_{i\in I}$ satisfies $a'_3=a'_5=0$.
For each $i\in I$, the cocycle condition gives
$D_3a'_i=D_i a'_3=0$.
Since $a'_i\in B_{w+i}$ and $w+i$ is odd and at least $7$,
$D_3$ is injective there by \cref{thm:KH} in the classical case and
\cref{lem:lifting}~\ref{i:lem:lifting:1} in the quantum cases.
Thus $a'_i=0$ for every $i$.
This proves injectivity, including for infinite $I$ without any
localization of infinite products.
\end{proof}

\begin{rmk}
In each case the coefficient of the cohomology generator of a cocycle
$(a_i)_{i\in I}$ is $\tau(a_3)/\tau(b_3)$.
In particular, a cocycle is a coboundary if and only if $\tau(a_3)=0$.
Specialization of the quantum cohomology over $\clO$ at $\rho^{-1}=0$
recovers the classical cohomology, since the quantum generator maps to
the classical generator.
\end{rmk}

%%%%%%%%%%%%%%%%%%%%%%%%%%%%%%%%%%%%%%%%%%%%%%%%%%%%%%%%%%%%%%%%%%%%%%%%%%%%%%%%
\begin{rmk}[Comparison with the cohomology of two flows]
\label[rmk]{rmk:horizontal-even}
For $3,5\in I$, \cref{thm:full-cohomology,prp:horizontal-CE} imply that
$H^2(\Omega_I^\bullet(A))_{w-1}$ is free of rank one over $R$ for every
even $w\ge4$.
A generator is the unique homogeneous closed form whose
$\dd x\wedge\dd\wt{t}_i$ coefficients are $\Xi_i^{(w)}$ or
$\wt\Xi_i$, respectively.
The coefficients in two time directions are the homogeneous preimages
described in the proof of \cref{prp:horizontal-CE}.
Specialization at $\rho^{-1}=0$ induces an isomorphism
\[
  H^2(\Omega_I^\bullet(\Lambda))_{w-1}\otimes_{\clO}\bbQ
  \lsto H^2(\Omega_I^\bullet(V))_{w-1},
  \quad \bbQ=\clO/\rho^{-1}\clO.
\]
Indeed, the quantum generator reduces to the classical one by
\cref{lem:lifting}~\ref{i:lem:lifting:2} and the uniqueness of the
homogeneous preimages.
These degrees do not contain the Lagrangian multiform of \cref{thm:A}.
Its class is in horizontal weight zero, which corresponds to internal
degree one on the right of \eqref{eq:horizontal-CE}.
\end{rmk}

%%%%%%%%%%%%%%%%%%%%%%%%%%%%%%%%%%%%%%%%%%%%%%%%%%%%%%%%%%%%%%%%%%%%%%%%%%%%%%%%
\subsection{Classification and quantization in weight zero}
\label{ss:coh:weightzero}

We keep the notation of \cref{ss:coh:horizontal} and assume $3\in I$.
We first identify the classes obtained from the commuting Hamiltonians.
For each $i\in I$, put
\[
  h_i^A \ceq
  \begin{cases}
   \gamma_{\Delta_i},& A=V,\\
   \rho^{-\Delta_i}\wh{h}_i,& A=\Lambda\text{ or }\clH\otimes\clK.
  \end{cases}
\]
Each class $[h_i^A]$ is annihilated by every $D_j$ by
\cref{lem:densities}.
For a scalar family $(a_i)_{i\in I}\in\prod_{i\in I}R$, the classes
$(a_i[h_i^A])_{i\in I}$ therefore give a cocycle of internal degree one.
By \cref{prp:horizontal-CE} they determine a horizontal cohomology class
in degree two and weight zero.
Denote this class by $\mathsf{H}_A((a_i)_i)$, and call its image the
submodule of Hamiltonian classes.
The quantum Hamiltonian multiform of \cref{s:q}, multiplied by
$\rho^{-2}$ and expressed in the rescaled times, gives a particular
element of this submodule (with all $a_i=1/2$).
Allowing different scalars is necessary when classifying closed forms
for the fixed hierarchy, rather than changing the hierarchy itself.

Let $\clL_A$ be $\clL^{\mKdV}$ for $A=V$ and the rescaled normalized
quantum Lagrangian multiform $\rho^{-2}\wh{\clL}^{\mathrm n}$ of
\cref{prp:euler-normalized} for the other two coefficient modules,
with the exact modification that makes $c_3=0$.
We use the rescaled time variables throughout.
The coefficients of $\clL_\Lambda$ belong to $\Lambda$.
This follows from \cref{thm:euler} and the order estimates and exact
modification in the proof of \cref{prp:euler-normalized}.
Its classical limit represents $[\clL_V]$ by the classical-limit comparison
in those results.

\begin{thm}[Weight-zero horizontal cohomology]
\label[thm]{thm:weightzero}
Let $3\in I\subset\{3,5,7,\ldots\}$, finite or infinite.
For each of the coefficient modules $A$ over $R$ specified above, the map
\begin{align}\label{eq:weightzero-decomp}
  \left(\prod_{i\in I} R\right)\oplus R \lto H^2(\Omega_I^\bullet(A),\dd_A)_0,
  \quad
  ((a_i)_i,b) \lmto \mathsf{H}_A((a_i)_i)+b[\clL_A]
\end{align}
is an isomorphism of $R$-modules.
In particular the quotient by Hamiltonian classes is free of rank one,
generated by the Lagrangian multiform class.
\end{thm}

\begin{proof}
By \cref{prp:horizontal-CE}, it suffices to classify the cocycles
$(z_i)_{i\in I}$ with $z_i\in B_{i+1}$ satisfying
$D_i z_j=D_j z_i$, modulo the coboundaries from $B_1$.
The latter are zero.
Indeed, $B_1=R\cdot[p]$ is the rank-one module spanned
by the class of $p$, and $D_i p$ belongs to $PA$ by
\cref{prop:local-gradients} and its classical counterpart.
We will show that every cocycle is uniquely a sum of a Hamiltonian
family and a multiple of the family corresponding to $\clL_A$.

Let $\ell_i^A$ denote the coefficient of $\dd x\wedge\dd\wt{t}_i$ in
$\clL_A$.
The component at the lowest nontrivial flow, $i=3$, belongs to $B_4$.
In each of the three coefficient modules $B_4$ has basis
$[p^4],[(Pp)^2]$ over $R$, using the polynomial basis in the classical
case and the PBW polynomial basis in the quantum cases.
In fact the weight-four monomials are $p^4,p^2Pp,(Pp)^2,pP^2p,P^3p$,
and the image of $P$ in that weight is spanned by
$p^2Pp,(Pp)^2+pP^2p,P^3p$.
Here the displayed products are polynomial products in the indicated
basis, with $P$ acting as the total derivative.

Put $q\ceq\rho^{-2}$ in the quantum cases, and put $q\ceq0$ in the classical
case.
By \eqref{eq:6:A-PBW} and the rescaling,
\[
  [h_3^A]=\frac{1}{4}[p^4]+(1-q/2)[(Pp)^2].
\]
The classical variational derivative is $G_3=p^3-2\pd^2p$.
Its quantum counterpart
in the rescaled PBW basis is $\rho^{-3}\wh{G}_3=p^3+(q-2)T^2p$.
The latter formula follows by taking the variational derivative of
\eqref{eq:6:A-PBW}, since it annihilates the image of $T$.
Since $c_3=0$ for the normalized quantum form, in either case we obtain
\[
  [\ell_3^A]=\frac{1}{4}[p^4].
\]
Indeed, $[pP^2p]=-[(Pp)^2]$, so the derivative-square term in half
the kinetic term cancels that in the Hamiltonian density.
As $1-q/2$ is a unit in each coefficient ring, $[h_3^A]$ and
$[\ell_3^A]$ form a basis of $B_4$.

Now write $z_3=a_3[h_3^A]+b[\ell_3^A]$ uniquely.
Subtract the cocycle $b([\ell_i^A])_{i\in I}$ and the Hamiltonian cocycle
supported at $i=3$ with value $a_3[h_3^A]$.
The resulting cocycle $(z'_i)_{i\in I}$ has $z'_3=0$.
For every $i$, compatibility with the flow of index $3$ yields $D_3 z'_i=0$.
Since $i+1$ is even, the kernel computation in
\cref{thm:KH}~\ref{i:thm:KH:kernel} in the classical case, and in
\cref{lem:lifting}~\ref{i:lem:lifting:1} in the quantum cases, gives
$z'_i=a_i[h_i^A]$ for unique $a_i\in R$ (with $a_3=0$ for this residual
family).
Restoring the two subtracted cocycles proves surjectivity.
For uniqueness, the component at $3$ first determines $b$ and the
original $a_3$, and then each remaining component determines $a_i$
because $[h_i^A]$ spans a free rank-one module.
This proves the asserted direct-sum decomposition.
\end{proof}

\begin{cor}[Classical limit and quantization of horizontal classes]
\label[cor]{cor:horizontal-quantization}
Let $3\in I$.
Specialization at $\rho^{-1}=0$ induces an isomorphism
\begin{align}\label{eq:weightzero-specialization}
  H^2(\Omega_I^\bullet(\Lambda))_0\otimes_{\clO}\bbQ
  \lsto H^2(\Omega_I^\bullet(V))_0.
\end{align}
It identifies the specialized Hamiltonian submodules and induces an
isomorphism on the quotients by them, taking the normalized quantum
Lagrangian class to the classical Lagrangian class.
In particular every classical weight-zero second horizontal cohomology
class lifts to a quantum class with coefficients in $\Lambda$.
For finite $I$, extension of scalars from $\clO$ to $\clK$ also
identifies the corresponding weight-zero cohomology groups.
For infinite $I$, the decomposition over $\clK$ is the one in
\cref{thm:weightzero}, without any uniform bound on the Laurent orders
of the scalar family.
\end{cor}

\begin{proof}
We use the explicit decomposition in each coefficient ring to identify
the reduction map and its kernel.
Under \eqref{eq:weightzero-decomp}, reduction sends each Hamiltonian
coefficient $a_i$ to its residue in $\bbQ$ and likewise for $b$,
because $h_i^\Lambda$ reduces to $\gamma_{\Delta_i}$ and $\clL_\Lambda$
reduces to $\clL_V$ modulo an exact form.
In particular the reduction map is surjective.
Its kernel consists of the scalar families and the last scalar all
belonging to $\rho^{-1}\clO$.
This kernel is exactly $\rho^{-1}$ times the source, even for infinite
$I$, since division by $\rho^{-1}$ can be performed in every component.
This proves \eqref{eq:weightzero-specialization} and the assertion about
the quotients.
For finite $I$, the displayed direct-sum decomposition commutes with
localization to $\clK$.
For infinite $I$, the direct calculation of \cref{thm:weightzero} gives
the assertion without exchanging localization and an infinite product.
\end{proof}

\begin{rmk}
For an infinite set $I$, the product $\prod_{i\in I}\clO$ in
\eqref{eq:weightzero-decomp} is not being asserted to be free.
In fact, the image of its localization inside $\prod_{i\in I}\clK$
consists of families with Laurent orders bounded below uniformly in $i$,
whereas the latter product has no such condition.
The assertion about the rank-one quotient, and the specialization isomorphism
\eqref{eq:weightzero-specialization}, do not require finiteness of $I$.
\end{rmk}

\begin{rmk}[The role of normalization]
The preceding theorem classifies all closed $2$-forms in the prescribed
weight, rather than only those with specified kinetic terms.
It also explains the normalization in \cref{thm:B} in cohomological
terms.
Without imposing $c_3=0$, consider two solutions of the closure equations
of \cref{def:strong-qm-problem} with the same Hamiltonian densities and
relative-order condition.
The difference of the rescaled forms has $\dd x\wedge\dd\wt{t}_i$
coefficient class in $\rho^{-2} B_{i+1}$ for $A=\Lambda$.
Even if representatives contain terms outside the lattice, we can first
remove those terms by exact forms.
To do so, choose homogeneous lattice lifts of
the rescaled coefficient classes and use the uniqueness of the
homogeneous coefficients in two time directions as in
\cref{prp:horizontal-CE}.
The decomposition of \cref{thm:weightzero}, applied after division by
$\rho^{-2}$, shows that the difference class is a Hamiltonian family
and a multiple of $[\clL_\Lambda]$, with all scalars in $\rho^{-2}\clO$.
The condition $c_3=0$ for both solutions makes the component at $3$ zero,
which removes the Lagrangian summand as well as the Hamiltonian summand at $3$.
This recovers the ambiguity in \cref{thm:B} and exhibits the additional
freedom that would be present without this normalization.
\end{rmk}

%%%%%%%%%%%%%%%%%%%%%%%%%%%%%%%%%%%%%%%%%%%%%%%%%%%%%%%%%%%%%%%%%%%%%%%%%%%%%%%%
\subsection{Application to the closure equations}
\label{ss:coh:uniq}

We return to the problem of finding counterterms for fixed quantum
Hamiltonians.
It is useful to regard the closure equations as the vanishing of the
coboundary of a family of coefficients modulo total derivatives.
This makes the compatibility relations between different closure equations
automatic and allows us to use the conservation-law computation, without
having to solve those equations for each pair of charges separately.

Let $I\subset\{3,5,7,\ldots\}$, with its natural order.
For each $i\in I$, choose a homogeneous counterterm $c_i$
of weight $\Delta_i$ satisfying
the relative order condition in \cref{def:strong-qm-problem}.
Consider coefficients $\wh{L}_{xi}$ of the form \eqref{eq:faces-J},
$\wh{L}_{xi}\ceq Y_i-\wh{h}_i$ with $Y_i\ceq\frac{1}{2}({:}J\wh{G}_i{:}+c_i)$.
The family $([Y_i])_{i\in I}$ defines the $1$-cochain $Y$ given by
$Y(e_i)\ceq[Y_i]$ for $i\in I$.
In particular, the coboundary of $Y$ has components
\begin{align}\label{eq:7:Omega}
  \Omega_{ij}\ceq[\delta_iY_j-\delta_jY_i]\in N.
\end{align}
Since $\delta_i\wh{h}_j-\delta_j\wh{h}_i\in T\clH$ by
\eqref{eq:Kij-derivative}, the closure equations \eqref{eq:obstruction}
are equivalent to $\Omega_{ij}=0$ for every $i,j\in I$.
By \eqref{eq:closure-reduced}, $\Omega_{ij}$ is the class of
$\frac{1}{2}(\wh{W}_{ij}+\delta_ic_j-\delta_jc_i)$.
The equality $d_{\mathrm{CE}}^2Y=0$ gives the cocycle identity
\begin{align}\label{eq:7:Omega-cocycle}
  \delta_i\Omega_{jk}-\delta_j\Omega_{ik}+\delta_k\Omega_{ij}=0.
\end{align}
Each $Y_i$ has even weight $\Delta_i$, and each derivation $\delta_i$
raises weight by the odd integer $i$.
Consequently $\Omega_{ij}$ has odd weight, whereas the difference of two
candidate counterterms for a fixed $i$ has even weight.
The two parity cases of \cref{lem:lifting} therefore govern the closure
criterion and the uniqueness assertion, respectively.

\begin{thm}[Uniqueness of the normalized counterterms]
\label[thm]{thm:normalized-uniqueness}
Let $3\in I\subset\{3,5,7,\ldots\}$,
and use the normalized densities of \cref{lem:normalized,lem:densities}.
Let $c_i\in\clH_{\Delta_i}\otimes\clK$
($i\in I$) satisfy the order condition of \cref{def:strong-qm-problem},
with $c_3=0$.
This family solves the closure equations of \cref{def:strong-qm-problem} if and
only if it solves all the equations with one index equal to $3$.
If $(c_i)$ and $(c'_i)$ are two such solutions, then for every $i\in I$
\[
  [c_i-c'_i]=a_i[\wh{h}_i],\quad a_i\in\rho^{-2}\clO,\quad a_3=0,
\]
in $(\clH/T\clH)\otimes\clK$.
Conversely, adding any such multiples to
a normalized solution gives another solution.
\end{thm}

\begin{proof}
Suppose $\Omega_{3i}=0$ for all $i\in I$.
For $i,j\in I$, the cocycle identity \eqref{eq:7:Omega-cocycle} gives
$\delta_3\Omega_{ij}=0$.
Since $\Omega_{ij}$ has odd weight $\Delta_i+\Delta_j-1$,
\cref{lem:lifting}~\ref{i:lem:lifting:1}
implies $\Omega_{ij}=0$.
The converse is immediate.
For two solutions with $c_3=c'_3=0$, subtracting the equations with
indices $3,i$ gives $\delta_3[c_i-c'_i]=0$.
By the even-weight assertion of \cref{lem:lifting}~\ref{i:lem:lifting:1},
the difference class is a multiple of $[\wh{h}_i]$.
Its scaled class belongs to $\rho^{-2}M_{\Delta_i}$.
The kernel of $\wt\delta_3$ on $M_{\Delta_i}$ is generated
by $\rho^{-\Delta_i}[\wh{h}_i]$, so the coefficient is in $\rho^{-2}\clO$.
Adding such multiples preserves the order condition and leaves the
closure equations unchanged in the quotient, since the charges commute.
\end{proof}

\begin{cor}[Extension of normalized solutions]
\label[cor]{cor:reduction}
Let $I\subset\{3,5,7,\ldots\}$ contain $3,5$, and fix the normalized
densities of \cref{lem:normalized,lem:densities}.
Let $c_3=0$ and $c_5\in\clH_6\otimes\clK$ satisfy the order condition of
\cref{def:strong-qm-problem} and $\Omega_{35}=0$, where $\Omega_{ij}$
is defined by \eqref{eq:7:Omega}.
Then there exist counterterms $c_j$, $j\in I\setminus\{3,5\}$,
of conformal weights $\Delta_j$ and relative order $\hbar$ modulo $T$
such that $\Omega_{ij}=0$ for all $i,j\in I$.
The ambiguity of the extension is described in
\cref{thm:normalized-uniqueness}, with $c_5$ held fixed.
\end{cor}

\begin{proof}
By \cref{prp:euler-normalized}, there is a solution $(c_i^*)_{i\in I}$
with $c_3^*=0$.
Applying \cref{thm:normalized-uniqueness} to the two solutions
$(0,c_5)$ and $(0,c_5^*)$ for $\{3,5\}$ gives
\[
  c_5-c_5^*=a_5\wh{h}_5+Tf_5, \quad 
  a_5\in\rho^{-2}\clO, \quad
  f_5\in\clH_5\otimes\clK.
\]
Replace $c_5^*$ by $c_5$ and leave every other $c_i^*$ unchanged.
The multiple of $\wh{h}_5$ leaves the closure equations unchanged
modulo $T$ by commutativity of the charges.
The term $Tf_5$ also leaves them unchanged since $[T,\delta_i]=0$.
The new family therefore satisfies the closure equations and has the
prescribed restriction to $\{3,5\}$.
Its ambiguity is exactly the one in \cref{thm:normalized-uniqueness}
with the two prescribed counterterms fixed.
\end{proof}

%%%%%%%%%%%%%%%%%%%%%%%%%%%%%%%%%%%%%%%%%%%%%%%%%%%%%%%%%%%%%%%%%%%%%%%%%%%%%%%%
%%%%%%%%%%%%%%%%%%%%%%%%%%%%%%%%%%%%%%%%%%%%%%%%%%%%%%%%%%%%%%%%%%%%%%%%%%%%%%%%
\section{Concluding remarks}
\label{s:conc}

%%%%%%%%%%%%%%%%%%%%%%%%%%%%%%%%%%%%%%%%%%%%%%%%%%%%%%%%%%%%%%%%%%%%%%%%%%%%%%%%
\subsection{Relation to Feigin--Frenkel cohomology}

The BGG-type complexes in \cite[Propositions~3.2.5 and~4.7.2]{FF}
are distinct from our horizontal complex.
However, by the geometric description in \cite[Remark~3.2.9]{FF},
the differential polynomial algebra of the modified hierarchy over
$\bbC$ is the coordinate ring of $N_+/A$, where $N_+$ is the positive
nilpotent group and $A$ corresponds to the principal commutative subalgebra.
The opposite principal commutative subalgebra $\mathfrak a_-$ acts by the
hierarchy vector fields, including the spatial derivative in degree $-1$.
After matching the normalizations, our classical horizontal complex for
the full hierarchy is the homogeneous Chevalley--Eilenberg complex of
$\mathfrak a_-$ with coefficients in $\bbC[N_+/A]$, graded as in
\cref{def:horizontal-cohomology}.
For a subfamily we restrict to the corresponding generators and the
spatial generator.
A quantum analogue of this geometric description and a comparison with
the quantum BGG resolution remain open.

%%%%%%%%%%%%%%%%%%%%%%%%%%%%%%%%%%%%%%%%%%%%%%%%%%%%%%%%%%%%%%%%%%%%%%%%%%%%%%%%
\subsection{Open problems}
\label{ss:conc:open}

The remaining weights and degrees of horizontal cohomology, the
comparison with screening complexes, and extensions to higher-rank
quantum Drinfeld--Sokolov hierarchies remain open.
Other questions concern the relation to the quantum double ramification
hierarchy \cite{BR} and to the transfer operators and cylinder densities
\cite{BLZ,MNRT,DPS}.

A quantum variational principle for arbitrary fields also remains open.
There is an obstruction to using the ordinary differential polynomial
algebra with the prescribed potential equations.
Put $q\ceq\rho^{-2}$ and $g_i^{(q)}\ceq\rho^{1-\Delta_i}\wh{G}_i$ 
in the PBW basis.
The variational derivatives of \eqref{eq:6:A-PBW} and the identity
\begin{align}\label{eq:app:B-heis}
  \rho^{-6}B \equiv 
  \frac{1}{8}p^6+\frac52(1-q)p^2(p')^2
  +\left(1-\frac43q+\frac{19}{48}q^2\right)(p'')^2 \pmod{T}
\end{align}
give
\begin{align*}
  g_3^{(q)}&=p^3+(q-2)p'',\\
  g_5^{(q)}&=\frac{3}{4}p^5+5(q-1)(p^2p''+p(p')^2)
             +(2-\tfrac{8}{3}q+\tfrac{19}{24}q^2)p^{(4)}.
\end{align*}
To obtain \eqref{eq:app:B-heis}, expand
$B=(L_{-2}^3-(\frac14-\rho^2)L_{-3}^2)\one$ using the free-field formula
of \cref{ss:ff:real}, rescale $J=\rho p$, and integrate by parts.
For the ordinary evolutionary derivations defined by $Y_i(p)=\pd g_i^{(q)}$,
the coefficient of $p^3p'p''$ in $Y_3g_5^{(q)}-Y_5g_3^{(q)}$ is
$-45(q-2)+90(q-1)=45q$.
This difference has positive weight, so its total derivative is nonzero.
Thus $[Y_3,Y_5](p)\ne0$, although the quantum zero modes commute.
The prescribed characteristics therefore do not define commuting
ordinary evolutionary derivations on $\clK[p,p',p'',\ldots]$.
This does not rule out other quantum extensions of \eqref{eq:2:dzg}.
A path integral as in \cite{KN} would further require an integration
and renormalization prescription.

%%%%%%%%%%%%%%%%%%%%%%%%%%%%%%%%%%%%%%%%%%%%%%%%%%%%%%%%%%%%%%%%%%%%%%%%%%%%%%%%
\subsection*{Acknowledgements}

The author received support from JSPS KAKENHI (Grant Number 26K06762)
and from Asahipen Hikari Foundation.

%%%%%%%%%%%%%%%%%%%%%%%%%%%%%%%%%%%%%%%%%%%%%%%%%%%%%%%%%%%%%%%%%%%%%%%%%%%%%%%%
\subsection*{Use of AI tools}

This note was prepared with the assistance of 
Anthropic's Claude (Opus~5.5) and OpenAI's ChatGPT (GPT-6, GPT-6.2). 
Claude was used to check classical and quantum identities 
by symbolic manipulation and exact computer algebra, 
propose the closure equations and compute the
low-weight charges that motivated \cref{thm:euler}.
ChatGPT assisted in revising proofs and exposition, proposed
the restriction isomorphism \cref{thm:full-cohomology}, the shorter
proof of \cref{cor:reduction}, and the obstruction computation in
\cref{ss:conc:open}, checked by symbolic computation.
It also assisted in reorganizing and shortening the manuscript.

The author independently verified all arguments, computations, 
and references in the final manuscript 
and takes full responsibility for any remaining errors.

%%%%%%%%%%%%%%%%%%%%%%%%%%%%%%%%%%%%%%%%%%%%%%%%%%%%%%%%%%%%%%%%%%%%%%%%%%%%%%%%
%%%%%%%%%%%%%%%%%%%%%%%%%%%%%%%%%%%%%%%%%%%%%%%%%%%%%%%%%%%%%%%%%%%%%%%%%%%%%%%%

\end{document}